\documentclass[11pt,letterpaper]{article}

\usepackage[T1]{fontenc}
\usepackage{lmodern,amsmath,amssymb,amsthm,bbm,microtype}
\usepackage[margin=1in,marginparwidth=0.85in]{geometry}
\usepackage[dvipsnames, table]{xcolor}
\usepackage[numbers,sort]{natbib}

\usepackage{tikz}
\usetikzlibrary{arrows.meta,positioning}
\usepackage{booktabs}
\usepackage{algorithm}
\usepackage{algpseudocode}
\usepackage{enumitem}

\definecolor{newalg}{RGB}{218,241,222}   
\definecolor{newhard}{RGB}{250,222,220}  

\usepackage{tcolorbox}
\usepackage[textsize=scriptsize,colorinlistoftodos]{todonotes}

\usepackage[
    colorlinks=true,
    linkcolor=BrickRed,
    citecolor=PineGreen,
    urlcolor=MidnightBlue
]{hyperref}
\usepackage[capitalize,nameinlink]{cleveref}
\usepackage{thmtools}

\usepackage{array,tabularx,multirow,hhline}
\newcommand{\Ez}{\textcolor{PineGreen}{\textsf{\textbf{P}}}}
\newcommand{\Hd}{\textcolor{BrickRed}{\textsf{\textbf{hard}}}}
\newcommand{\Op}{\textcolor{MidnightBlue}{\textsf{\textbf{open}}}}
\definecolor{hdr}{gray}{0.92}
\newlength{\labelcw}
\newcolumntype{Q}{>{\centering\arraybackslash}m{\labelcw}}
\newcolumntype{Z}{>{\centering\arraybackslash}X}
\newcolumntype{K}{>{\centering\arraybackslash}m{\dimexpr\textwidth-\labelcw-4\tabcolsep-2\arrayrulewidth\relax}}
\newcommand{\sparsetablehead}{%
  \hline
  \rowcolor{hdr} & \multicolumn{3}{c|}{Accuracy $\varepsilon$}\\
  \hhline{|>{\arrayrulecolor{hdr}}->{\arrayrulecolor{black}}|---|}
  \rowcolor{hdr} \multirow{-2}{*}{Sparsity $T$}
  & $\varepsilon=\Theta(1)$ & $\varepsilon=o(1)$ and $\varepsilon=N^{-o(1)}$ & $\varepsilon=1/\poly(N)$\\
  \hline}
\newcommand{\playersrow}[1]{\multicolumn{4}{|l|}{\cellcolor{hdr}\textit{#1}}\\\hline}
\newcommand{\nx}{\par\vspace{2pt}}
\newcommand{\sparsetablesetup}{\centering\footnotesize\setlength{\tabcolsep}{4pt}%
  \renewcommand{\arraystretch}{1.35}\renewcommand{\tabularxcolumn}[1]{m{##1}}}
\newenvironment{sparsetable}
  {\crefname{theorem}{Thm.}{Thms.}%
   \tabularx{\textwidth}{|Q|Z|Z|Z|}\sparsetablehead}
  {\endtabularx}

\makeatletter
\@ifundefined{newcounteralias}{}{%
  \renewcommand\thmt@autorefsetup{%
    \@xa\def\csname\thmt@envname autorefname\@xa\endcsname
      \@xa{\thmt@thmname}%
  }%
}
\makeatother

\definecolor{threeplayerframe}{RGB}{165,28,48}
\definecolor{twoplayerframe}{RGB}{31,78,140}
\tcbset{
  mainthm/.style={colback=#1!5!white,colframe=#1,boxrule=0.6pt,arc=1.5pt,
    left=6pt,right=6pt,top=2pt,bottom=4pt,before skip=10pt,after skip=10pt}}
\declaretheorem[name=Theorem,sibling=theorem,refname={Theorem,Theorems},Refname={Theorem,Theorems},
  preheadhook={\begin{tcolorbox}[mainthm=threeplayerframe]},postfoothook={\end{tcolorbox}}]{threeplayerthm}
\declaretheorem[name=Theorem,sibling=theorem,refname={Theorem,Theorems},Refname={Theorem,Theorems},
  preheadhook={\begin{tcolorbox}[mainthm=twoplayerframe]},postfoothook={\end{tcolorbox}}]{twoplayerthm}
\crefalias{threeplayerthm}{theorem}
\crefalias{twoplayerthm}{theorem}

\newtheorem{lemma}{Lemma}[section]
\newtheorem{proposition}[lemma]{Proposition}
\newtheorem{assumption}{Assumption}

\theoremstyle{definition}
\newtheorem{definition}[lemma]{Definition}
\newtheorem{example}[lemma]{Example}

\theoremstyle{remark}

\crefname{assumption}{Assumption}{Assumptions}
\crefname{figure}{Figure}{Figures}

\newcommand{\E}{\mathbb{E}}
\newcommand{\Reg}{\operatorname{Reg}}
\newcommand{\KL}{\operatorname{KL}}
\newcommand{\norm}[1]{\left\lVert#1\right\rVert_1}
\newcommand{\nrm}[1]{\left\lVert#1\right\rVert_2}

\newcommand{\indicator}{\mathbbm{1}}
\newcommand{\iter}[1]{^{(#1)}}
\makeatletter
\DeclareRobustCommand{\ind}{\@ifnextchar\bgroup{\iter}{\indicator}}
\makeatother

\newcommand{\unif}{\mathrm{unif}}
\newcommand{\enc}{\operatorname{enc}}
\newcommand{\nat}{\operatorname{nat}}
\newcommand{\gain}{\operatorname{gain}}
\newcommand{\err}{\operatorname{err}}
\newcommand{\rank}{\operatorname{rank}}

\newcommand{\eps}{\varepsilon}
\newcommand{\D}{\mathcal{D}}
\newcommand{\Ram}{\operatorname{Ram}}
\newcommand{\twr}{\operatorname{twr}}
\newcommand{\CCEGap}{\operatorname{CCEGap}}
\newcommand{\CEGap}{\operatorname{CEGap}}
\newcommand{\poly}{\operatorname{poly}}

\newcommand{\Qsim}{\widetilde Q}         
\newcommand{\nq}[1]{\lvert\mathcal Q_{#1}\rvert} 
\newcommand{\Rmax}{R_{\max}}              

\newcommand{\x}{p_1}
\newcommand{\y}{p_2}
\newcommand{\X}{\mathcal{P}_1}
\newcommand{\Y}{\mathcal{P}_2}
\newcommand{\UX}{U_1}
\newcommand{\UY}{U_2}

\title{On the Computation of Sparse Equilibria in \\ Normal-Form Games}

\author{
    Fan Chen\\
    MIT\\
    \texttt{fanchen@mit.edu}\\
    \and
    Constantinos Daskalakis\\
    MIT\\
    \texttt{costis@csail.mit.edu}\\
    \and
    Gabriele Farina\\
    MIT\\
    \texttt{gfarina@mit.edu}\\
    \and
    Noah Golowich\\
    UT Austin\\
    \texttt{nzg@cs.utexas.edu}\\
    \and
    Charalampos Platanos\\
    MIT\\
    \texttt{platanos@csail.mit.edu}\\
}

\date{}

\begin{document}

\maketitle

\begin{abstract}
Correlated equilibria (CE) and coarse correlated equilibria (CCE) of a normal-form game can be computed in polynomial time via linear programming, but they may involve arbitrary correlation between the players. We study the complexity of computing \emph{sparse} equilibria, which are mixtures of a small number $T$ of product distributions; for $T=1$, they are Nash equilibria.

On the hardness side, we show that for every fixed $T\geq1$, computing a coarse correlated equilibrium represented as a mixture of $T$ product distributions, to inverse-polynomial accuracy, is PPAD-complete in three-player normal-form games, resolving a central open question from prior work. The same holds for correlated equilibria, even in two-player games under the PCP-for-PPAD conjecture. Both hardness results extend to sparsity $\exp((\log N)^a)$ and accuracy $\exp(-(\log N)^b)$ for all constants $0<a<b<1$, where $N$ is the size of the game; in this regime, no quasipolynomial-time algorithm exists unless $\mathrm{PPAD}\subseteq\mathrm{QP}$.

On the tractability side, we focus on two-player normal-form games and show that an $\eps$-CCE of sparsity $O(1/\eps)$ can be computed in polynomial time. Further, for every constant $\eps>0$, we show that an $\eps$-CE of sparsity $O_\eps(1)$ can be computed in polynomial time. Prior to our work, all known polynomial-time algorithms for approximate CCE and CE with small constant $\eps$ produce distributions whose sparsity grows with the number of actions. We further extend our algorithms to a broad class of two-player games with convex strategy sets, including Bayesian games and extensive-form games with perfect recall.
\end{abstract} 

\newpage

\tableofcontents

\newpage

\section{Introduction}\label{sec:introduction}

Nash equilibrium (NE)~\citep{Nash51} is a central solution concept in game theory: each player chooses a mixed strategy independently, and no player can improve its expected utility by deviating unilaterally. A Nash equilibrium always exists, but computing one is PPAD-complete, even in two-player games~\citep{DGP,CDT}. This hardness motivates the study of more tractable equilibrium concepts. Correlated equilibrium (CE), introduced by~\cite{Aumann74}, allows players' actions to be correlated through private recommendations, while requiring that no player benefit from a deviation depending on its recommendation. Coarse correlated equilibrium (CCE) further relaxes this requirement by considering only deviations chosen independently of the recommendation.

Unlike Nash equilibria, CE and CCE of an explicitly given normal-form game are the solutions of a linear program and can be computed in polynomial time. \cite{PR08} extended this to many succinctly representable multi-player games with the \emph{Ellipsoid Against Hope} algorithm. Both CE and CCE also arise organically from learning in games: the empirical distribution of play is an approximate CCE when every player has small external regret, and an approximate CE when every player has small swap regret~\citep{BL06,BM07,SL07}.

\paragraph{Sparse equilibria.} A NE is a product distribution, whereas a CE or CCE may involve arbitrary correlation. How much correlation is needed to make equilibrium computation tractable? One way to quantify this is through the number of product distributions needed to represent the joint distribution. We call a distribution \emph{$T$-sparse} if it is a mixture
\[
    \mu=\sum_{t=1}^{T}w_t\bigotimes_{j}p_j^{(t)}
\]
of $T$ product distributions, where the weights $w_t\geq0$ sum to $1$ and $p_j^{(t)}$ is a mixed strategy of player $j$ (\cref{def:sparse}). When $T=1$, the CE and CCE conditions reduce to the Nash equilibrium conditions; increasing $T$ relaxes independence while keeping the correlation in this restricted form. Sparse equilibria also arise directly from learning: if, in each of $T$ rounds, the players independently choose mixed strategies, the average joint strategy is a uniform mixture of $T$ product distributions, and low external (resp., swap) regret makes this average an approximate CCE (resp., CE). In particular, efficient no-regret dynamics such as multiplicative weights compute, in polynomial time, an $\varepsilon$-CCE of sparsity $O(\log m/\varepsilon^2)$, where $m$ is the largest number of actions of a player~\citep{BL06}; for inverse-polynomial $\varepsilon$, this sparsity is polynomial. Prior work defines sparsity with uniform weights $w_t=1/T$~\citep{FGK,AKSZ24,PR}; our hardness results hold for arbitrary weights, and hence also for uniform weights, while our algorithms output mixtures with arbitrary weights.

Conversely, hardness of computing sparse equilibria implies lower bounds on the number of rounds needed by computationally efficient learning dynamics. \cite{FGK} developed this connection to prove lower bounds for independent learning in Markov games. Subsequent work established lower bounds for sparse equilibrium computation in extensive-form games~\citep{AKSZ24,PR}, as well as in normal-form games within the Sum-of-Squares framework~\citep{AKS25}. For explicitly given normal-form games, however, the complexity of sparse equilibria remained open: \cite{AKSZ24,AKS25} asked for the complexity of computing sparse (C)CE in normal-form games and noted that it was open even for (uniform) mixtures of two product distributions. We study the following question:
\begin{quote}
    \emph{Can an approximate (coarse) correlated equilibrium of a normal-form game be computed efficiently if it is required to be a mixture of a (constant) number of product distributions?}
\end{quote}

\subsection{Our results}\label{sec:results}

Results for three-player games are boxed in red, and results for two-player games in blue.

\paragraph{Hardness of sparse equilibria.} We give a negative answer to the question above for a constant number of mixtures, unless PPAD admits polynomial-time algorithms. With three players, coarse correlated equilibria of every constant sparsity are hard to compute (and thus the same holds for correlated equilibria, since every CE is a CCE).

\begin{restatable}{threeplayerthm}{thmThree}\label{thm:three}
For every fixed integer $T\geq1$, computing an inverse-polynomially approximate $T$-sparse coarse correlated equilibrium of a \textbf{\textcolor{BrickRed}{three-player}} normal-form game is PPAD-complete.
\end{restatable}

The construction behind \cref{thm:three} relies crucially on a third player. Assuming the PCP-for-PPAD conjecture of \cite{BPR16} (\cref{ass:pcp}), we show that correlated equilibria of every constant sparsity are hard even in two-player games.

\begin{restatable}{twoplayerthm}{thmTwo}\label{thm:two}
Assume PCP-for-PPAD (\cref{ass:pcp}). For every fixed integer $T\geq1$, computing an inverse-polynomially approximate $T$-sparse correlated equilibrium of a \textbf{\textcolor{NavyBlue}{two-player}} normal-form game is PPAD-complete.
\end{restatable}

Our reductions also apply when the sparsity grows with the size of the game and the accuracy is larger than any inverse polynomial, at the price of a stronger hypothesis. We write $\mathrm{PPAD}\subseteq\mathrm{QP}$ if every problem in PPAD can be solved in quasipolynomial time, that is, in time $\exp((\log\ell)^{O(1)})$ on inputs of length $\ell$.

\begin{restatable}{threeplayerthm}{thmThreeQP}\label{thm:threeqp}
For all constants $0<a<b<1$, unless $\mathrm{PPAD}\subseteq\mathrm{QP}$, no quasipolynomial-time algorithm computes, for every \textbf{\textcolor{BrickRed}{three-player}} normal-form game of encoding length $N$, an $\exp(-(\log N)^b)$-approximate coarse correlated equilibrium that is $T$-sparse for some $T\leq\exp((\log N)^a)$.
\end{restatable}

\begin{restatable}{twoplayerthm}{thmTwoQP}\label{thm:twoqp}
Assume PCP-for-PPAD (\cref{ass:pcp}). For all constants $0<a<b<1$, unless $\mathrm{PPAD}\subseteq\mathrm{QP}$, no quasipolynomial-time algorithm computes, for every \textbf{\textcolor{NavyBlue}{two-player}} normal-form game of encoding length $N$, an $\exp(-(\log N)^b)$-approximate correlated equilibrium that is $T$-sparse for some $T\leq\exp((\log N)^a)$.
\end{restatable}

\paragraph{Algorithms for two-player games.} \Cref{thm:three,thm:two,thm:threeqp,thm:twoqp} require an accuracy that vanishes as the game grows. Perhaps surprisingly, for a fixed accuracy $\varepsilon$, we show that in two-player games, sparse equilibria can be computed efficiently with a number of components that depends only on $\varepsilon$, and not on the numbers of actions, whereas the no-regret dynamics discussed above have sparsity $O(\log m/\varepsilon^2)$. Our algorithms apply to two-player games with compact convex strategy sets $\X$ and $\Y$ and continuous utilities such that the utility of player~$1$ is concave in its own strategy and affine in the strategy of player~$2$, and the utility of player~$2$ is concave in its own strategy \eqref{eq:setting}; this class includes bimatrix games, Bayesian games, and two-player extensive-form games with perfect recall. We consider \emph{normal-form} coarse correlated and correlated equilibria (NFCCE and NFCE) of such games, in which a mediator recommends a strategy to each player (\cref{def:nfcce}), and call a distribution over strategy pairs \emph{$T$-sparse} if it is supported on $T$ pairs. In a bimatrix game, a $T$-sparse $\varepsilon$-NFCCE (resp., $\varepsilon$-NFCE) induces a $T$-sparse $\varepsilon$-CCE (resp., $\varepsilon$-CE) in the sense above (\cref{ex:normal-form}), so the sparsity of our algorithms is directly comparable with that of our hardness results. For coarse correlated equilibria, the sparsity is linear in $1/\varepsilon$.

\begin{restatable}[Sparse CCE in bimatrix games]{twoplayerthm}{thmCceBimatrix}\label{thm:cce-bimatrix}
In a bimatrix game, a $2\lceil4/\varepsilon\rceil$-sparse $\varepsilon$-NFCCE can be computed with two calls of \cref{alg:weighted-cce} with accuracy $\varepsilon/2$.

Further, let $|B|=|B_1||B_2|$ be the number of entries of each payoff matrix. Each saddle-point problem~\eqref{eq:cce-saddle-gap} can be solved with $O(\log|B|/\varepsilon)$ steps of mirror-prox~\citep{Nem04}, an extragradient variant of mirror descent-ascent, each taking $O(|B|)$ time. The total running time is therefore $O(|B|\log|B|/\varepsilon^2)$.
\end{restatable}

Since the sparsity does not depend on the numbers of actions, bimatrix games have, for every constant $\varepsilon$, $\varepsilon$-CCE of constant sparsity that can be computed in nearly linear time. Whether CCE of constant sparsity can also be computed efficiently at inverse-polynomial accuracy in two-player games is open; with three players, this is PPAD-hard by \cref{thm:three}. For general games, a search over the relative weight of the two players' CCE gaps also gives sparsity $O(1/\varepsilon)$, with steps that take polynomial time when the strategy sets and the utilities are accessed through projection and (super)gradient oracles (\cref{asm:oracle}).

\begin{restatable}[Sparse CCE]{twoplayerthm}{thmCce}\label{thm:cce}
\Cref{alg:nfcce} produces a $2T$-sparse $\varepsilon$-NFCCE $\nu$ with $T=\lceil8/\varepsilon\rceil$.

It makes at most $i_{\max}=1+\lceil\log_2(1+1/\varepsilon)\rceil=O(\log(1/\varepsilon))$ calls to \cref{alg:weighted-cce}, hence computes at most $i_{\max}T=O(\varepsilon^{-1}\log(1/\varepsilon))$ approximate saddle points~\eqref{eq:cce-saddle-gap}, each to accuracy $\varepsilon/8$, and $i_{\max}$ estimates~\eqref{eq:cce-estimated-gap} of the gap of player $1$. Under \cref{asm:oracle}, each of these steps can be implemented in polynomial time, as in \cref{sec:convex-oracle}.
\end{restatable}

For correlated equilibria, we give a column-generation algorithm (\cref{sec:ce}). In particular, it solves the linear program for CE, restricted to distributions on a given finite support of mixed strategies for player~$1$. As long as the restricted linear program does not find a CE of precision $\varepsilon$, it adds to the support the images of its strategies under the deviation of player~$1$ given by a dual solution. A Ramsey-theoretic argument bounds the number of rounds by a function only of $\varepsilon$; below, $\twr(k)$ denotes a tower of $k$ twos.

\begin{restatable}[Sparse CE in bimatrix games]{twoplayerthm}{thmCeNf}\label{thm:ce-nf}
\Cref{alg:ce} terminates after at most $\tau(\varepsilon/4)=\twr(6\lceil16/\varepsilon\rceil+1)$ rounds, and returns an $\varepsilon$-CE that is $T(\varepsilon)$-sparse, where $T(\varepsilon)=2^{\tau(\varepsilon/4)-1}$. It runs in time $\poly(N,T(\varepsilon))$.
\end{restatable}

Although the sparsity $T(\varepsilon)$ depends only on $\varepsilon$, it is a tower of height $O(1/\varepsilon)$, so \cref{thm:ce-nf} is more of a conceptual result; the swap-regret dynamics of~\cite{DDFG24,PR24swap} give, for constant $\varepsilon$, $\varepsilon$-CE whose sparsity grows only polylogarithmically with the numbers of actions, with a much milder dependence on $\varepsilon$. For general games, we replace the linear program by a brute-force search over the weights of distributions on the support, and obtain the following theorem.

\begin{restatable}[Sparse NFCE in general games; informal version of \cref{thm:general-ce-formal}]{twoplayerthm}{thmCeGeneral}\label{thm:ce-general}
Consider a game that satisfies~\eqref{eq:setting} and \cref{asm:oracle}. For every fixed $\varepsilon\in(0,1)$, a $T'(\varepsilon)$-sparse $\varepsilon$-NFCE can be computed in polynomial time, where $T'(\varepsilon)=\twr(O(1/\varepsilon))$.
\end{restatable}

\subsection{Comparison with prior work}\label{sec:comparison}

\Cref{tab:cce,tab:ce} summarize what is known about computing sparse CCE and CE in normal-form games, depending on the sparsity $T$ (rows), the accuracy $\varepsilon$ (columns), and the number of players. Each cell says whether a polynomial-time algorithm is known (\Ez{}, with the sparsity it achieves), whether the problem is hard (\Hd{}), or whether neither is known (\Op{}). All entries other than \Op{} in the rows of constant sparsity are new; the previously known algorithms in these tables have sparsity that grows with the number of actions. Note that we do not include $\poly(N)$ sparsity, since it is known that one can compute (C)CE of normal form games in inverse polynomial accuracy in polynomial time via an LP.

\begin{table}[t]
\sparsetablesetup
\begin{sparsetable}
\playersrow{Two players}
$T=O(1)$ & \cellcolor{newalg}\Ez,~${T=O(1/\varepsilon)}$ [\cref{thm:cce-bimatrix}] & \Op & \Op \\ \hline
$T=N^{o(1)}$ & \cellcolor{newalg}\Ez,~${T=O(1/\varepsilon)}$ [\cref{thm:cce-bimatrix}] & \cellcolor{newalg}\Ez,~${T=O(1/\varepsilon)}$ [\cref{thm:cce-bimatrix}] & \Op \\ \hline
\playersrow{Three players}
$T=O(1)$ & \Op
& \cellcolor{newhard}\Hd$^{\dagger}$ if $\varepsilon\leq e^{-(\log N)^b}$ [\cref{thm:threeqp}]\nx
& \cellcolor{newhard}\Hd: PPAD-complete [\cref{thm:three}] \\ \hline
$T=N^{o(1)}$ & \Ez,~${T=O(\log m/\varepsilon^2)}$~\citep{BL06}
& \cellcolor{newhard}\Ez,~${T=O(\log m/\varepsilon^2)}$~\citep{BL06}\nx
  \Hd$^{\dagger}$ if $T\leq e^{(\log N)^a}$ and $\varepsilon\leq e^{-(\log N)^b}$, $a<b$ [\cref{thm:threeqp}]\nx 
& \cellcolor{newhard}\Hd$^{\dagger}$ if $T\leq e^{(\log N)^a}$ [\cref{thm:threeqp}]\nx \\ \hline
\end{sparsetable}
\caption{Complexity of computing a $T$-sparse $\varepsilon$-approximate coarse correlated equilibrium (CCE) of a normal-form game of encoding length $N$ with at most $m$ actions per player (with $T\geq 2$, since for $T=1$ we get a NE).
$^{\dagger}$No quasipolynomial-time algorithm unless $\mathrm{PPAD}\subseteq\mathrm{QP}$.
\Op: neither is known.
The \Ez{} and \Hd{} entries for three players also hold for more players.
}
\label{tab:cce}
\end{table}

\begin{table}[t]
\sparsetablesetup
\begin{sparsetable}
\playersrow{Two players}
$T=O(1)$ & \cellcolor{newalg}\Ez,~${T=\twr(O(1/\varepsilon))}$ [\cref{thm:ce-nf}]
& \cellcolor{newhard}\Hd$^{\dagger\ddagger}$ if $\varepsilon\leq e^{-(\log N)^b}$ [\cref{thm:twoqp}]\nx 
& \cellcolor{newhard}\Hd$^{\ddagger}$: PPAD-complete [\cref{thm:two}] \\ \hline
$T=N^{o(1)}$ & \cellcolor{newalg}\Ez,~${T=\twr(O(1/\varepsilon))}$ [\cref{thm:ce-nf}]
& \cellcolor{newhard}\Ez{} if $1/\varepsilon=o(\log N/\log\log N)$ \mbox{\citep{DDFG24,PR24swap}}\nx
  \Hd$^{\dagger\ddagger}$ if $T\leq e^{(\log N)^a}$ and $\varepsilon\leq e^{-(\log N)^b}$, $a<b$ [\cref{thm:twoqp}]\nx 
& \cellcolor{newhard}\Hd$^{\dagger\ddagger}$ if $T\leq e^{(\log N)^a}$ [\cref{thm:twoqp}]\nx \\ \hline
\playersrow{Three players}
$T=O(1)$ & \Op
& \cellcolor{newhard}\Hd$^{\dagger}$ if $\varepsilon\leq e^{-(\log N)^b}$ [\cref{thm:threeqp}]\nx
& \cellcolor{newhard}\Hd: PPAD-complete [\cref{thm:three}] \\ \hline
$T=N^{o(1)}$ & \Ez,~${T=\mathrm{polylog}(m)}$ \mbox{\citep{DDFG24,PR24swap}}
& \cellcolor{newhard}\Ez{} if $1/\varepsilon=o(\log N/\log\log N)$ \mbox{\citep{DDFG24,PR24swap}}\nx
  \Hd$^{\dagger}$ if $T\leq e^{(\log N)^a}$ and $\varepsilon\leq e^{-(\log N)^b}$, $a<b$ [\cref{thm:threeqp}]\nx 
& \cellcolor{newhard}\Hd$^{\dagger}$ if $T\leq e^{(\log N)^a}$ [\cref{thm:threeqp}]\nx \\ \hline
\end{sparsetable}
\caption{Complexity of computing a $T$-sparse $\varepsilon$-approximate correlated equilibrium (CE), with the notation of \cref{tab:cce}.
$^{\ddagger}$Assuming PCP-for-PPAD (\cref{ass:pcp}).
$\twr(k)$ is a tower of $k$ twos. The swap-regret dynamics of~\citep{DDFG24,PR24swap} output, in time polynomial in $N$ and $T$, a mixture of $T=(\log m/\varepsilon)^{O(1/\varepsilon)}$ product distributions, which is $\mathrm{polylog}(m)$ for constant $\varepsilon$, and $N^{o(1)}$ if $1/\varepsilon=o(\log N/\log\log N)$.
}
\label{tab:ce}
\end{table}
\subsection{Technical overview}\label{sec:overview}

\subsubsection{Lower bounds}\label{sec:overview-lower}

\begin{figure}[t]
\centering
\begin{tikzpicture}[
  box/.style={draw, rounded corners=2pt, align=center, font=\footnotesize, inner sep=3pt,
              minimum height=1.15cm, text width=2.7cm, fill=PineGreen!5},
  arr/.style={-{Stealth[length=2mm]}, semithick},
  lab/.style={font=\scriptsize, align=center}]
\node[box] (G) {Bayesian game $G$\\ (hard source problem)};
\node[box, right=1.12cm of G] (Gam) {repeated game $\Gamma$\\ ($H=O(\log T)$ rounds)};
\node[box, right=1.12cm of Gam] (NF) {normal-form game\\ (transcripts, audits)};
\node[box, right=1.12cm of NF] (mu) {$T$-sparse $\varepsilon$-(C)CE $\mu$};
\node[box, below=1.0cm of mu] (x) {reference profile $x$\\ (computed from $\mu$)};
\node[box, below=1.0cm of G] (sol) {some $y^\sigma$ solves\\ the source problem};
\draw[arr] (G) -- node[lab, above]{repeat} (Gam);
\draw[arr] (Gam) -- node[lab, above]{encode} (NF);
\draw[arr] (NF) -- node[lab, above]{solve} (mu);
\draw[arr] (mu) -- node[lab, right]{sparsity\\ (\cref{lem:reference})} (x);
\draw[arr] (x) -- node[lab, above]{else: contradiction with the (C)CE property of $\mu$}
                  node[lab, below]{(\cref{prop:measure,lem:transfer,prop:three,prop:two})} (sol);
\end{tikzpicture}
\caption{Structure of the reductions. The reference profile $x$ plays a Bayesian profile $y^\sigma$ of $G$ at every history $\sigma$, and one of them can be found by checking all histories. If none of them solves the source problem, then some player has a profitable one-round deviation against $x$ at every history; the change of measure of \cref{prop:measure} and the transfer lemma (\cref{lem:transfer}) turn it into a deviation against $\mu$ that violates the (C)CE inequalities (\cref{prop:three,prop:two}).}
\label{fig:reduction}
\end{figure}
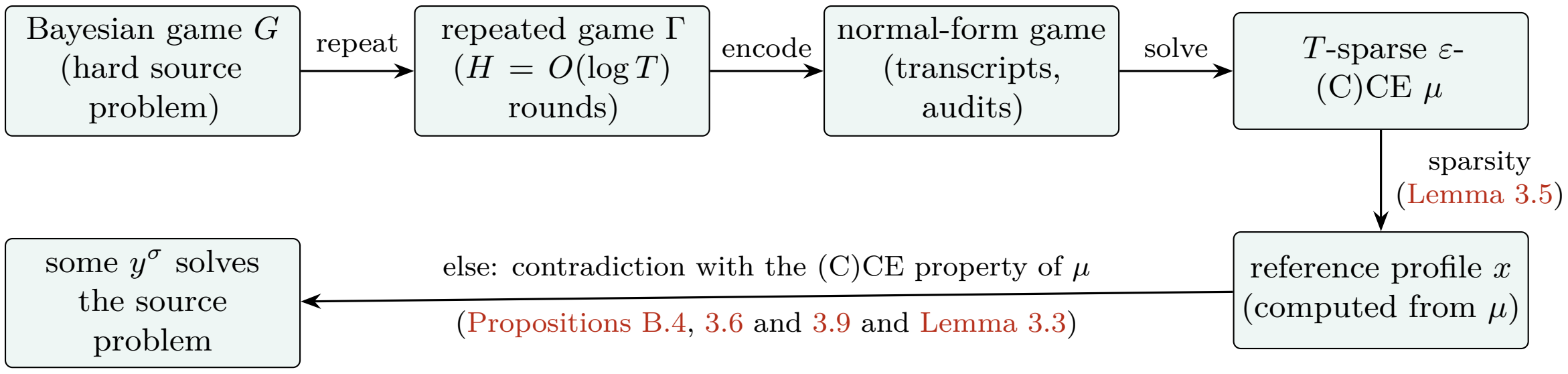

\paragraph{Previous approaches.} The framework of~\cite{FGK} for Markov games, developed further for extensive-form games by~\cite{AKSZ24,PR}, connects the hardness of computing sparse CCE to lower bounds for learning. The reductions construct a game that sequentially repeats a source game whose approximate Nash equilibria are hard to compute. Repetition allows the players to use past observations to learn the latent component of a sparse mixture, which breaks the correlation and makes it possible to extract an approximate Nash equilibrium of the source game. A central obstacle is that repetition creates new equilibria: threats of future retaliation can sustain Nash equilibria of the repeated game, and hence also CCE, in which the play of a round need not be an approximate equilibrium of the source game. To address this, these constructions add a \emph{kibitzer} player, a notion introduced by~\cite{FolkThm} to prove that computing Nash equilibria of repeated games is PPAD-hard. The kibitzer suggests an one-round deviation for a player and receives, from that player, the gain the deviation would yield. \cite{PR} strengthen this approach by starting from the PPAD-hard problem of computing an approximate Bayesian Nash equilibrium with small regret at every type. When one tries to apply these techniques to normal-form games, many difficulties arise: the repeated game must be encoded efficiently as a normal-form game, the encoding must not create new equilibria, and (for the CE case) one must find a way to avoid spurious equilibria in the repeated game without the kibitzer. \Cref{fig:reduction} summarizes our reductions.

\paragraph{Source problems.} Both reductions start from a two-player Bayesian game $G$ (\cref{sec:bayesian}): nature draws a type profile $\theta=(\theta_1,\theta_2)\sim\rho$, each player $i$ observes only its type $\theta_i$ and chooses an action $a_i$, and receives $u_i(\theta,a)$. A \emph{Bayesian profile} $y$ assigns a mixed action to each type. The \emph{regret} of a type is its largest gain from switching to a fixed action, and the \emph{ex-ante regret} $\Reg(y)$ averages the regrets of each player's types under the prior and adds up the two players. For suitable constants $\varepsilon_0,\gamma\in(0,1)$, the following two problems are PPAD-hard (\cref{lem:source}), the second under PCP-for-PPAD: (a)~computing an \emph{every-type-$\varepsilon_0$ Bayesian Nash equilibrium} (BNE), in which every type has regret at most $\varepsilon_0$~\citep{Rub18}, and (b)~computing a Bayesian profile $y$ with $\Reg(y)\leq\gamma$. Our three-player reduction uses (a), and our two-player reduction uses (b).

\paragraph{Encoding one round.} A pure strategy of a Bayesian game assigns an action to every type, so there are exponentially many of them (in the game's representation). Instead, similar to rescaled sequence-form strategies, an action of player $i$ in our normal-form game is a single pair $(q_i,\alpha_i)\in\Theta_i\times A_i$ of a \emph{query} and an \emph{answer}, which we read as \textit{``if my type is $q_i$, then I play $\alpha_i$''}. The payoffs of the normal-form game are meant to simulate $G$ and perhaps the most natural way to do this is the following: nature draws $\theta\sim\rho$, and if both queries match the realized types, the players play their answers and receive $u_i(\theta,\alpha)$; otherwise, every player receives $0$. If the pairs are drawn independently from $p_1$ and $p_2$, the simulation succeeds and produces the types $\theta$ and the actions $a$ with probability
\[
 \rho(\theta)\,p_1(\theta_1,a_1)\,p_2(\theta_2,a_2)
 =p_1(\theta_1)\,p_2(\theta_2)\cdot
 \rho(\theta)\,y_1(a_1\mid\theta_1)\,y_2(a_2\mid\theta_2),
\]
where $p_i(\theta_i)$ is the probability that player $i$ queries $\theta_i$, and $y_i(\cdot\mid\theta_i)$ is the conditional law of its answer given this query. So the simulation reproduces play of $G$ under the Bayesian profile $y$, up to the factor $p_1(\theta_1)\,p_2(\theta_2)$. If the queries are uniform, this factor is the constant $\lambda=1/(|\Theta_1||\Theta_2|)$, and conditionally on success, the simulated outcome has the law of play of $G$ under $y$.

\paragraph{Causality constraints and audits.} The simulation is thus faithful as long as the mixed strategies satisfy the linear \emph{causality constraints} $p_i(q)=1/|\Theta_i|$. Nothing in a normal-form game forces a player to satisfy linear constraints, and a player may even prefer to violate them, for example by querying more often the types at which it earns more. We enforce them with optional \emph{audits}: zero-sum side payments in which another player bets, with a large weight $W$, on whether player $i$ queries a type $q$ more or less often than a uniform query would. A player whose queries are uniform and independent pays nothing in expectation, whereas a violation of size $\eta$ can be charged $W\eta$; so in an approximate (C)CE, the constraints hold up to a small error (\cref{lem:audit3,lem:audit2}). Audits are similar in spirit to the generalized Matching Pennies game of~\cite{DGP}, although the constructions are quite different. Since a (C)CE may correlate the players, the constraints must hold even conditionally on the recommendation of another player; otherwise, uniform but correlated queries could bias the simulated types. So an audit of player $i$ bets on its query jointly with the action of another player $k$. With three players, the third player audits and names the action of $k$; with two players, the auditor is $k$ itself, which chooses its audit as a function of its own recommendation, as is possible in a CE but not in a CCE.

\paragraph{Repetition and transcripts.} If the (C)CE were a product distribution, its one-player marginals would describe its play, and a single round would suffice. For larger sparsity, our reductions repeat $G$ for $H=O(\log T)$ rounds with fresh types. Pairs become \emph{transcripts}, which list one query and one answer for every round; the round-$h$ query records what is new in a player's round-$h$ observation, namely the outcome of round $h-1$ and the type of round $h$, so there are polynomially many transcripts when $H$ is constant. The causality constraints now require each query to be uniform and independent of the preceding query--answer pairs. Independent causal transcripts are simulated exactly, up to an inverse-polynomial success probability $\lambda$ (\cref{lem:represent}), and nearly causal transcripts almost exactly (\cref{lem:nearcausal}).

\paragraph{Sparsity and the reference profile.} Let $\mu$ be a $T$-sparse approximate (C)CE of the normal-form game. From its one- and two-player marginals, we compute a strategy profile $x$ of the repeated game, the \emph{reference profile}; at every history $\sigma$, $x$ plays a Bayesian profile $y^\sigma$ of $G$. There are polynomially many histories, so it suffices to show that some $y^\sigma$ solves the source problem. If none does, then at every history, some player has a one-round deviation that is profitable against $x$. We must show that this deviation remains profitable when the other players follow $\mu$, which may correlate them, instead of $x$. When $\mu$ is a general distribution this is not always the case, and this is the point where sparsity helps. Let $\nu_{ik}$ be the joint law of the transcripts recommended to players $i$ and $k$. For uniform mixtures of $T$ product distributions, $\nu_{ik}\leq T\,\nu_i\otimes\nu_k$, but for arbitrary weights the ratio is unbounded. Instead, we use that the conditional laws of $i$'s transcript given $k$'s transcript are the normalized columns of the matrix $\nu_{ik}$, whose rank is at most $T$ because $\mu$ is $T$-sparse (\cref{lem:rank-sparsity}). By a barycentric spanner argument~\citep{AK08}, these conditional laws are all dominated by twice the sum of at most $T$ of them, which we can find in polynomial time (\cref{lem:rank}). Mixing these few conditional laws with the marginals and the uniform law, after making their queries uniform, gives causal laws $\widehat\nu_j$ with $\nu_{ik}\leq18T\,\widehat\nu_i\otimes\widehat\nu_k$ (\cref{lem:reference}), and $x$ is their decoding. In the three-player reduction, we apply this pairwise domination
after one player deviates. If player $j$ independently draws its
transcript from $\enc(x_j^\dagger)$, the resulting transcript law is
\(
 \pi_j=\enc(x_j^\dagger)\otimes\nu_{ik},
\)
where $i,k$ are its opponents. Once the audits enforce near causality,
\cref{prop:measure} gives $P_j\leq36T\,Q_j$, where $P_j$ is the law
of simulated play conditional on success under $\pi_j$, and $Q_j$
is the law of play under $(x_j^\dagger,x_{-j})$. In the two-player
reduction, the pairwise transcript law is the full transcript law,
so the same argument gives $P\leq36T\,Q_x$ directly.

For either comparison, write $P\leq CQ$ with $C=O(T)$. Simulating for a single
round, such a density bound would not be enough: $P$ could be $Q$
conditioned on an event of probability $1/C$ on which the deviation
loses. With repetition, the chain rule splits the relative entropy
$\KL(P\|Q)\leq\log C$ among the rounds. Thus, if a bounded one-round
payoff or gain has conditional expectation at least $\beta$ at
every history under $Q$, its average expectation under $P$ is at
least $\beta-\sqrt{2\log(C)/H}$ (\cref{lem:transfer}).
This is why $H=O(\log(2T))$ rounds suffice.

\paragraph{Three players.} We use the kibitzer game of~\cite{PR}: in every round, the kibitzer chooses a \emph{challenge} $(i,\theta_i,c)$, which fixes the type of player $i$ to $\theta_i$, and it receives the gain of this type from switching to the action $c$, which player $i$ pays. If no $y^\sigma$ is an every-type-$\varepsilon_0$ BNE, then at every history, some type has regret more than $\varepsilon_0$, so a kibitzer that challenges it earns more than $\varepsilon_0$ in this round against $x$, while players $1$ and $2$ lose nothing by best responding (\cref{lem:certificate}). Consider the three deviations in which each player draws its transcript from the encoding of its strategy above (independently of its recommendation) and audits nobody. The players ignore the recommendations, so the CCE inequalities apply to them, and their utilities are just their simulation payoffs. By the density bound and \cref{lem:transfer}, together they earn a constant fraction of $\lambda\varepsilon_0$. But the normal-form game is zero-sum, so the equilibrium payoffs add up to zero, and the CCE inequalities let the three deviations earn at most $3\varepsilon$ together. Taking $\varepsilon$ a small constant multiple of $\lambda\varepsilon_0$ gives a contradiction (\cref{prop:three}).

\paragraph{Two players.} Without a kibitzer, the repeated game plays $G$ in every round, and each player can only collect its own gain from best responding. At a history $\sigma$, the expected gains of the two players add up to $\Reg(y^\sigma)$, which is why we start from problem (b). If $\Reg(y^\sigma)>\gamma$ at every history, then by \cref{lem:transfer}, some player $i$ and round $r$ have a large expected gain, under the simulated play of $\mu$, from replacing the round-$r$ action of $i$ by its best response to $x$. The game is no longer zero-sum, so we must compare this gain with the payoff of player $i$ under $\mu$ itself, as its CE inequality does. We therefore turn it into a CE deviation of player $i$, a \emph{swap}, which keeps the recommended transcript and replaces only its round-$r$ answer. Changing one action changes the later histories, and hence the later payoffs, arbitrarily; we make this effect negligible by weighting the payoff of round $h$ by $\zeta^h$, with $\zeta$ a small constant multiple of $\gamma$ (\cref{lem:swaplower}). A swap also changes the transcript that the opponent audits, so the CE inequality of $i$ bounds only the gain minus the extra audit payments. The opponent could collect these payments itself by modifying its recommended audit, so its own CE inequality bounds them too, provided that the audited tests are closed under swaps; this holds for audits of \emph{patterns}, prefixes in which some answers are left unspecified (\cref{lem:swapupper}).

\paragraph{Growing sparsity.} For constant sparsity, $H$ is a constant and the normal-form game has polynomial size. For \cref{thm:threeqp,thm:twoqp}, we let $H$ grow polylogarithmically with $|G|$: the game then has size $\exp(O(H\log|G|))$, the reduction works at accuracy $\exp(-O(H\log|G|))$, and it handles every $T$ with $\log T=O(H)$. Padding the game with copies of actions, which preserves accuracy and sparsity (\cref{lem:padding}), sets its encoding length to the desired value.

\subsubsection{Upper bounds}\label{sec:overview-upper}


\paragraph{Sparse CCE.} The classical way to obtain a sparse CCE is to run independent no-regret dynamics, as discussed above. Our key observation is that in two-player games, an algorithm can instead simultaneously pick the strategies of the two players and this gives more control over the CCE gaps. Our algorithm generates strategy pairs $(\x\ind{t},\y\ind{t})$ for $t=1,\ldots,T$, in which $\x\ind{t+1}$ is a best response to $\y\ind{t}$, and $\y\ind{t}$ balances the utility $\UY(\x\ind{t},\y\ind{t})$ of player~$2$ against the suboptimality gap of player~$1$, that is, the gain of this best response; this is formalized as the saddle-point problem~\eqref{eq:cce-saddle-function}. A telescoping argument then bounds a \emph{weighted} sum of the CCE gaps of the two players (\cref{prop:weighted-CCE}). A second step mixes two such distributions into an approximate CCE, as detailed in \cref{sec:cce}.

\paragraph{Sparse CE by support expansion.} For CE, our algorithm maintains a finite set $\D$ of mixed strategies of player~$1$, the \emph{support}, and solves the linear program for CE restricted to distributions of the form $\sum_t\x\ind{t}\otimes w_t$, with $\x\ind{t}\in\D$ and arbitrary nonnegative vectors $w_t$. If the restricted optimum has total CE gap at most $\varepsilon$, the algorithm returns it; by definition, it is $|\D|$-sparse. Otherwise, linear programming duality gives a pair $(\Phi,\Psi)$ of deviations of the two players whose total gain exceeds $\varepsilon$ at every pair $(\x,\y)$ with $\x\in\D$~\eqref{eq:ce-cert}, and the algorithm adds the strategies $\Phi(\D)$ to the support. The main technical step is to show that the algorithm terminates after a number of rounds that depends only on $\varepsilon$. Every round that does not terminate gives a system of inequalities~\eqref{eq:ramsey-system} on the utility values $\UX(\Phi(\x),\y)$, $\UY(\x,\Psi(\y))$, $\UX(\x,\y)$, and $\UY(\x,\y)$. The proof colors every set of rounds by the rounded utility values of the strategies obtained by composing their deviations, and applies Ramsey's theorem (\cref{sec:ramsey}). For general games, the corresponding linear program is infinite-dimensional, and we use the finiteness of the support $\D$ to solve approximate versions of both the primal and the dual problem (\cref{app:general-ce}).

\subsection{Further related work}

\paragraph{Correlated equilibria beyond normal-form games.} In an explicitly given normal-form game, unconstrained (C)CE are the solutions of an LP, so the hardness in \cref{thm:three,thm:two} comes entirely from the sparsity constraint. When players have exponentially many pure strategies, as in extensive-form games, computing even a single normal-form CE was a long-standing open problem~\citep{PR08}; for constant accuracy, the fast swap-regret algorithms of \cite{DDFG24} and \cite{PR24swap} give a PTAS. On the hardness side, \cite{ADFGSZ26beyond} show that computing a CE of a two-player concave quadratic game is as hard as finding the fixed point of a contraction. Very recently, \cite{ADFGSZ26fixed} showed that computing an approximate CE of a polytope game is PPAD-complete, via \emph{fixed sets}.

\paragraph{Lower bounds for games.} \cite{Pap94} introduced PPAD to capture total search problems whose solutions are guaranteed by a parity argument on directed graphs. Computing a Nash equilibrium is PPAD-complete already in two-player normal-form games~\citep{DGP,CDT}, and PPAD-hardness has since been shown for equilibria in markets~\citep{CDDT09,VY11,CPY13} and stochastic games~\citep{DGZ23}, as well as for constrained min-max optimization~\citep{DSZ21}. Approximation helps only to a limited extent: Nash equilibria remain PPAD-hard at constant accuracy in polymatrix games~\citep{Rub18,DFHM22} and Bayesian games~\citep{Rub18}. For sparse equilibria of normal-form games, \cite{AKS25} prove hardness of computing sparse approximate CCE with near-optimal welfare and Sum-of-Squares lower bounds for sparse CE without welfare constraints.

\subsection{Organization}

\Cref{sec:preliminaries} sets the notation and the definitions of sparse (coarse) correlated equilibria, Bayesian games, and the two-player games of our algorithms. \Cref{sec:lower} proves \cref{thm:three}, and \cref{app:lower,sec:two,app:qp} contain the remaining proofs of the hardness results, including \cref{thm:two} (\cref{sec:two}) and \cref{thm:threeqp,thm:twoqp} (\cref{app:qp}). \Cref{sec:upper} presents the algorithms and proves \cref{thm:cce-bimatrix,thm:ce-nf}; \cref{app:general-cce} proves \cref{thm:cce}, \cref{sec:ramsey} proves the Ramsey-theoretic bound on the number of rounds (\cref{prop:ramsey}), and \cref{app:general-ce} proves \cref{thm:ce-general}. \Cref{sec:conclusion} discusses open problems.

\section{Notation and preliminaries}\label{sec:preliminaries}

\subsection{Notation}\label{sec:notation}

For a finite set $S$, we write $\Delta(S)$ for the set of probability distributions on $S$, and $[k]=\{1,\ldots,k\}$. We compare distributions and other nonnegative functions pointwise: $p\leq Cq$ means that $p(s)\leq Cq(s)$ for every $s$. We write $\norm{p-q}=\sum_s|p(s)-q(s)|$ and $\nrm{\cdot}$ for the Euclidean norm, $p\otimes q$ for the product distribution $(p\otimes q)(a,b)=p(a)q(b)$, $\delta_s$ for the point mass at $s$, $\ind\{E\}$ for the indicator of an event $E$, and $[x]_+=\max\{x,0\}$. The logarithm $\log$ is natural, and $\log_2$ is in base $2$. Towers are defined by $\twr_1(x)=x$ and $\twr_{i+1}(x)=2^{\twr_i(x)}$, and $\twr(k)=\twr_{k+1}(1)$ is a tower of $k$ twos, so that $\twr(0)=1$ and $\twr(k+1)=2^{\twr(k)}$.

\subsection{Normal-form games and sparse equilibria}\label{sec:normal-form}

A \emph{normal-form game} has finitely many players $j$, a finite action set $B_j$ for each player, and utilities $U_j:B\to\mathbb R$, where $B=\prod_jB_j$ is the set of action profiles; a \emph{bimatrix game} is a two-player normal-form game. We write $m=\max_j|B_j|$ for the largest number of actions of a player, and $N$ for the encoding length of the game. Our complexity results concern games with utilities in $[0,1]$, so that the accuracy $\varepsilon$ below is measured on this scale.

We view a distribution $\mu\in\Delta(B)$ as a mediator who draws an action profile $b\sim\mu$ and privately recommends $b_j$ to each player $j$. We write $U_j(\mu)=\E_{b\sim\mu}[U_j(b)]$, $\mu_j$ for the marginal law of $b_j$, $\mu_{-j}$ for the marginal law of the opponents' actions $b_{-j}$, and $\mu_{ik}$ for the joint law of $(b_i,b_k)$, for two players $i\neq k$; we also view $\mu_{ik}$ as a matrix with rows indexed by $B_i$ and columns indexed by $B_k$.

\begin{definition}[Approximate CCE and CE]\label{def:cce-ce}
Let $\mu\in\Delta(B)$. The \emph{CCE gap} of player $j$ is its largest gain from a deviation that ignores its recommendation, and its \emph{CE gap} is its largest gain from a deviation that depends on its recommendation:
\begin{align*}
 \CCEGap_j(\mu)&=\max_{D_j\in\Delta(B_j)}U_j(D_j,\mu_{-j})-U_j(\mu),\\
 \CEGap_j(\mu)&=\max_{\phi_j}\E_{b\sim\mu}\,\E_{b_j'\sim\phi_j(b_j)}\bigl[U_j(b_j',b_{-j})\bigr]-U_j(\mu),
\end{align*}
where $U_j(D_j,\mu_{-j})$ is the expected utility of $j$ when it plays an action drawn from $D_j$, independently of $b_{-j}\sim\mu_{-j}$, and $\phi_j$ ranges over the maps that assign to each $b_j\in B_j$ a distribution $\phi_j(b_j)\in\Delta(B_j)$. For $\varepsilon\geq0$, $\mu$ is an \emph{$\varepsilon$-approximate coarse correlated equilibrium} ($\varepsilon$-CCE) if $\CCEGap_j(\mu)\leq\varepsilon$ for every player $j$, and an \emph{$\varepsilon$-approximate correlated equilibrium} ($\varepsilon$-CE) if $\CEGap_j(\mu)\leq\varepsilon$ for every player $j$.
\end{definition}

The CE gap is nonnegative (take $\phi_j(b_j)=\delta_{b_j}$), whereas the CCE gap may be negative; every $\varepsilon$-CE is an $\varepsilon$-CCE, since we can take $\phi_j$ constant. A computational problem asks for an \emph{inverse-polynomially approximate} equilibrium if it asks for an $\varepsilon$-approximate one with $\varepsilon=1/p(N)$, for some polynomial $p$ that may depend on fixed parameters such as $T$ below.

\begin{definition}[Sparsity]\label{def:sparse}
A distribution $\mu\in\Delta(B)$ is \emph{$T$-sparse} if it is a mixture of $T$ product distributions:
\begin{equation}\label{eq:sparse}
 \mu=\sum_{t=1}^Tw_t\bigotimes_{j}p_j^{(t)},
 \qquad w\in\Delta([T]),\quad p_j^{(t)}\in\Delta(B_j).
\end{equation}
We call the product distributions $\bigotimes_jp_j^{(t)}$ the \emph{components} of $\mu$, and $w_t$ their \emph{weights}, which may be zero or arbitrarily small.
\end{definition}

A $1$-sparse distribution is a product distribution, so a $1$-sparse $\varepsilon$-CE or $\varepsilon$-CCE is an $\varepsilon$-Nash equilibrium; a $T$-sparse distribution is also $T'$-sparse for every $T'\geq T$. The works~\cite{FGK,AKSZ24,PR} define sparsity with uniform weights $w_t=1/T$ (\cite{PR} call $T$ the \emph{rank} of the mixture); every uniform mixture is a mixture, so our hardness results also hold for that definition. A $T$-sparse distribution is represented by its weights and components, as in the algorithms of \cref{sec:upper}; our hardness results also hold if it is given by its table of probabilities, which has as many entries as each payoff table.

The next lemma is the only property of sparsity that our hardness proofs use. Here $\rank$ is the rank of a real matrix.

\begin{lemma}[Sparsity bounds rank]\label{lem:rank-sparsity}
If $\mu$ is $T$-sparse, then $\rank\mu_{ik}\leq T$ for all players $i\neq k$.
\end{lemma}

\begin{proof}
By~\eqref{eq:sparse}, $\mu_{ik}=\sum_{t=1}^Tw_t\,p_i^{(t)}\bigl(p_k^{(t)}\bigr)^{\mathsf T}$ is a sum of $T$ matrices of rank at most one. Rank is subadditive, since the column space of a sum of matrices is contained in the sum of their column spaces; so $\rank\mu_{ik}\leq T$.
\end{proof}

\subsection{Bayesian games}\label{sec:bayesian}

A two-player, two-action \emph{Bayesian game} $G$ has finite type sets $\Theta_1,\Theta_2$, action sets $A_1=A_2=\{0,1\}$, a prior $\rho\in\Delta(\Theta_1\times\Theta_2)$ whose marginals $\rho_1,\rho_2$ are positive, and utilities $u_i(\theta,a)\in[0,1]$ for $i\in\{1,2\}$; $|G|$ denotes its encoding length. Nature draws a type profile $\theta=(\theta_1,\theta_2)\sim\rho$, and each player $i$ observes only its own type $\theta_i$ before choosing an action $a_i$. We write $i'$ for the opponent of player $i$, $\rho(\cdot\mid\theta_i)$ for the conditional law of $\theta_{i'}$ given $\theta_i$, and $a^{i\leftarrow c}$ for the action profile $a=(a_1, a_2)$ with $a_i$ replaced by $c$.

A \emph{Bayesian profile} $y=(y_1,y_2)$ assigns a mixed action $y_i(\theta_i)\in\Delta(A_i)$ to every type $\theta_i$. The \emph{regret} of a type is the most it can gain by switching to a fixed action,
\[
 \Reg_i(y;\theta_i)=\max_{c\in A_i}\E\bigl[u_i(\theta,a^{i\leftarrow c})-u_i(\theta,a)\bigr],
\]
where the randomness is over $\theta_{i'}\sim\rho(\cdot\mid\theta_i)$ and $a\sim y_1(\theta_1)\otimes y_2(\theta_2)$. The profile $y$ is an \emph{every-type-$\varepsilon$ Bayesian Nash equilibrium} (BNE) if every type of every player has regret at most $\varepsilon$. Its \emph{ex-ante regret} is $\Reg(y)=\sum_{i\in\{1,2\}}\E_{\theta_i\sim\rho_i}[\Reg_i(y;\theta_i)]$.

\subsection{The PCP-for-PPAD conjecture}\label{sec:pcp}

Our two-player hardness results assume the PCP-for-PPAD conjecture of~\cite{BPR16}, in its $(\varepsilon,\delta)$-weak NE form (see also \cite[Conjecture~5.0.3]{Rub17}).\footnote{OpenAI has recently claimed a \href{https://github.com/openai/math/tree/main/preprints/The-PCP-for-PPAD-conjecture-a-quasilinear-reduction-September-25-2026}{proof} of the PCP-for-PPAD conjecture; we do not use this claim as an established theorem until it has been verified by human experts.} The conjecture concerns bipartite polymatrix games, in which there is a two-player game on each edge of a bipartite graph of maximum degree three, each vertex chooses one mixed action that it uses in all its incident games, and its utility is one third of the sum of its utilities in these games.

\begin{assumption}[PCP-for-PPAD]\label{ass:pcp}
There are constants $\varepsilon_*,\delta_*\in(0,1)$ such that the following problem is PPAD-hard: given a bipartite polymatrix game of maximum degree three with two actions per vertex, find a mixed profile in which all but a $\delta_*$ fraction of the vertices have regret at most $\varepsilon_*$.
\end{assumption}

\section{Hardness of sparse equilibria}\label{sec:lower}

In this section, we prove \cref{thm:three}; the omitted proofs are in \cref{app:lower}, and the proofs of \cref{thm:two,thm:threeqp,thm:twoqp} are in \cref{sec:two,app:qp}. \Cref{sec:overview-lower} gives an informal overview, and \Cref{fig:reduction} summarizes the reduction. We start from a two-player Bayesian game $G$ whose approximate equilibria are PPAD-hard to compute (\cref{sec:source}), build a repeated game $\Gamma$ that plays a variant of $G$ for $H=O(\log T)$ rounds (\cref{sec:repeated}), and encode $\Gamma$ as a normal-form game, of polynomial size for constant $T$ (\cref{sec:encoding}). From the one- and two-player marginals of a $T$-sparse approximate equilibrium $\mu$ of this game, we compute a single strategy profile $x$ of $\Gamma$, the \emph{reference profile}, which induces a Bayesian profile of $G$ at every history. If none of these Bayesian profiles solves the source problem, then at every history, some player can gain a constant amount in the current round by deviating from $x$. The main step of the proof shows that these one-round deviations remain profitable when the other players follow $\mu$ instead of $x$, which contradicts the equilibrium property of $\mu$ (\cref{sec:three,sec:two}).

\subsection{Source problems}\label{sec:source}

Our reductions start from the two problems of \cref{lem:source} below, which concern the regret notions of \cref{sec:bayesian}; the second one is hard under the PCP-for-PPAD conjecture (\cref{ass:pcp}).

\begin{lemma}[Source problems]\label{lem:source}
There are rational constants $\varepsilon_0, \gamma \in(0,1)$ such that the following problems on two-player, two-action Bayesian games are PPAD-hard, the second under \cref{ass:pcp}:
\begin{enumerate}
\item[(a)] computing an every-type-$\varepsilon_0$ BNE;
\item[(b)] computing a Bayesian profile $y$ with $\Reg(y)\leq\gamma$.
\end{enumerate}
\end{lemma}

Part~(a) is due to~\cite{Rub18}; for part~(b), a construction of~\cite{Rub18} makes the ex-ante regret proportional to the total regret of the vertices of a polymatrix game (\cref{app:source}).

\subsection{Repeated games and the role of sparsity}\label{sec:repeated}

\paragraph{Repeated games.} A repeated game $\Gamma$ is played for $H$ rounds. In each round, nature and the players move in a fixed order, each player moving once; a moving player observes the \emph{history}, which consists of the outcomes of the earlier rounds, and a private signal determined by the earlier moves of the round, but not these moves themselves. At the end of the round, its \emph{outcome}, which records all its moves, becomes public. A \emph{play} is a sequence of outcomes $\omega=(o_1,\ldots,o_H)\in\Omega$. Let $\mathcal O$ be the finite set of outcomes of a round, and $\Theta_j$ and $A_j$ the finite sets of private signals (a single dummy signal if $j$ has none) and of actions of player $j$. We write $\sigma_h=(o_1,\ldots,o_{h-1})$ for the history before round $h$, and $\theta_{j,h}(\omega)$ and $a_{j,h}(\omega)$ for the signal and the action of player $j$ in round $h$ of $\omega$; we call $(\sigma_h,\theta_{j,h}(\omega))$ its round-$h$ \emph{observation}. Player $j$ receives a payoff $\Gamma_j(\omega)\in[-1,1]$. A \emph{legal strategy} $x_j$ assigns a mixed action $x_j(\cdot\mid\sigma,\theta)\in\Delta(A_j)$ to every round $h$, history $\sigma\in\mathcal O^{h-1}$, and signal $\theta\in\Theta_j$, and a profile $x$ of legal strategies induces the law of play
\begin{equation}\label{eq:play}
 Q_x(\omega)=\nat(\omega)\prod_{h=1}^H\prod_{j}
 x_j\bigl(a_{j,h}(\omega)\mid\sigma_h,\theta_{j,h}(\omega)\bigr),
\end{equation}
where $\nat(\omega)$ is the product of the probabilities of nature's moves along $\omega$.

\paragraph{Sparsity.} Our reductions compute a profile $x$ of legal strategies from an approximate equilibrium $\mu$ of a normal-form encoding of $\Gamma$ (the reference profile of \cref{sec:encoding}). If $\mu$ were a product distribution, $x$ would essentially describe its play. In general, the players' behavior under $\mu$ is correlated, while $x$ only records each player's average behavior, so a deviation that is profitable against $x$ may be unprofitable against $\mu$. Sparsity limits this correlation. For a uniform mixture of $T$ product distributions, $\mu_{ik}\leq T\,\mu_i\otimes\mu_k$, but no such bound holds for arbitrary weights, even for $T=2$.\footnote{The mixture of the point masses at $(0,0)$ and $(1,1)$, with weights $1-\eta$ and $\eta$, has $\mu_{12}(1,1)=\eta$ but $\mu_1(1)\,\mu_2(1)=\eta^2$.} Instead, we use that the conditional laws of $b_i$ given $b_k$ are normalized columns of the matrix $\mu_{ik}$, which has rank at most $T$ because $\mu$ is $T$-sparse (\cref{lem:rank-sparsity}). So these conditional laws lie in a linear space of dimension at most $T$, and the barycentric spanner argument of~\cite{AK08} gives the next lemma (proof in \cref{app:repeated}).

\begin{lemma}[Domination by few laws]\label{lem:rank}
Let $\mathcal C$ be a nonempty finite set of probability distributions on a finite set, and let $r$ be the dimension of the linear span of $\mathcal C$. Then there are $r$ laws $c_1,\ldots,c_r\in\mathcal C$ such that $c\leq2(c_1+\cdots+c_r)$ for every $c\in\mathcal C$. If the laws in $\mathcal C$ are rational, such laws can be computed in time polynomial in the encoding length of $\mathcal C$, even if $r$ is not bounded.
\end{lemma}

\paragraph{Repetition.} For a player who deviates from $x$, let $Q$ be the law of play when the other players follow $x$, and $P$ the law of play when they follow $\mu$ instead. \Cref{lem:rank} will give a density bound $P\leq CQ$ with $C=O(T)$. In a single round, this would not suffice: $P$ could be $Q$ conditioned on an event of probability $1/C$ on which the deviation performs badly. Over many rounds, however, the chain rule splits the relative entropy $\KL(P\|Q)\leq\log C$ among the rounds, so $P$ is close to $Q$ in most rounds, and Pinsker's inequality gives the next lemma (proof in \cref{app:repeated}). We use it with $C=36T$ and a horizon $H$ that is a large enough multiple of $\log(36T)$ (see~\eqref{eq:H3} and~\eqref{eq:H2}), so that its loss term is a small fraction of the gain.

\begin{lemma}[Transfer of one-round gains]\label{lem:transfer}
Let $P,Q\in\Delta(\Omega)$ satisfy $P\leq CQ$ for some $C\geq1$. Let $g$ be a function of a history and an outcome with values in $[-1,1]$, and let $\beta\in\mathbb R$ be such that $\E_Q[g(\sigma_h,o_h)\mid\sigma_h=\sigma]\geq\beta$ for every round $h$ and every realizable history $\sigma$ under $Q$. Then $\E_P\bigl[\frac1H\sum_{h=1}^Hg(\sigma_h,o_h)\bigr]\geq\beta-\sqrt{2\log(C)/H}$.
\end{lemma}

\subsection{Encoding and causality}\label{sec:encoding}

\paragraph{Transcripts.} A pure strategy of $\Gamma$ prescribes an action at each of the polynomially many observations, so there are exponentially many of them. Instead, each player chooses a \emph{transcript}, which lists one query and one action for each round, $z_j=(q_{j,1},\alpha_{j,1},\ldots,q_{j,H},\alpha_{j,H})$, and the normal-form game simulates $\Gamma$ with the transcripts. The round-$h$ \emph{query} records the part of an observation that is new in round $h$, a private signal and, from round $2$ on, an outcome of the previous round: $q_{j,1}\in\mathcal Q_{j,1}=\Theta_j$ and $q_{j,h}\in\mathcal Q_{j,h}=\mathcal O\times\Theta_j$ for $h\geq2$; the round-$h$ \emph{answer} is $\alpha_{j,h}\in A_j$. So the first $h$ queries record a round-$h$ observation, and the transcript reads \textit{``if my observation in round $h$ is the one recorded in my first $h$ queries, then I play $\alpha_{j,h}$''}. Let $Z_j$ be the set of transcripts of player $j$, $Z=\prod_jZ_j$, and $M=\max_j|Z_j|$; note that $|Z_j|=|A_j|^H|\Theta_j|^H|\mathcal O|^{H-1}$. A \emph{prefix} of length $h-1$ is a list of query--answer pairs for rounds $1,\ldots,h-1$, such as the first $h-1$ pairs $z_{j,<h}$ of $z_j$. Every play $\omega$ yields a transcript $z_j(\omega)$ of each player $j$, whose queries record the observations of $j$ in $\omega$ and whose answers are its actions in $\omega$; we write $z(\omega)=(z_j(\omega))_j$.

\paragraph{Simulation.} Given a transcript profile $z\in Z$, we play $\Gamma$ round by round, with nature's moves drawn as in $\Gamma$. When player $j$ is to move in round $h$, we check that its query $q_{j,h}$ records its actual signal and, if $h\geq2$, the actual outcome of round $h-1$. If the check passes, $j$ plays the answer $\alpha_{j,h}$; otherwise, the simulation stops and every player receives payoff $0$. If all checks pass, the simulation produces a play $\omega$, and every player $j$ receives $\Gamma_j(\omega)$; let $V_j(z)\in[-1,1]$ be its expected payoff over nature's moves. The simulation passes all checks and produces $\omega$ iff $z=z(\omega)$ and nature's moves are those of $\omega$. Hence, if the transcript profile is drawn from a law $\pi\in\Delta(Z)$, which may be correlated across players, then the simulation succeeds and produces $\omega$ with probability
\begin{equation}\label{eq:sim}
 \Qsim_\pi(\omega):=\nat(\omega)\,\pi\bigl(z(\omega)\bigr),
 \qquad\text{and}\qquad
 \E_{z\sim\pi}\bigl[V_j(z)\bigr]=\Qsim_\pi[\Gamma_j],
\end{equation}
where $\Qsim_\pi[f]=\sum_\omega\Qsim_\pi(\omega)f(\omega)$. We call the subprobability measure $\Qsim_\pi$ the \emph{simulated law of play}; it is linear and monotone in $\pi$.

\paragraph{Causal transcripts.} Comparing~\eqref{eq:sim} with~\eqref{eq:play}, the simulation reproduces play of $\Gamma$ if the probability that a player's queries match its observations does not depend on the play. This holds if the law $p\in\Delta(Z_j)$ of the transcript of $j$ is \emph{causal}: for every round $h$, the round-$h$ query is uniform on $\mathcal Q_{j,h}$ and independent of the prefix of length $h-1$. Mixtures of causal laws are causal, and so is the uniform law $\unif_j$ on $Z_j$. A legal strategy $x_j$ is \emph{encoded} by the causal law $\enc(x_j)$ that, in every round $h$, draws a uniform query, independently of the earlier entries, and then an answer from $x_j(\cdot\mid\sigma,\theta)$, where $(\sigma,\theta)$ is the round-$h$ observation recorded in the queries drawn so far. Conversely, a round-$h$ observation $(\sigma,\theta)$ of player $j$ determines its prefix of length $h-1$, which is recorded in $\sigma$, and its round-$h$ query. The \emph{decoding} of $p$ is the legal strategy that, at $(\sigma,\theta)$, draws an action from the conditional law of the round-$h$ answer under $p$, given this prefix and this query (arbitrarily if they have probability zero). Let $\lambda_j=\prod_h\nq{j,h}^{-1}$ and $\lambda=\prod_j\lambda_j$. A law $p\in\Delta(Z_j)$ \emph{represents} a legal strategy $x_j$ if
\begin{equation}\label{eq:represent}
 p\bigl(z_j(\omega)\bigr)=\lambda_j\prod_{h=1}^H
 x_j\bigl(a_{j,h}(\omega)\mid\sigma_h,\theta_{j,h}(\omega)\bigr)
 \qquad\text{for every play }\omega.
\end{equation}
By the chain rule, this is exactly what the simulation needs (proof in \cref{app:encoding}):

\begin{lemma}[Faithful simulation]\label{lem:represent}
(a)~Every causal law represents its decoding, and $\enc(x_j)$ represents $x_j$. (b)~If $p_j$ represents $x_j$ for every player $j$, then $\Qsim_{\otimes_jp_j}=\lambda\,Q_x$. In other words, with independent transcripts drawn from the laws $p_j$, the simulation succeeds with probability exactly $\lambda$, and conditionally on success, the simulated play has the law of play under $x$.
\end{lemma}

\paragraph{Nearly causal transcripts.} Audits will make the transcripts recommended by an equilibrium nearly causal, even conditionally on the transcripts of the other players, which matters because a player's observations depend on the other players' actions. A \emph{test} of player $j$ is a triple $\kappa=(h,v,q)$ of a round $h$, a prefix $v$ of length $h-1$, and a query $q\in\mathcal Q_{j,h}$; the function $f_\kappa(z_j)=\ind\{z_{j,<h}=v,\ q_{j,h}=q\}-\ind\{z_{j,<h}=v\}/\nq{j,h}$ compares how often the query $q$ follows the prefix $v$ with how often a uniform query would. Each test satisfies $|f_\kappa|\leq1$, and a law $p\in\Delta(Z_j)$ is causal iff $\E_p[f_\kappa]=0$ for every test $\kappa$ of $j$. For a joint law $\pi$ of the transcripts of player $j$ and of some other players, whose transcripts we denote by $z_{-j}$, the \emph{causality error} of $j$ under $\pi$ is $\err_j(\pi)=\sum_{\kappa}\sum_{\tilde z}\bigl|\E_\pi[f_\kappa(z_j)\,\ind\{z_{-j}=\tilde z\}]\bigr|$, where $\kappa$ ranges over the tests of $j$, and $\tilde z$ over the possible values of $z_{-j}$. Replacing the checks of the simulation one at a time by their success probabilities under uniform queries shows that near causality suffices: if $z\sim\pi$ and $\delta_\pi=\sum_j\err_j(\pi)$, then the success probability $\Qsim_\pi(\Omega)$ is within $\delta_\pi$ of $\lambda$, and similarly for expected payoffs (\cref{lem:nearcausal} in \cref{app:encoding}).

\paragraph{The reference profile.} Let $\mu$ be a distribution over action profiles of a normal-form game in which every action contains a transcript, $\nu_j\in\Delta(Z_j)$ the law of player $j$'s recommended transcript, and $\nu_{ik}\in\Delta(Z_i\times Z_k)$ the joint law of the recommended transcripts of players $i\neq k$. We want legal strategies $x_j$ and laws $\widehat\nu_j$ representing them such that $\nu_{ik}\leq O(T)\,\widehat\nu_i\otimes\widehat\nu_k$. Since $\nu_{ik}(z,\tilde z)=\nu_k(\tilde z)\,\nu_{ik}(z\mid z_k=\tilde z)$, by \cref{lem:rank} it suffices that $\widehat\nu_j$ dominates the marginal $\nu_j$ and the average of a few conditional laws of $z_j$, up to constant factors. These laws need not be causal, so we repair them by making their queries uniform while keeping their answers: for $p\in\Delta(Z_j)$, the law $p^{\mathrm c}$ draws every query uniformly and every answer from the conditional answer law of $p$. Then $p^{\mathrm c}$ is causal and $\norm{p^{\mathrm c}-p}\leq\err_j(p)$ (\cref{lem:repair}). Mixing in the uniform law, which gives every transcript probability at least $1/M$, absorbs this additive slack when the error is at most $1/M$. The audits will make the error of $\nu_j$ small, and also that of the conditional law of $z_j$ given $z_k=\tilde z$, unless $\tilde z$ is rare; rare transcripts carry too little probability to matter (proof in \cref{app:encoding}).

\begin{lemma}[Reference profile]\label{lem:reference}
Let $\mu$ be $T$-sparse, and suppose that $\err_i(\nu_{ik})\leq\delta\leq M^{-3}$ for all players $i\neq k$. For every player $i$, fix another player $k_i$ so that every pair of players has the form $\{i,k_i\}$, and let $\bar\nu_i$ be the average of the laws given by \cref{lem:rank} for the set $\mathcal C_i$ of the conditional laws $\nu_{ik_i}(\cdot\mid z_{k_i}=\tilde z)$ with $\nu_{k_i}(\tilde z)\geq M^{-2}$. Then the laws $\widehat\nu_i=\tfrac13(\bar\nu_i^{\mathrm c}+\nu_i^{\mathrm c}+\unif_i)$ are causal, rational, computable from $\mu$ in time polynomial in $M$ and in the encoding length of $\mu$, and satisfy $\nu_{ik}\leq18T\,\widehat\nu_i\otimes\widehat\nu_k$ for all players $i\neq k$. We call the profile $x$ of the decodings of the laws $\widehat\nu_j$ the \emph{reference profile} of $\mu$; by \cref{lem:represent}(a), each $\widehat\nu_j$ represents $x_j$.
\end{lemma}

\begin{proposition}[Change of measure]\label{prop:measure}
Let $\pi\in\Delta(Z)$ satisfy $\delta_\pi\leq\lambda/2$ and $\pi\leq C\bigotimes_jp_j$, where each law $p_j$ represents a legal strategy $x_j$. Then the success probability $\Qsim_\pi(\Omega)$ lies in $[\lambda/2,3\lambda/2]$, and the law $P=\Qsim_\pi/\Qsim_\pi(\Omega)$ of the simulated play, conditionally on success, satisfies $P\leq2C\,Q_x$.
\end{proposition}

This follows from \cref{lem:nearcausal} and \cref{lem:represent}(b), since $\Qsim_\pi\leq C\,\Qsim_{\otimes_jp_j}$ by monotonicity (\cref{app:encoding}). Together with \cref{lem:transfer}, \cref{prop:measure} reduces each hardness proof to two tasks: designing audits that make the transcripts of an equilibrium nearly causal, and exhibiting deviations whose one-round gains against the reference profile are large at every history.

\subsection{Three players: coarse correlated equilibria}\label{sec:three}

We start from the problem of computing an every-type-$\varepsilon_0$ BNE (\cref{lem:source}(a)), and use the kibitzer game of~\cite{PR}. This game is zero-sum, so the equilibrium utilities of the three players add up to zero, and the players cannot all have deviations that gain much more than that.

\paragraph{The kibitzer game.} The kibitzer game has players $1$, $2$, and the kibitzer $\mathsf K$. In each of its $H$ rounds, the kibitzer observes the history and chooses a \emph{challenge} $(i,\theta_i,c)\in\{1,2\}\times\Theta_i\times A_i$, which fixes the type of player $i$ to $\theta_i$; nature draws the type of the other player, $\theta_{i'}\sim\rho(\cdot\mid\theta_i)$; and players $1$ and $2$ observe the history and their own types, but not the rest of the challenge, and choose actions $a_1$ and $a_2$. The outcome $o=(i,\theta_i,c,\theta_{i'},a_1,a_2)$ becomes public. The kibitzer receives the gain of the challenged type from switching to $c$, paid by player $i$, and player $i'$ receives nothing:
\begin{equation}\label{eq:challenge}
 g_{\mathsf K}(o)=u_i(\theta,a^{i\leftarrow c})-u_i(\theta,a),
 \qquad g_i(o)=-g_{\mathsf K}(o),\qquad g_{i'}(o)=0.
\end{equation}
The payoff of player $j$ is its average round payoff, $\Gamma_j(\omega)=\frac1H\sum_hg_j(o_h)\in[-1,1]$, and these payoffs sum to zero. \Cref{prop:three} below applies to $T$-sparse equilibria for every $T$ such that
\begin{equation}\label{eq:H3}
 \textstyle\sqrt{2\log(36T)/H}\leq\varepsilon_0/16,
\end{equation}
for instance with $H=\lceil512\log(36T)/\varepsilon_0^2\rceil$. For a legal profile $x$ and a history $\sigma$, let $y^\sigma$ be the Bayesian profile that players $1$ and $2$ play at $\sigma$, $y^\sigma_i(\theta_i)=x_i(\cdot\mid\sigma,\theta_i)$. Unless $y^\sigma$ is an every-type-$\varepsilon_0$ BNE, the kibitzer gains by challenging a type with large regret, while players $1$ and $2$ lose nothing by best responding (proof in \cref{app:three}; see also \cite[Lemmas~16 and~17]{PR}):

\begin{lemma}[Profitable one-round deviations]\label{lem:certificate}
Given a rational legal profile $x$ of the kibitzer game, one can compute, in time polynomial in $M$ and in the encoding lengths of $G$ and $x$, either an every-type-$\varepsilon_0$ BNE of $G$, or pure legal strategies $x_j^\dagger$ for the three players $j$ such that, at every history, a round with $j$ using $x_j^\dagger$ and its opponents using $x$ gives $j$ an expected round payoff of at least $\varepsilon_0$ if $j=\mathsf K$, and at least $0$ otherwise.
\end{lemma}

\paragraph{The normal-form game.} We encode the kibitzer game by transcripts, with audits that enforce near causality conditionally on the transcript of each other player: player $j$'s action consists of a transcript $z_j\in Z_j$ and, optionally, one \emph{audit} $(i,\kappa,\tilde z,s)$ of a player $i\neq j$, with a test $\kappa$ of $i$, a transcript $\tilde z\in Z_k$ of the third player $k$, and a sign $s\in\{-1,1\}$, which transfers $W\cdot s\cdot f_\kappa(z_i)\cdot\ind\{z_k=\tilde z\}$ from $i$ to $j$. The utility $R_j$ of player $j$ is its simulation payoff $V_j(z)$ plus the transfers it receives minus the transfers it pays; the game is zero-sum, and $|R_j|\leq1+3W$, since each player takes part in at most three audits. A player that draws its transcript from a causal law, independently of everything else, pays nothing in expectation, while under $\mu$, the audit $(i,\kappa,\tilde z,s)$ earns $\pm W$ times a term of $\err_i(\nu_{ik})$. We set $\varepsilon=\lambda\varepsilon_0/64$, $\delta=\lambda/(4M^3)$, and $W=6HM^2/\delta$. Since every player can secure $-1$, a large causality error would let the third player profit from an audit (proof in \cref{app:three}):

\begin{lemma}[Audits enforce causality]\label{lem:audit3}
If $\mu$ is an $\varepsilon$-CCE of this game, then $\err_i(\nu_{ik})\leq\delta$ for all players $i\neq k$.
\end{lemma}

\begin{proposition}\label{prop:three}
Let $\mu$ be a $T$-sparse $\varepsilon$-CCE of the game above, where $T$ satisfies~\eqref{eq:H3}. Then \cref{lem:certificate}, applied to the reference profile of $\mu$, returns an every-type-$\varepsilon_0$ BNE of $G$. In particular, such a BNE can be computed from $\mu$ in time polynomial in $M$, $|G|$, and the encoding length of $\mu$.
\end{proposition}

\begin{proof}[Proof of \cref{prop:three}]
By \cref{lem:audit3}, and since $\delta\leq M^{-3}$, \cref{lem:reference} applies; let $x$ be the reference profile. We apply \cref{lem:certificate} to $x$, and show that it returns an every-type-$\varepsilon_0$ BNE of $G$; the running time then follows from \cref{lem:reference,lem:certificate}.

Suppose instead that it returns strategies $x^\dagger$. For each player $j$, let $D_j$ be the deviation that draws a transcript from $\enc(x_j^\dagger)$ and audits nobody, and let $i$ and $k$ be the other two players. The audits against $j$ have expectation zero, because $j$'s transcript is causal and independent of everything else, and the audits between $i$ and $k$ do not affect $j$. So the utility of the deviation is its simulation payoff:
\[
 R_j(D_j,\mu_{-j})=\Qsim_{\pi_j}[\Gamma_j],
 \qquad\text{where }\pi_j=\enc(x_j^\dagger)\otimes\nu_{ik}.
\]
We apply \cref{prop:measure} to $\pi_j$. The causality error of $j$ under $\pi_j$ is zero, and the errors of $i$ and $k$ are those under $\nu_{ik}$, which are at most $\delta$ by \cref{lem:audit3}; so $\delta_{\pi_j}\leq2\delta\leq\lambda/2$. By \cref{lem:reference}, $\pi_j\leq18T\,\enc(x_j^\dagger)\otimes\widehat\nu_i\otimes\widehat\nu_k$, and these three laws represent $x_j^\dagger$, $x_i$, and $x_k$. Hence the success probability $\Qsim_{\pi_j}(\Omega)$ lies in $[\lambda/2,3\lambda/2]$, and the law of the simulated play conditionally on success, $P_j=\Qsim_{\pi_j}/\Qsim_{\pi_j}(\Omega)$, satisfies $P_j\leq36T\,Q_j$, where $Q_j$ is the law of play when $j$ uses $x_j^\dagger$ and its opponents use $x$.

Under $Q_j$, every round is played with $j$ using $x_j^\dagger$ and its opponents using $x$. By \cref{lem:certificate}, at every history, the expected round payoff of $j$ is at least $\varepsilon_0$ if $j=\mathsf K$, and at least $0$ otherwise. \Cref{lem:transfer}, with $C=36T$ and~\eqref{eq:H3}, gives
\[
 \E_{P_{\mathsf K}}[\Gamma_{\mathsf K}]\geq\frac{15\varepsilon_0}{16}
 \qquad\text{and}\qquad
 \E_{P_j}[\Gamma_j]\geq-\frac{\varepsilon_0}{16}\quad\text{for }j\in\{1,2\}.
\]
Since $R_j(D_j,\mu_{-j})=\Qsim_{\pi_j}(\Omega)\,\E_{P_j}[\Gamma_j]$, and the success probabilities lie in $[\lambda/2,3\lambda/2]$,
\[
 \sum_jR_j(D_j,\mu_{-j})
 \geq\frac\lambda2\cdot\frac{15\varepsilon_0}{16}
 -2\cdot\frac{3\lambda}2\cdot\frac{\varepsilon_0}{16}
 =\frac{9\lambda\varepsilon_0}{32}=18\varepsilon.
\]
On the other hand, the CCE inequalities give $R_j(D_j,\mu_{-j})\leq R_j(\mu)+\varepsilon$, and $\sum_jR_j(\mu)=0$ because the game is zero-sum, so the same sum is at most $3\varepsilon$. This is a contradiction.
\end{proof}

\subsection{Finishing the reduction}\label{sec:size}

We now prove \cref{thm:three}. In the three-player reduction, $|R_j|\leq\Rmax$, where $\Rmax=1+3W$. Normalizing $U_j=(R_j+\Rmax)/(2\Rmax)$ gives utilities in $[0,1]$; it does not change distributions or their sparsity, and an $\varepsilon/(2\Rmax)$-approximate (coarse) correlated equilibrium of the normalized game is an $\varepsilon$-approximate one of the original game. \Cref{lem:size} in \cref{app:size} bounds the size of the normalized game and the accuracy $\varepsilon/(2\Rmax)$, for every horizon.

\thmThree*

\begin{proof}
Fix $T$, and take $H=\lceil512\log(36T)/\varepsilon_0^2\rceil$, so that~\eqref{eq:H3} holds. Since $H$ is constant, $M$ is polynomial, and by \cref{lem:size}, the normalized game is constructed in polynomial time and $\varepsilon/(2\Rmax)$ is inverse-polynomial. By \cref{prop:three}, a $T$-sparse $\varepsilon/(2\Rmax)$-approximate CCE of the normalized three-player game yields, in polynomial time, a solution of the source problem of \cref{lem:source}(a). The decoder only uses the one- and two-player marginals of the equilibrium, which are computed by summation from its weights and components, or from its table of probabilities if it is given in that form. Since the source problem is PPAD-hard, this proves hardness. For membership in PPAD, note that it suffices to compute a rational approximate Nash equilibrium at the required inverse-polynomial accuracy~\citep[Section~3.2]{DGP}, since a product distribution is $T$-sparse for every $T\geq1$.
\end{proof}

For \cref{thm:threeqp,thm:twoqp}, we take a polylogarithmic horizon and pad the games with copies of actions, which preserves the accuracy and sparsity of equilibria (\cref{lem:padding}).

\section{Algorithms for sparse equilibria in two-player games}\label{sec:upper}

In this section, we give algorithms that compute sparse $\varepsilon$-CCE and $\varepsilon$-CE of the two-player games of \cref{sec:convex-games}, a class that includes bimatrix games, Bayesian games, and two-player extensive-form games with perfect recall. \Cref{sec:overview-upper} gives an informal overview. In \cref{sec:cce}, we prove \cref{thm:cce-bimatrix} and describe the algorithm of \cref{thm:cce}, whose analysis is in \cref{app:general-cce}. In \cref{sec:ce}, we describe the support expansion algorithm and prove \cref{thm:ce-nf}; its key step, \cref{prop:ramsey}, is proved in \cref{sec:ramsey}, and the extension to general games (\cref{thm:ce-general}) is in \cref{app:general-ce}.

\subsection{Two-player games with convex strategy sets}\label{sec:convex-games}

Our algorithms apply to the following class of games. Let $\X\subseteq\mathbb R^{n_1}$ and $\Y\subseteq\mathbb R^{n_2}$ be nonempty compact convex sets of strategies of players $1$ and $2$, and let $\UX,\UY:\X\times\Y\to[0,1]$ be continuous utilities such that
\begin{equation}\label{eq:setting}
 \begin{gathered}
 \UX(\cdot,\y)\text{ is concave for every }\y\in\Y,\qquad
 \UX(\x,\cdot)\text{ is affine for every }\x\in\X,\\
 \UY(\x,\cdot)\text{ is concave for every }\x\in\X.
 \end{gathered}
\end{equation}
We impose no assumption on $\UY(\cdot,\y)$.

\begin{definition}[NFCCE and NFCE]\label{def:nfcce}
As in \cref{sec:normal-form}, we view a distribution $\nu\in\Delta(\X\times\Y)$ with finite support as a mediator who draws a strategy pair $(\x,\y)\sim\nu$ and privately recommends $\x$ to player $1$ and $\y$ to player $2$. The \emph{CCE gap} and the \emph{CE gap} of player $1$ are its largest gains from deviations that ignore and that depend on its recommendation, respectively:
\begin{align*}
 \CCEGap_1(\nu)&=\sup_{\x'\in\X}\E_{(\x,\y)\sim\nu}\bigl[\UX(\x',\y)-\UX(\x,\y)\bigr],\\
 \CEGap_1(\nu)&=\sup_{\Phi:\X\to\X}\E_{(\x,\y)\sim\nu}\bigl[\UX(\Phi(\x),\y)-\UX(\x,\y)\bigr],
\end{align*}
where $\Phi$ ranges over all maps from $\X$ to itself; the gaps $\CCEGap_2(\nu)$ and $\CEGap_2(\nu)$ of player $2$ are defined symmetrically. For $\varepsilon\geq0$, $\nu$ is an \emph{$\varepsilon$-NFCCE} if $\max_{i\in\{1,2\}}\CCEGap_i(\nu)\leq\varepsilon$, and an \emph{$\varepsilon$-NFCE} if $\max_{i\in\{1,2\}}\CEGap_i(\nu)\leq\varepsilon$. It is \emph{$T$-sparse} if it is supported on $T$ strategy pairs $(\x\ind{1},\y\ind{1})$, \ldots, $(\x\ind{T},\y\ind{T})$, with arbitrary weights.
\end{definition}

The gaps are convex functions of the distribution, since they are suprema of linear functions of $\nu$. The following examples show that \cref{def:nfcce} extends \cref{def:cce-ce,def:sparse}.

\begin{example}[Bimatrix game]\label{ex:normal-form}
To recover a bimatrix game with action sets $B_1,B_2$ and utilities $U_j:B_1\times B_2\to[0,1]$, we take $\X=\Delta(B_1)$, $\Y=\Delta(B_2)$, and extend $U_j$ to $\X\times\Y$ as
\[
 U_j(\x,\y)=\E_{b_1\sim\x,\,b_2\sim\y}\bigl[U_j(b_1,b_2)\bigr]=\x^\top U_j\,\y.
\]
These utilities are bilinear and therefore satisfy~\eqref{eq:setting}. A $T$-sparse distribution $\nu=\sum_{t=1}^Tw_t\delta_{(\x\ind{t},\y\ind{t})}$ induces the distribution of action profiles
\[
 \mu_\nu=\E_{(\x,\y)\sim\nu}[\x\otimes\y]
 =\sum_{t=1}^Tw_t\,\x\ind{t}\otimes\y\ind{t}\in\Delta(B_1\times B_2),
\]
which is a mixture of $T$ product distributions, that is, $T$-sparse in the sense of \cref{def:sparse}. If $\nu$ is an $\varepsilon$-NFCCE (resp.\ $\varepsilon$-NFCE), then $\mu_\nu$ is an $\varepsilon$-CCE (resp.\ $\varepsilon$-CE) in the sense of \cref{def:cce-ce}. So the two notions of sparsity agree in bimatrix games, and the sparsity of our algorithms is directly comparable with that of our hardness results.
\end{example}

\begin{example}[Bayesian and extensive-form games]\label{ex:bayesian}
We take $\X=\Delta(A_1)^{\Theta_1}$ and $\Y=\Delta(A_2)^{\Theta_2}$ for a two-player Bayesian game as in \cref{sec:bayesian}. A strategy $\x$ assigns a mixed action $\x(\theta_1)\in\Delta(A_1)$ to every type $\theta_1$, like the Bayesian profiles of \cref{sec:bayesian}, and the utilities
\[
 U_i(\x,\y)=\E_{\theta\sim\rho}\,\E_{a_1\sim\x(\theta_1),\,a_2\sim\y(\theta_2)}\bigl[u_i(\theta,a)\bigr]
\]
are bilinear. Here the mediator recommends a complete Bayesian strategy to each player before the types are drawn. More generally, two-player perfect-recall extensive-form games fit~\eqref{eq:setting} by taking $\X,\Y$ to be the sequence-form polytopes, with the chance probabilities included in the bilinear utilities; see \cite[Section~2.1]{ACMMSS25} for both representations. Recommending points of these polytopes is the recommendation model of \cite[Section~2.3]{ADFGSZ26beyond}. Our sparsity bounds count recommended points of $\X\times\Y$.
\end{example}

\paragraph{Oracle model.} For the running times of our algorithms in general games, we access the strategy sets and utilities through the following standard oracles. Let $n=\max\{n_1,n_2\}$.

\begin{assumption}[Oracle access]\label{asm:oracle}
The strategy sets $\X$ and $\Y$ are contained in the Euclidean ball of radius $R$ centered at the origin, and the Euclidean projections onto $\X$ and $\Y$ can be computed in $\poly(n)$ time. For every $(\x,\y)\in\X\times\Y$, we can query the values $\UX(\x,\y)$ and $\UY(\x,\y)$, a supergradient $\nabla_{\x}\UX(\x,\y)$ of $\UX(\cdot,\y)$ at $\x$, the coefficient vector $\nabla_{\y}\UX(\x,\y)$ of the affine function $\UX(\x,\cdot)$, and a supergradient $\nabla_{\y}\UY(\x,\y)$ of $\UY(\x,\cdot)$ at $\y$, all of Euclidean norm at most $L$.
\end{assumption}

\subsection{Sparse NFCCE}\label{sec:cce}

The algorithm has two steps. First, for a fixed weight $c\in[0,1]$, we compute a sparse distribution $\nu_c$ whose \emph{weighted CCE gap} $(1-c)[\CCEGap_1(\nu_c)]_++c\CCEGap_2(\nu_c)$ is small. Second, we mix at most two such distributions into an $\varepsilon$-NFCCE. In bimatrix games, two calls with $c=\frac{1}{2}$ suffice, one for each ordering of the players; in general, we search over the weight $c$.

\paragraph{Computing a distribution with small weighted CCE gap.} Fix $c\in[0,1]$. As outlined in \cref{sec:overview-upper}, our algorithm generates a sequence of strategy pairs $(\x\ind{t+1},\y\ind{t})$ in which $\x\ind{t+1}$ is a best response to $\y\ind{t}$ (Line~\ref{line:cce-update} of \cref{alg:weighted-cce}), and player~$2$ chooses $\y\ind{t}$ to balance its utility $\UY(\x\ind{t},\y\ind{t})$ against the suboptimality gap of $\x\ind{t}$.
Formally, given the current strategy $\x\ind{t}$ of player $1$, consider
\begin{equation}\label{eq:cce-saddle-function}
 S_c\ind{t}(z,\y)=(1-c)\bigl[\UX(z,\y)-\UX(\x\ind{t},\y)\bigr]-c\,\UY(\x\ind{t},\y),
 \qquad z\in\X,\ \y\in\Y.
\end{equation}
This is the payoff of a zero-sum game between a \emph{deviator} $z$ of player $1$, who maximizes $S_c\ind{t}$, and player $2$, who minimizes it.
By~\eqref{eq:setting}, $S_c\ind{t}$ is concave in $z$ and convex in $\y$, so an $(\varepsilon/2)$-approximate saddle point $(\x^*,\y^*)\in\X\times\Y$ of $S_c\ind{t}$ (in the sense of~\eqref{eq:cce-saddle-gap}) can be computed efficiently. The algorithm then updates $\x\ind{t+1}=\x^*$ and $\y\ind{t}=\y^*$.

\begin{algorithm}[ht]
\caption{\textsc{WeightedCCE}$(c,\varepsilon)$: computing a distribution with small weighted CCE gap}\label{alg:weighted-cce}
\begin{algorithmic}[1]
\Require weight $c\in[0,1]$, accuracy $\varepsilon\in(0,1)$
\State $T\gets\lceil2/\varepsilon\rceil$, and choose an arbitrary $\x\ind{1}\in\X$
\For{$t=1,2,\ldots,T$}
 \State compute a pair $(\x^*,\y^*)\in\X\times\Y$ such that
 \begin{equation}\label{eq:cce-saddle-gap}
 \max_{\x\in\X}S_c\ind{t}(\x,\y^*)-\min_{\y\in\Y}S_c\ind{t}(\x^*,\y)\leq \frac{\varepsilon}{2}.
\end{equation}
 \State set $\x\ind{t+1}=\x^*,\y\ind{t}=\y^*$.\label{line:cce-update}
\EndFor
\State \Return $\nu_c=\frac1T\sum_{t=1}^T\delta_{(\x\ind{t},\y\ind{t})}$
\end{algorithmic}
\end{algorithm}

\begin{proposition}[Small weighted CCE gap]\label{prop:weighted-CCE}
For any $c\in[0,1]$ and $\varepsilon\in(0,1)$, \cref{alg:weighted-cce} produces a $T$-sparse distribution $\nu_c$, with $T=\lceil2/\varepsilon\rceil$, such that
\[
 (1-c)[\CCEGap_1(\nu_c)]_++c\CCEGap_2(\nu_c)\leq\frac{1-c}T+\frac\varepsilon2\leq\varepsilon.
\]
\end{proposition}

The proof is a straightforward telescoping argument.

\begin{proof}[Proof of \cref{prop:weighted-CCE}]
For simplicity, we omit the subscript $c$ and write $\nu=\nu_c$, $S\ind{t}=S_c\ind{t}$. For the saddle point problem of round $t$, define its two optimality errors
\begin{align*}
 a_t&=\max_{z\in\X}S\ind{t}(z,\y\ind{t})-S\ind{t}(\x\ind{t+1},\y\ind{t}),\\
 b_t&=S\ind{t}(\x\ind{t+1},\y\ind{t})-\min_{\y'\in\Y}S\ind{t}(\x\ind{t+1},\y').
\end{align*}
They are nonnegative, and $a_t+b_t\leq\varepsilon/2$ by~\eqref{eq:cce-saddle-gap}.

For player $1$, using the definition of $a_t$ and~\eqref{eq:cce-saddle-function}:
\begin{align*}
 (1-c)[\CCEGap_1(\nu)]_+
 &\leq\frac1T\sum_{t=1}^T\max_{z\in\X}(1-c)\bigl[\UX(z,\y\ind{t})-\UX(\x\ind{t},\y\ind{t})\bigr]\\
 &=\frac1T\sum_{t=1}^T\Bigl[\max_{z\in\X}S\ind{t}(z,\y\ind{t})+c\,\UY(\x\ind{t},\y\ind{t})\Bigr]\\
 &=\frac1T\sum_{t=1}^T\Bigl[(1-c)\bigl[\UX(\x\ind{t+1},\y\ind{t})-\UX(\x\ind{t},\y\ind{t})\bigr]+a_t\Bigr].
\end{align*}
For player $2$, fix any $\y'\in\Y$. By the definition of $b_t$, $S\ind{t}(\x\ind{t+1},\y')\geq S\ind{t}(\x\ind{t+1},\y\ind{t})-b_t$, that is,
\begin{align*}
 c\bigl[\UY(\x\ind{t},\y')-\UY(\x\ind{t},\y\ind{t})\bigr]
 \leq{}&(1-c)\bigl[\UX(\x\ind{t+1},\y')-\UX(\x\ind{t},\y')\bigr]\\
 &-(1-c)\bigl[\UX(\x\ind{t+1},\y\ind{t})-\UX(\x\ind{t},\y\ind{t})\bigr]+b_t.
\end{align*}
We average this inequality over $t$, and add the bound for player $1$. The terms $\UX(\x\ind{t+1},\y\ind{t})-\UX(\x\ind{t},\y\ind{t})$ cancel, and since $\y'$ is fixed, the improvements against $\y'$ telescope:
\[
 \sum_{t=1}^T\bigl[\UX(\x\ind{t+1},\y')-\UX(\x\ind{t},\y')\bigr]=\UX(\x\ind{T+1},\y')-\UX(\x\ind{1},\y')\leq1.
\]
Hence
\[
 (1-c)[\CCEGap_1(\nu)]_++\frac cT\sum_{t=1}^T\bigl[\UY(\x\ind{t},\y')-\UY(\x\ind{t},\y\ind{t})\bigr]
 \leq\frac{1-c}T+\frac1T\sum_{t=1}^T(a_t+b_t)\leq\frac{1-c}T+\frac\varepsilon2\leq \varepsilon.
\]
Maximizing over $\y'$ proves the claim.
\end{proof}

\paragraph{Bimatrix games: mixing two distributions.}
The guarantee of \cref{prop:weighted-CCE} does not, by itself, imply that the output $\nu_c$ is an $\varepsilon$-NFCCE, since $\CCEGap_2(\nu_c)$ may be negative and $\CCEGap_1(\nu_c)$ large. However, there is a direct way to obtain an $\varepsilon$-NFCCE with \cref{alg:weighted-cce} as a subroutine in bimatrix games, or more generally in games in which $\UY(\cdot,\y)$ is affine for every $\y\in\Y$. Under this condition, the \emph{swapped game}, in which players $1$ and $2$ exchange their roles, also satisfies~\eqref{eq:setting}. We run \cref{alg:weighted-cce} with weight $c=1/2$ and accuracy $\varepsilon/2$ on the game and on the swapped game, and write $\nu$ and $\nu'$ for the two outputs, both viewed as distributions on $\X\times\Y$.

\begin{lemma}[Mixing for bimatrix games]\label{lem:mix-bimatrix}
Let $a=\CCEGap_1(\nu)$ and $a'=\CCEGap_1(\nu')$. If $a\leq\varepsilon$, then $\nu$ is an $\varepsilon$-NFCCE. Otherwise, $a>\varepsilon\geq a'$, and $\nu^*=\xi\nu+(1-\xi)\nu'$ with $\xi=(\varepsilon-a')/(a-a')\in[0,1)$ is an $\varepsilon$-NFCCE. In both cases, the output is supported on the at most $2\lceil4/\varepsilon\rceil$ pairs of $\nu$ and $\nu'$.
\end{lemma}

\begin{proof}
Let $b=\CCEGap_2(\nu)$ and $b'=\CCEGap_2(\nu')$. \Cref{prop:weighted-CCE}, applied with $c=1/2$ and accuracy $\varepsilon/2$ to the game and to the swapped game, gives
\[
 [a]_++b\leq\varepsilon,\qquad a'+[b']_+\leq\varepsilon.
\]
Thus $\nu$ is good for player $2$ ($b\leq\varepsilon$) and $\nu'$ is good for player $1$ ($a'\leq\varepsilon$). If $a\leq\varepsilon$, then $\nu$ is an $\varepsilon$-NFCCE. Otherwise $a>\varepsilon\geq a'$, so $\xi\in[0,1)$, and the convexity of the gaps in the distribution gives
\[
 \CCEGap_1(\nu^*)\leq\xi a+(1-\xi)a'=\varepsilon,\qquad
 \CCEGap_2(\nu^*)\leq\xi b+(1-\xi)b'\leq\xi(\varepsilon-a)+(1-\xi)(\varepsilon-a')=0.
\]
Each call uses $\lceil2/(\varepsilon/2)\rceil=\lceil4/\varepsilon\rceil$ rounds, which bounds the support.
\end{proof}

We can now prove \cref{thm:cce-bimatrix}, which we restate below.

\thmCceBimatrix*

\begin{proof}
The first claim is \cref{lem:mix-bimatrix}, and by \cref{ex:normal-form}, $\mu_{\nu^*}$ is a $2\lceil4/\varepsilon\rceil$-sparse $\varepsilon$-CCE. For the running time, the two calls solve $2\lceil4/\varepsilon\rceil$ saddle-point problems~\eqref{eq:cce-saddle-gap}, each to accuracy $\varepsilon/4$. In a bimatrix game, $S_c\ind{t}$ is a bilinear function of $(z,\y)\in\Delta(B_1)\times\Delta(B_2)$ plus a linear function of $\y$, with coefficients in $[-1,1]$, so mirror-prox with entropic regularization~\citep{Nem04} finds an $(\varepsilon/4)$-approximate saddle point in $O(\log|B|/\varepsilon)$ steps, each dominated by matrix-vector products that take $O(|B|)$ time. The total running time is $O(|B|\log|B|/\varepsilon^2)$.
\end{proof}

The sparsity is $O(1/\varepsilon)$ and does not depend on the numbers of actions; by contrast, the no-regret dynamics discussed in \cref{sec:introduction} have sparsity $O(\log m/\varepsilon^2)$.

\paragraph{General games: a search over the weight.}
For general games, we search over the weights $c\in\{2^{-i}:i\geq 1\}$ instead. At $c=1/2$, \cref{prop:weighted-CCE} with accuracy $\varepsilon/4$ gives $\CCEGap_2(\nu_c)\leq \varepsilon/2$. Decreasing $c$ puts more weight on $[\CCEGap_1(\nu_c)]_+$ while allowing a larger $\CCEGap_2(\nu_c)$; the algorithm stops at the first weight at which the gap of player $1$ is at most $\varepsilon$, and mixes the distributions of the last two weights, as in \cref{lem:mix-bimatrix}.
\Cref{alg:nfcce}, the mixing lemma for this case (\cref{lem:cce-mixing}), and the proof of \cref{thm:cce} are in \cref{app:general-cce}.

\subsection{Sparse CE: support expansion}\label{sec:ce}

We first describe the main algorithmic ideas for bimatrix games; the method for general games is a direct extension (\cref{app:general-ce}).

\paragraph{Restricted linear program.} Consider a bimatrix game with action sets $B_1,B_2$ and utilities $U_1,U_2:B_1\times B_2\to[0,1]$. Without a sparsity requirement, an exact CE is computed by a linear program. To obtain a sparse CE, we restrict the form of the distribution $\mu\in\Delta(B_1\times B_2)$. Fix a finite set $\D=\{\x\ind{1},\ldots,\x\ind{T}\}\subseteq\Delta(B_1)$ of mixed strategies of player $1$, which we call a \emph{support}, and only consider distributions of the form
\begin{equation}\label{eq:ce-restricted}
 \mu=\sum_{t=1}^T\x\ind{t}\otimes w_{t},
 \qquad w_t\in\mathbb R_{\geq0}^{B_2}\text{ for }t\in[T],\qquad \sum_{t=1}^T \sum_{b_2\in B_2} w_t(b_2)=1.
\end{equation}
Every such $\mu$ is $T$-sparse, and the restricted problem
\begin{equation}\label{eq:ce-lp}
 \gamma(\D)=\min\bigl\{\CEGap_1(\mu)+\CEGap_2(\mu):\ \mu\text{ is of the form~\eqref{eq:ce-restricted}}\bigr\}
\end{equation}
is a linear program. More specifically, we can write~\eqref{eq:ce-lp} as
\begin{subequations}\label{eq:ce-lp'}
\begin{align}
 \min_{w\geq0,\,\alpha,\,\beta}\quad&\sum_{b_1\in B_1}\alpha_{b_1}+\sum_{b_2\in B_2}\beta_{b_2}\nonumber\\
 \text{s.t.}\quad
 &\alpha_{b_1}\geq\sum_{b_2\in B_2}\mu(b_1,b_2)\bigl[U_1(b_1',b_2)-U_1(b_1,b_2)\bigr]&&\text{for all }b_1,b_1'\in B_1,\label{eq:lp-alpha}\\
 &\beta_{b_2}\geq\sum_{b_1\in B_1}\mu(b_1,b_2)\bigl[U_2(b_1,b_2')-U_2(b_1,b_2)\bigr]&&\text{for all }b_2,b_2'\in B_2,\label{eq:lp-beta}\\
 &\sum_{t=1}^T\sum_{b_2\in B_2}w_t(b_2)=1,\label{eq:lp-norm}
\end{align}
\end{subequations}
where $\mu(b_1,b_2)=\sum_{t=1}^T\x\ind{t}(b_1)w_t(b_2)$ is linear in $w$, and $\alpha\in\mathbb R^{B_1}$, $\beta\in\mathbb R^{B_2}$ are free variables; at an optimum, $\sum_{b_1}\alpha_{b_1}=\CEGap_1(\mu)$ and $\sum_{b_2}\beta_{b_2}=\CEGap_2(\mu)$.
The linear program has $T|B_2|+|B_1|+|B_2|$ variables and $|B_1|^2+|B_2|^2+1$ constraints, besides nonnegativity. If $\D$ contains all the pure strategies of player $1$, then~\eqref{eq:ce-lp} is the usual linear program for CE, and $\gamma(\D)=0$. In general, $\gamma(\D)$ may be positive.

\paragraph{Dual certificates.} For stochastic matrices $\Phi:\Delta(B_1)\to\Delta(B_1)$ and $\Psi:\Delta(B_2)\to\Delta(B_2)$, let
\begin{equation}\label{eq:gain}
 \gain_{\Phi,\Psi}(\x,\y)=\UX(\Phi(\x),\y)-\UX(\x,\y)+\UY(\x,\Psi(\y))-\UY(\x,\y)
\end{equation}
be the total gain of the two deviations at the pair $(\x,\y)$. The dual linear program of~\eqref{eq:ce-lp'} is
\begin{equation}\label{eq:ce-dual}
 \max_{\gamma,\Phi,\Psi}\ \gamma\qquad\text{s.t.}\qquad\gain_{\Phi,\Psi}(\x\ind{t},b_2)\geq\gamma\quad\text{for all }t\in[T]\text{ and }b_2\in B_2,
\end{equation}
where $\gamma\in\mathbb R$, $\Phi$ and $\Psi$ range over stochastic matrices, and $b_2$ is identified with a vertex of $\Delta(B_2)$.

To see that~\eqref{eq:ce-dual} is the dual of~\eqref{eq:ce-lp'}, assign a multiplier $\Phi(b_1,b_1')\geq0$ to the constraint~\eqref{eq:lp-alpha} of each pair $(b_1,b_1')$, a multiplier $\Psi(b_2,b_2')\geq0$ to the constraint~\eqref{eq:lp-beta} of each pair $(b_2,b_2')$, and a free multiplier $\gamma$ to the constraint~\eqref{eq:lp-norm}. The dual objective is $\gamma$. Since the variables $\alpha_{b_1}$ are free and have coefficient $1$ in the objective, dual feasibility requires $\sum_{b_1'}\Phi(b_1,b_1')=1$, so $\Phi$ is a stochastic matrix; similarly, $\Psi$ is a stochastic matrix. Finally, the dual constraint of the variable $w_t(b_2)\geq0$ is $\gain_{\Phi,\Psi}(\x\ind{t},b_2)\geq\gamma$. By strong duality, the optimal value of~\eqref{eq:ce-dual} is $\gamma(\D)$.
In particular, when $\gamma(\D)>\varepsilon$, we can efficiently find, by linear programming, a pair $(\Phi,\Psi)$ such that
\begin{equation}\label{eq:ce-cert}
 \gain_{\Phi,\Psi}(\x,\y)>\varepsilon\qquad\text{for all }\x\in\D\text{ and }\y\in\Delta(B_2),
\end{equation}
since $\gain_{\Phi,\Psi}(\x,\cdot)$ is linear on $\Delta(B_2)$.

\paragraph{The algorithm.} \Cref{alg:ce} solves the restricted LP, and if the support is insufficient, adds to it the images of its strategies under the dual solution $\Phi$.

\begin{algorithm}[ht]
\caption{\textsc{SparseCE}$(\varepsilon)$: support expansion for bimatrix games}\label{alg:ce}
\begin{algorithmic}[1]
\Require accuracy $\varepsilon\in(0,1)$
\State $\D_1\gets\{\x\ind{0}\}$ for an arbitrary $\x\ind{0}\in\Delta(B_1)$
\For{$k=1,2,\ldots$}
 \State compute an $(\varepsilon/2)$-optimal primal solution $\mu_k$ of the LP~\eqref{eq:ce-lp} with $\D=\D_k$
 \State compute the total CE gap $\gamma_k$ of $\mu_k$
 \If{$\gamma_k\leq\varepsilon$}
  \State \Return $\mu_k$
 \EndIf
 \State compute an $(\varepsilon/4)$-optimal dual solution $(\Phi_k,\Psi_k)$
 \State $\D_{k+1}\gets\D_k\cup\Phi_k(\D_k)$
\EndFor
\end{algorithmic}
\end{algorithm}

The support at most doubles in every round, so $|\D_k|\leq2^{k-1}$. If round $k$ does not return, then $\gamma(\D_k)\geq\gamma_k-\varepsilon/2>\varepsilon/2$, since $\mu_k$ is $(\varepsilon/2)$-optimal; so the $(\varepsilon/4)$-optimal dual solution has value larger than $\varepsilon/4$, and $(\Phi_k,\Psi_k)$ satisfies~\eqref{eq:ce-cert} with $\varepsilon/4$ in place of $\varepsilon$. A Ramsey-theoretic argument bounds the number of such rounds.

\begin{proposition}[Few support expansions]\label{prop:ramsey}
Let $\delta\in(0,1)$, $\x\ind{0}\in\X$, and $(\Phi_k:\X\to\X,\Psi_k:\Y\to\Y)_{k\in[K]}$ be a sequence of maps. Consider the support sequence $\D_1=\{\x\ind{0}\}$ and $\D_{k+1}=\D_k\cup\Phi_k(\D_k)$. Suppose that for every $k\in[K]$,
\begin{equation}\label{eq:ramsey-system}
      \UX(\Phi_k(\x),\y)-\UX(\x,\y)+\UY(\x,\Psi_k(\y))-\UY(\x,\y)\geq\delta\qquad\text{for all }\x\in\D_k\text{ and }\y\in\Y.
\end{equation}
Then $K<\tau(\delta):=\twr(6\lceil4/\delta\rceil+1)$.
\end{proposition}

\Cref{prop:ramsey} is stated for the general games of \cref{sec:convex-games}, and is proved in \cref{sec:ramsey}. It gives the guarantee of \cref{alg:ce}, which we restate.

\thmCeNf*

\begin{proof}
Let $K$ be the number of rounds in which \cref{alg:ce} does not return. By the discussion above, the pairs $(\Phi_k,\Psi_k)$ of these rounds satisfy~\eqref{eq:ramsey-system} with $\delta=\varepsilon/4$, so \cref{prop:ramsey} gives $K<\tau(\varepsilon/4)$, and the algorithm returns after at most $\tau(\varepsilon/4)=\twr(6\lceil16/\varepsilon\rceil+1)$ rounds. The returned distribution has total CE gap at most $\varepsilon$, so it is an $\varepsilon$-CE, since both gaps are nonnegative; and it has the form~\eqref{eq:ce-restricted} for a support of size at most $2^{\tau(\varepsilon/4)-1}=T(\varepsilon)$, so it is $T(\varepsilon)$-sparse. Every round solves linear programs with $\poly(|B|,T(\varepsilon))$ variables and constraints and computes CE gaps, so the running time is $\poly(N,T(\varepsilon))$.\footnote{More rigorously, we need to argue that each step of \cref{alg:ce} only adds strategies with polynomial description length. This is straightforward:  We can simply round each strategy in $\Phi_k(\D_k)$ with TV error $\delta$ before using them to form $\D_{k+1}$. For simplicity of presentation we omit the details.}
\end{proof}

The sparsity $T(\varepsilon)$ in \cref{thm:ce-nf} depends only on $\varepsilon$, and not on the numbers of actions. By contrast, the efficient swap-regret dynamics of \cite{DDFG24,PR24swap} give, for constant $\varepsilon$, $\varepsilon$-CE whose sparsity grows polylogarithmically with the number of actions, with a much milder dependence on $\varepsilon$. Admittedly, $T(\varepsilon)$ is galactic for every $\varepsilon\leq1$, and the bound is not meaningful in practice.\footnote{We do not know whether the bound $T(\varepsilon)$ can be improved substantially; it has resisted several proof attempts. When the same algorithmic idea is applied to the linear program of CCE, the algorithm terminates after $\exp(O(1/\varepsilon))$ rounds, and a slight modification produces an $O(1/\varepsilon)$-sparse $\varepsilon$-CCE.} We regard \cref{thm:ce-nf} as a conceptual result, and leave open whether the sparsity of $\varepsilon$-CE can be improved to $\exp(\poly(1/\varepsilon))$.

\paragraph{Intuition for \cref{prop:ramsey}.} To gain some intuitions for how the proof should proceed, suppose that the same pair $(\Phi,\Psi)$ satisfies~\eqref{eq:ramsey-system} in every round, and iterate both deviations $d$ times, starting from $\x^{\{0\}}=\x\ind{0}$ and an arbitrary $\y^{\{0\}}\in\Y$:
\[
 \x^{\{\ell\}}=\Phi(\x^{\{\ell-1\}}),\qquad \y^{\{j\}}=\Psi(\y^{\{j-1\}}),\qquad 1\leq\ell,j\leq d.
\]
The support update gives $\x^{\{\ell\}}\in\D_{\ell+1}$, so if $K>d$, then the condition of round $d+1$ applies to all the pairs $(\x^{\{\ell\}},\y^{\{j\}})$ with $0\leq\ell,j<d$, and each of them has total gain at least $\delta$. However, averaged over these $d^2$ pairs, the gains of player $1$ telescope along its path: $\frac1d\sum_{\ell<d}[\UX(\x^{\{\ell+1\}},\y)-\UX(\x^{\{\ell\}},\y)]\leq\frac1d$ for every $\y$, and similarly for player $2$. So the average total gain is at most $2/d$, which is less than $\delta$ when $d>2/\delta$. Hence $K\leq d$ in this case.

In general, the deviations change from round to round. To extend the telescoping argument to the condition of a round $t$, player $1$ follows the path $(\x^{\{\ell\}})$ obtained by applying the maps $\Phi_{t_1},\ldots,\Phi_{t_d}$ of \emph{earlier} rounds $t_1<\cdots<t_d<t$, so that the path stays in $\D_t$. Player $2$ follows the path $(\y^{\{j\}})$ obtained by applying the maps $\Psi_{s_1},\ldots,\Psi_{s_d}$ of \emph{later} rounds $s_1>\cdots>s_d>t$, which is allowed because~\eqref{eq:ramsey-system} holds for every $\y\in\Y$. Telescoping then works if applying $\Phi_t$ to $\x^{\{\ell-1\}}$ gives approximately the same payoffs as applying $\Phi_{t_\ell}$, which gives $\x^{\{\ell\}}$, and similarly for $\Psi_t$ and $\Psi_{s_j}$. To find rounds $t_1<\cdots<t_d<t<s_d<\cdots<s_1$ with this property, we color every set of rounds by the discretized payoffs of the strategies obtained by composing their deviations, and apply Ramsey's theorem. The details are in \cref{sec:ramsey}.

\paragraph{General games.} While the key ideas of \Cref{alg:ce} are motivated by the LP formulation of CE, the algorithm generalizes to the two-player games of \cref{sec:convex-games}, even though NFCE does not have an LP formulation. To compute an approximate primal solution, we use the finiteness of $\D_k$, which allows us to perform a \emph{brute-force} search over the weights of a distribution on $\D_k$ (\cref{alg:nfce} in \cref{app:general-ce}). For the dual solution, the key observation is that the algorithm only needs the partial dual solution $\Phi_k$ to proceed, which avoids computing the intractable map $\Psi_k:\Y\to\Y$. These modifications give \cref{thm:ce-general}, restated below; its formal version is \cref{thm:general-ce-formal}.

\thmCeGeneral*

\section{Conclusion and Open problems}\label{sec:conclusion}

Our work significantly advances the complexity landscape of sparse (C)CE in normal-form games, which was previously not well understood. Several questions remain open. In two-player games, it is open whether CCE of constant sparsity can be computed at inverse-polynomial accuracy, and whether the tower sparsity of our CE algorithm can be significantly improved. With three or more players, the complexity of constant-sparsity CCE and CE at constant accuracy is also open. More broadly, finding the optimal tradeoff between sparsity and accuracy is an interesting future direction.

\section*{AI Methodology}

For the lower bounds, we used AI models as follows. The $3$-player lower bound (\cref{thm:three}) arose after guiding GPT-6 to encode the repeated kibitzer game of \cite{PR} together with the use of audits similar to the Matching Pennies construction of \cite{DGP}. For the $2$-player lower bound (\cref{thm:two}), shortly after OpenAI made public their claimed proof for the PCP-for-PPAD conjecture, we realized that the hardness of the \emph{ex-ante} BNE (that the resolution of the conjecture gives) could help with removing the need for the kibitzer and indeed after extensive interactions with GPT-6 we showed the result for CE (and \cref{thm:threeqp,thm:twoqp} arose naturally after some standard padding). For the upper bounds, we used AI models as follows. The idea of support expansion, which computes a sparse equilibrium by solving a sequence of restricted linear programs (\cref{sec:ce}), arose from our investigation of a stronger notion of correlated equilibrium in bimatrix games, and of whether such an equilibrium with subpolynomial sparsity can be computed in polynomial time. To make the analysis tractable, we first studied the special case of CCE, for which the algorithm is simpler: it terminates after $\exp(\poly(1/\eps))$ rounds, and therefore produces an $\eps$-CCE with the same sparsity. We then asked GPT-6 (Astra) to improve our analysis and to extend it to CE. It succeeded, which led to the current CE algorithm (\cref{alg:ce} and \cref{alg:nfce}) and its guarantees (\cref{thm:ce-nf,thm:ce-general}). Later, an independent run of GPT-6 in Codex produced the current CCE algorithm (\cref{alg:nfcce}), which is highlighted in the main text because it is simpler and runs in time polynomial in $1/\eps$. After understanding the new algorithms and analyses, we instructed GPT to present the results in the general class of games we consider in \cref{sec:upper}. Finally, for both upper and lower bounds we used Claude Opus to assist with writing.

\section*{Acknowledgments}
C.D. was supported by a Simons Investigator Award, a Simons Collaboration on Algorithmic Fairness, ONR MURI grant N00014-25-1-2116, ONR grant N00014-25-1-2296. G.F. was supported in part by the National Science Foundation award CCF-2443068, the Office of Naval Research grant N000142512296, and an AI2050 Early Career Fellowship.

\newpage

\appendix

\section{Proofs for Section \ref{sec:lower}}\label{app:lower}

\subsection{Proofs for Section \ref{sec:source}}\label{app:source}

\begin{proof}[Proof of \cref{lem:source}]
Part (a) is~\cite{Rub18}; see also \cite[Theorem~10]{PR}. For part (b)\footnote{To the best of our knowledge, this connection has not been explicitly noted in the literature.}, we use the construction from \cite[Section~8 of the full version]{Rub18}. Take a polymatrix game as in \cref{ass:pcp}, with vertex set $V$ and edge set $E$; we may assume that every vertex has an incident edge, since an isolated vertex has regret zero, so that the prior defined below has positive marginals. The types of Bayesian player $i$ are the vertices on side $i$, the prior is uniform over the edges, and $u_i(\theta,a)$ is the payoff of vertex $\theta_i$ in the edge game $\theta=(\theta_1,\theta_2)$. Thus a Bayesian profile $y$ specifies exactly one mixed action for each vertex.

Let $r_v$ be the polymatrix regret of vertex $v$, and let $i$ denote the side of $v$. Conditional on type $v$, the opponent's type is a uniformly random neighbor of $v$. Bayesian regret averages the deviation gains over its $d(v)$ incident edges, whereas polymatrix regret is one third of their sum. Hence
\[
 r_v=\frac{d(v)}3\Reg_i(y;v),
 \qquad
 \Reg(y)=\sum_v\frac{d(v)}{|E|}\Reg_i(y;v)
        =\frac3{|E|}\sum_v r_v.
\]
Choose a rational $\gamma\in(0,\delta_*\varepsilon_*]$. If $\Reg(y)\leq\gamma$, then
\[
 \bigl|\{v:r_v>\varepsilon_*\}\bigr|
 \leq\frac{\sum_v r_v}{\varepsilon_*}
 =\frac{|E|\Reg(y)}{3\varepsilon_*}
 \leq\frac{|V|\gamma}{\varepsilon_*}
 \leq\delta_*|V|,
\]
where we used $|E|\leq3|V|$. Thus the decoded profile solves the PPAD-hard problem in \cref{ass:pcp}, proving part (b).
\end{proof}

\subsection{Proofs for Section \ref{sec:repeated}}\label{app:repeated}

\begin{proof}[Proof of \cref{lem:rank}]
We use the barycentric spanner argument of~\cite[Proposition~2.2]{AK08}, in the local-search form that they use to compute approximate spanners. View laws as vectors, and for laws $c_1,\ldots,c_r$, let $L$ be the matrix with columns $c_1,\ldots,c_r$, and $\Delta=\det(L^{\mathsf T}L)$ its Gram determinant. First, find $r$ linearly independent laws $c_1,\ldots,c_r\in\mathcal C$ by Gaussian elimination. They form a basis of the span of $\mathcal C$, so every $c\in\mathcal C$ can be written as $c=\sum_s\alpha_sc_s$. Replacing $c_s$ by $c$ multiplies $L$ on the right by a matrix with determinant $\alpha_s$, and hence multiplies $\Delta$ by $\alpha_s^2$. As long as some $c\in\mathcal C$ has a coefficient with $|\alpha_s|>2$, we replace $c_s$ by $c$, which multiplies $\Delta$ by more than $4$. Every law has Euclidean norm at most $1$, so Hadamard's inequality gives $\Delta\leq1$ at all times. Moreover, if $d$ is the product of the denominators of the entries of the initial laws, then $d^{2r}\Delta$ is initially a positive integer, so the initial value of $\Delta$ is at least $d^{-2r}\geq2^{-2r\ell}$, where $\ell$ is the encoding length of $\mathcal C$. Hence there are fewer than $r\ell$ replacements. When no replacement is possible, every $c\in\mathcal C$ has $|\alpha_s|\leq2$ for every $s$, and since the laws $c_s$ are nonnegative, $c\leq\sum_s|\alpha_s|c_s\leq2\sum_sc_s$. Each step solves linear systems whose entries are entries of laws in $\mathcal C$, so it takes polynomial time. (Choosing $c_1,\ldots,c_r$ to maximize $\Delta$ gives the same bound without the factor $2$, but trying all choices takes time $|\mathcal C|^r$.)
\end{proof}

We will use three standard facts about the relative entropy (or Kullback–Leibler divergence), $\KL(P\|Q)=\sum_\omega P(\omega)\log\frac{P(\omega)}{Q(\omega)}$.

\begin{itemize}
    \item If $P\leq CQ$, then $\KL(P\|Q)\leq\log C$.
\item $\norm{P-Q}\leq\sqrt{2\KL(P\|Q)}$ (Pinsker's inequality)
\item $\displaystyle{\KL(P\|Q)=\sum_{h=1}^H\E_{\sigma_h\sim P}\Bigl[ \KL\bigl(P(o_h\mid\sigma_h)\,\big\|\,Q(o_h\mid\sigma_h)\bigr)\Bigr]}$ (chain rule)
\end{itemize}

\begin{proof}[Proof of \cref{lem:transfer}]
Fix a round $h$ and a realizable history $\sigma$ under $P$ (and thus also under $Q$), and let $d_h(\sigma)$ be the relative entropy between the conditional laws of $o_h$ given $\sigma_h=\sigma$ under $P$ and under $Q$. Since $|g|\leq1$, Pinsker's inequality gives
\[
 \E_P[g(\sigma_h,o_h)\mid\sigma_h=\sigma]
 \geq\E_Q[g(\sigma_h,o_h)\mid\sigma_h=\sigma]-\sqrt{2d_h(\sigma)}
 \geq\beta-\sqrt{2d_h(\sigma)}.
\]
Averaging over $h$ and $\sigma_h\sim P$, we get:
\begin{align*}
\E_P\Bigl[\frac1H\sum_h g(\sigma_h,o_h)\Bigr]
&\geq \beta-\frac1H\sum_h
    \E_P\bigl[\sqrt{2d_h(\sigma_h)}\bigr]
&&\\
&\geq \beta-\sqrt{\frac2H\sum_h\E_P[d_h(\sigma_h)]}
&&\text{(Jensen's inequality)}\\
&= \beta-\sqrt{\frac{2\KL(P\|Q)}H}
&&\text{(chain rule)}\\
&\geq \beta-\sqrt{\frac{2\log C}H}
&&\text{(}\KL(P\|Q)\leq\log C\text{)}.
\qedhere
\end{align*}
\end{proof}

\subsection{Proofs for Section \ref{sec:encoding}}\label{app:encoding}

For a law $p\in\Delta(Z_j)$ and a prefix $v$ of length $h-1$, let $p(v)$ be the probability that the transcript begins with $v$, and $p(v,q)$ the probability that it begins with $v$ followed by the round-$h$ query $q$. Let $p(q\mid v)=p(v,q)/p(v)$, and let $p(\cdot\mid v,q)\in\Delta(A_j)$ be the conditional law of the round-$h$ answer given this beginning. Thus $p$ is causal iff $p(v,q)=p(v)/\nq{j,h}$ for every round $h$, prefix $v$ of length $h-1$, and query $q\in\mathcal Q_{j,h}$. For a round-$h$ observation $(\sigma,\theta)$ of player $j$, let $v(\sigma)$ and $q(\sigma,\theta)$ be the prefix and the query that it determines; for every play $\omega$, we have $v(\sigma_h)=z_{j,<h}(\omega)$ and $q(\sigma_h,\theta_{j,h}(\omega))=q_{j,h}(\omega)$. The decoding of $p$ is the legal strategy $x_j(\cdot\mid\sigma,\theta)=p(\cdot\mid v(\sigma),q(\sigma,\theta))$.

\begin{proof}[Proof of \cref{lem:represent}]
(b) follows by multiplying~\eqref{eq:represent} over the players and comparing~\eqref{eq:sim} with~\eqref{eq:play}. In (a), the claim about $\enc(x_j)$ follows from its definition, since the observations recorded in $z_j(\omega)$ are those of $\omega$. Now let $p$ be causal with decoding $x_j$, and let $z=z_j(\omega)$ have round-$h$ prefix $v_h$ and pair $(q_h,\alpha_h)$. By the chain rule,
\[
 p(z)=\prod_{h=1}^Hp(q_h\mid v_h)\,p(\alpha_h\mid v_h,q_h).
\]
Causality gives $p(q_h\mid v_h)=1/\nq{j,h}$. Since $z$ comes from a play, its prefix and query are the ones recorded in its round-$h$ observation, $v_h=v(\sigma_h)$ and $q_h=q(\sigma_h,\theta_{j,h}(\omega))$, so $p(\alpha_h\mid v_h,q_h)=x_j(\alpha_h\mid\sigma_h,\theta_{j,h}(\omega))$.
\end{proof}

With independent causal transcripts, every check passes with probability exactly $1/\nq{j,h}$, independently of what happened before. The next lemma says that this remains approximately true, with an error bounded by the causality errors. For a round $h$, let $S_h$ be the event that the simulation passes all checks of the first $h$ rounds, and let
\[
 \lambda_{>h}=\prod_j\prod_{\ell>h}\frac1{\nq{j,\ell}}
\]
be the probability that uniformly random queries pass all checks after round $h$. In particular, $\lambda_{>0}=\lambda$.

\begin{lemma}[Near causality suffices]\label{lem:nearcausal}
Run the simulation with transcripts $z\sim\pi$, and let $\delta_\pi=\sum_j\err_j(\pi)$. For any $h\in\{0,\ldots,H\}$ and any payoff $F\in[-1,1]$ determined by the first $h$ outcomes,
\[
 \Bigl|\E[F\ind_{S_H}]
 -\lambda_{>h}\E[F\ind_{S_h}]\Bigr |
 \leq\delta_\pi.
\]
In particular ($h=0$ and $F=1$), the success probability $\Qsim_\pi(\Omega)$ is within $\delta_\pi$ of $\lambda$.
\end{lemma}

\begin{proof}
Starting with $\E[F\ind_{S_H}]$, replace each check after round $h$ by the factor $1/\nq{j,\ell}$, working backwards from the last check. After all replacements, the expression is $\lambda_{>h}\E[F\ind_{S_h}]$. Consider replacing the check of player $j$ in round $\ell>h$. Fix nature's random tape, the earlier pairs $z_{j,<\ell}=v$, and the other transcripts $z_{-j}=\tilde z$. These determine whether the check is reached and, if it is, the value of $F$ and the query that must be matched. None depends on the current query or later entries of $z_j$. Thus replacing this check by $1/\nq{j,\ell}$ changes the expectation by at most
\[
 \sum_{v,q,\tilde z}
 \left|
 \E_\pi\!\left[
 f_{(\ell,v,q)}(z_j)\ind\{z_{-j}=\tilde z\}
 \right]\right|.
\]
Indeed, each summand compares the probability of the required query after the prefix $v$ with $1/\nq{j,\ell}$ times the probability of that prefix. The payoff and the factors from already replaced checks have absolute value at most one. The same bound holds after averaging over nature's randomness. Each test occurs in at most one replacement, so the total change is at most $\sum_j\err_j(\pi)=\delta_\pi$.
\end{proof}

The following lemma contains the claims about the repaired laws $p^{\mathrm c}$ that we use in \cref{sec:encoding}.
\begin{lemma}[Repairing a law]\label{lem:repair}
For $p\in\Delta(Z_j)$, let $p^{\mathrm c}$ be the law that draws every query uniformly and every answer from the conditional answer law of $p$:
\[
 p^{\mathrm c}(z)=\lambda_j\prod_{h=1}^Hp(\alpha_h\mid v_h,q_h)
 \qquad\text{for } z=(q_1,\alpha_1,\ldots,q_H,\alpha_H),
\]
where $v_h=(q_1,\alpha_1,\ldots,q_{h-1},\alpha_{h-1})$ is the prefix of $z$ before round $h$. Then $p^{\mathrm c}$ is causal and $\norm{p^{\mathrm c}-p}\leq\err_j(p)$.
\end{lemma}

\begin{proof}[Proof of \cref{lem:repair}]
Causality is clear from the definition. We change $p$ into $p^{\mathrm c}$ one round at a time, starting from the last round. For $s=0,\ldots,H$, let $p_s$ be the law that generates a transcript round by round, drawing the answers from the conditional answer laws of $p$, the queries of rounds $1,\ldots,H-s$ from the conditional query laws of $p$, and the queries of the remaining rounds uniformly. Then $p_0=p$ and $p_H=p^{\mathrm c}$. The laws $p_s$ and $p_{s+1}$ differ only in how they draw the query of round $h=H-s$. Both draw the first $h-1$ pairs from the law of $p$, both continue in the same way after the round-$h$ query, and the probability of the beginning $(v,q)$ is $p(v,q)$ under $p_s$ and $p(v)/\nq{j,h}$ under $p_{s+1}$. Hence $\norm{p_{s+1}-p_s}\leq\sum_{v,q}|p(v,q)-p(v)/\nq{j,h}|$, which is the part of $\err_j(p)$ that comes from the tests of round $h$. Summing over $s$ proves the lemma.
\end{proof}

In \cref{lem:reference}, with two players, $k_1=2$ and $k_2=1$, and with three players, $k_i$ is the next player after $i$ in a cyclic order. The conditional laws in $\mathcal C_i$ are normalized columns of the matrix $\nu_{ik_i}$, which is obtained from $\mu_{ik_i}$ by adding up the rows and the columns of actions that contain the same transcript, so the number $r$ of laws given by \cref{lem:rank} satisfies $r\leq\rank\nu_{ik_i}\leq\rank\mu_{ik_i}\leq T$; the second inequality holds because $\nu_{ik_i}=F_i\,\mu_{ik_i}F_{k_i}^{\mathsf T}$ for the $0/1$ matrices $F_j$ that map each action of player $j$ to its transcript, and the third is \cref{lem:rank-sparsity}, since $\mu$ is $T$-sparse. This is the only place where the hardness proofs use sparsity. Thus every law in $\mathcal C_i$ is at most $2r\bar\nu_i\leq2T\bar\nu_i$.

\begin{proof}[Proof of \cref{lem:reference}]
Causality holds because $\bar\nu_i^{\mathrm c}$, $\nu_i^{\mathrm c}$, and $\unif_i$ are causal, and the computability claims are clear, given \cref{lem:rank}. Each set $\mathcal C_i$ is nonempty, because player $k_i$ has a transcript $\tilde z$ with $\nu_{k_i}(\tilde z)\geq1/M\geq M^{-2}$.

We first show that $\bar\nu_i\leq3\widehat\nu_i$ and $\nu_i\leq3\widehat\nu_i$. Let $c=\nu_{ik}(\cdot\mid z_k=\tilde z)$ be a law in $\mathcal C_i$, where $k=k_i$. For every test $\kappa$ of $i$, we have $\E_c[f_\kappa]=\E_{\nu_{ik}}[f_\kappa(z_i)\ind\{z_k=\tilde z\}]/\nu_k(\tilde z)$, so
\[
 \err_i(c)\leq\frac{\err_i(\nu_{ik})}{\nu_k(\tilde z)}\leq M^2\delta\leq\frac1M.
\]
Since $\err_i$ is convex, as a sum of absolute values of linear functions, also $\err_i(\bar\nu_i)\leq1/M$. The error of the marginal $\nu_i$ is at most $\err_i(\nu_{ik})\leq\delta\leq1/M$. So by \cref{lem:repair}, $\bar\nu_i(z)\leq\bar\nu_i^{\mathrm c}(z)+1/M$ and $\nu_i(z)\leq \nu_i^{\mathrm c}(z)+1/M$ for every $z$. Since $1/M\leq\unif_i(z)$, we get $\bar\nu_i\leq\bar\nu_i^{\mathrm c}+\unif_i\leq3\widehat\nu_i$ and $\nu_i\leq \nu_i^{\mathrm c}+\unif_i\leq3\widehat\nu_i$.

Now fix players $i\neq k$ and transcripts $z\in Z_i$ and $\tilde z\in Z_k$. Since $\nu_{ki}$ is the transpose of $\nu_{ik}$, the claim is symmetric in $i$ and $k$, so we may assume that $k=k_i$. If $\nu_k(\tilde z)\geq M^{-2}$, then the law $\nu_{ik}(\cdot\mid z_k=\tilde z)$ is in $\mathcal C_i$, so it is at most $2T\bar\nu_i$, and
\[
 \nu_{ik}(z,\tilde z)=\nu_k(\tilde z)\,\nu_{ik}(z\mid z_k=\tilde z)
 \leq 2T\,\bar\nu_i(z)\,\nu_k(\tilde z)
 \leq18T\,\widehat\nu_i(z)\,\widehat\nu_k(\tilde z).
\]
Otherwise, since also $\unif_i\leq3\widehat\nu_i$ and $\unif_k\leq3\widehat\nu_k$,
\[
 \nu_{ik}(z,\tilde z)\leq \nu_k(\tilde z)<M^{-2}
 \leq\unif_i(z)\,\unif_k(\tilde z)
 \leq9\,\widehat\nu_i(z)\,\widehat\nu_k(\tilde z).\qedhere
\]
\end{proof}

\begin{proof}[Proof of \cref{prop:measure}]
The first claim is \cref{lem:nearcausal} with $h=0$ and $F=1$. For the second, monotonicity of $\Qsim$ and \cref{lem:represent}(b) give $\Qsim_\pi\leq C\,\Qsim_{\otimes_jp_j}=C\lambda\,Q_x$, so $P\leq\bigl(C\lambda/\Qsim_\pi(\Omega)\bigr)\,Q_x\leq2C\,Q_x$.
\end{proof}

\subsection{Proofs for Section \ref{sec:three}}\label{app:three}

\begin{proof}[Proof of \cref{lem:certificate}]
There are at most $H|\mathcal O|^{H-1}\leq|A_1|^H|\mathcal O|^{H-1}\leq M$ histories. If some $y^\sigma$ is an every-type-$\varepsilon_0$ BNE, return it. Otherwise, define $x^\dagger$ at each history $\sigma$ as follows. By~\eqref{eq:challenge}, the challenge $(i,\theta_i,c)$ earns the kibitzer the expected gain of type $\theta_i$ from switching from $y^\sigma_i(\theta_i)$ to $c$. Let $x^\dagger_{\mathsf K}(\sigma)$ be a challenge that maximizes this gain; it earns the largest regret of a type under $y^\sigma$, which exceeds $\varepsilon_0$. For $i\in\{1,2\}$ and every type $\theta_i$, let $x_i^\dagger(\sigma,\theta_i)$ be a best response of type $\theta_i$ to $y^\sigma_{i'}$. The round payoff of player $i$ is zero unless the kibitzer challenges $i$. When the challenge is $(i,\theta_i,c)$, the expected round payoff of $i$ is the advantage of its best response over $c$, which is nonnegative. All these quantities are rational and computable in time polynomial in $M$ and in the encoding lengths of $G$ and $x$.
\end{proof}

\begin{proof}[Proof of \cref{lem:audit3}]
Every player can secure $-1$: if it draws its transcript from $\unif_j$ and audits nobody, its expected payments are zero and its simulation payoff is at least $-1$. So the CCE inequalities give $R_j(\mu)\geq -1-\varepsilon$ for every player, and since the game is zero-sum, $R_j(\mu)\leq2+2\varepsilon$. Now consider a term $F=\E_\mu[f_\kappa(z_i)\ind\{z_k=\tilde z\}]$ of $\err_i(\nu_{ik})$, and let $j$ be the third player. If $j$ draws its transcript from $\unif_j$ and performs the audit $(i,\kappa,\tilde z,s)$ with $s$ the sign of $F$, it earns at least $W|F|-1$. The CCE inequality for this deviation gives $W|F|-1\leq R_j(\mu)+\varepsilon\leq2+3\varepsilon$, so $|F|\leq6/W$. Finally, player $i$ has at most $|Z_i|$ tests per round, hence at most $HM$ tests, so $\err_i(\nu_{ik})$ has at most $HM^2$ terms, and $\err_i(\nu_{ik})\leq6HM^2/W=\delta$.
\end{proof}

\subsection{Proofs for Section \ref{sec:size}}\label{app:size}

In both reductions, $|R_j|\leq\Rmax$, where $\Rmax=1+3W$ with three players and $\Rmax=1+2W$ with two players, and we normalize the utilities as in \cref{sec:size}. The next lemma bounds the size of the normalized games and the accuracy $\varepsilon/(2\Rmax)$, for every horizon.

\begin{lemma}[Size of the reductions]\label{lem:size}
Let $G$ be a source game of encoding length $|G|\geq2$, and let $H\geq1$. Then $\log M=O(H\log|G|)$, and the normalized games of \cref{sec:three,sec:two} with horizon $H$ have encoding length $N_0$ with $\log N_0=O(H\log|G|)$ and can be constructed in time $\exp(O(H\log|G|))$. Moreover, $\varepsilon/(2\Rmax)\geq\varepsilon_0/(9344\,M^{12})$ with three players, and $\varepsilon/(2\Rmax)\geq\gamma^2/(57344\,M^{9+2c_\zeta})$ with two players, where $c_\zeta=\log_2(1/\zeta)$.
\end{lemma}

\begin{proof}
Recall that $|Z_j|=|A_j|^H|\Theta_j|^H|\mathcal O|^{H-1}$, where $|A_j|$, $|\Theta_j|$, and $|\mathcal O|$ are polynomial in $|G|$, so $\log M=O(H\log|G|)$. Also, $M\geq2^H$, since players $1$ and $2$ have two actions, so $H\leq\log_2M\leq M$. Hence each player has at most $HM$ tests and at most $2^HHM\leq HM^2$ pattern tests, and the action sets of the normal-form games have at most $M(1+4HM^2)\leq5M^4$ elements with three players, and at most $M(1+2HM^2)\leq3M^4$ elements with two players. A transcript profile determines the simulated play so each payoff is computable in time polynomial in $M$ and $|G|$; this gives the bounds on $N_0$ and on the construction time.

Since $|Z_j|=|A_j|^H/\lambda_j$, we have $\lambda_j\geq1/M$, so $\lambda\geq M^{-3}$ with three players and $\lambda\geq M^{-2}$ with two players. With three players, $W=24HM^5/\lambda$, so
\[
 \frac\varepsilon{2\Rmax}\geq\frac{\lambda^2\varepsilon_0}{9344\,HM^5}
 \geq\frac{\varepsilon_0}{9344\,M^{12}}.
\]
With two players, $W=3HM^4/\varepsilon$; moreover, $\zeta^H=2^{-c_\zeta H}\geq M^{-c_\zeta}$, so
\[
 \frac\varepsilon{2\Rmax}\geq\frac{\varepsilon^2}{14\,HM^4}
 \geq\frac{\gamma^2}{57344\,M^{9+2c_\zeta}}.\qedhere
\]
\end{proof}

\section{Two players: correlated equilibria (proof of \texorpdfstring{\cref{thm:two}}{Theorem 2})}\label{sec:two}

In this appendix, we prove \cref{thm:two}, using the framework of \cref{sec:source,sec:repeated,sec:encoding}. We start from the problem of computing a Bayesian profile with small ex-ante regret (\cref{lem:source}(b)), the sum of the two players' gains from best responding. Without a kibitzer, the game is not zero-sum, so the contradiction must come from the CE inequality of one player, for a \emph{swap} that changes one answer of its recommended transcript to a best response. Discounting makes the effect of a swap on later rounds negligible, and now audits test \emph{patterns}, which makes them closed under swaps.

\paragraph{The discounted game.} Let $\gamma$ be the constant of \cref{lem:source}(b), and $\zeta=\gamma/32$. The discounted game repeats $G$ for $H$ rounds, with fresh types: in round $h$, nature draws $\theta_h\sim\rho$, each player $i$ observes $\sigma_h$ and its type $\theta_{i,h}$ and chooses an action $a_{i,h}$, and the outcome $o_h=(\theta_h,a_h)$ becomes public. Writing $u_i(o)=u_i(\theta,a)$ for $o=(\theta,a)$, the payoff of player $i$ is $\Gamma_i(\omega)=\sum_{h=1}^H\zeta^h\,u_i(o_h)\in[0,1]$; since $\zeta\leq1/32$, every round weighs much more than all later rounds together: $\sum_{\ell>h}\zeta^\ell\leq2\zeta^{h+1}$. \Cref{prop:two} below applies to $T$-sparse equilibria for every $T$ such that
\begin{equation}\label{eq:H2}
 \textstyle\sqrt{2\log(36T)/H}\leq\gamma/4,
\end{equation}
for instance with $H=\lceil32\log(36T)/\gamma^2\rceil$. For a legal profile $x$, define $y^\sigma$ as in \cref{sec:three}, and let $b_i(\sigma,\theta_i)\in A_i$ be a best response of type $\theta_i$ to $y^\sigma_{i'}$. In an outcome $o=(\theta,a)$, the best-response gain of player $i$ is $\gain_i(\sigma,o)=u_i(\theta,a^{i\leftarrow b_i(\sigma,\theta_i)})-u_i(\theta,a)\in[-1,1]$; in a round played at $\sigma$ with both players using $x$, $\E[\gain_1(\sigma,o)+\gain_2(\sigma,o)]=\Reg(y^\sigma)$, as best responses achieve every type's regret.

\paragraph{The normal-form game.} We encode the discounted game by transcripts, with simulation payoffs $V_i\in[0,1]$, and audits that test patterns. A \emph{pattern} of length $h-1$ for player $i$ is a prefix of length $h-1$ in which some answers may be replaced by a wildcard $\ast$, and a transcript \emph{matches} it if its first $h-1$ pairs agree with it at every entry that is not a wildcard. For a pattern $v$ of length $h-1$ and a query $q\in\mathcal Q_{i,h}$, the \emph{pattern test} $f_{(v,q)}(z_i)=\ind\{z_i\text{ matches }v\text{ and }q_{i,h}=q\}-\ind\{z_i\text{ matches }v\}/\nq{i,h}$ is the sum of the tests obtained by filling in the wildcards of $v$ in all possible ways, and has expectation zero under causal laws. Player $i$'s action consists of a transcript $z_i\in Z_i$ and, optionally, an audit $(v,q,s)$ of its opponent, with a pattern test $(v,q)$ of $i'$ and a sign $s\in\{-1,1\}$, which transfers $W\cdot s\cdot f_{(v,q)}(z_{i'})$ from $i'$ to $i$. An audit refers to no other transcript; instead, in a correlated equilibrium, the auditor can choose it as a function of its own recommended transcript. Utilities are defined as with three players, so $|R_i|\leq1+2W$. Let $\nu\in\Delta(Z_1\times Z_2)$ be the law of the recommended transcripts. We set $\varepsilon=\lambda\zeta^H\gamma/64$, $\delta=\varepsilon/M^3$, and $W=3HM/\delta$. As with three players, a large causality error would let the opponent profit from an audit (\cref{app:two}):

\begin{lemma}[Audits enforce causality]\label{lem:audit2}
If $\mu$ is an $\varepsilon$-CE of this game, then $\err_1(\nu)\leq\delta$ and $\err_2(\nu)\leq\delta$.
\end{lemma}

\paragraph{Swaps.} Fix a player $i$, a round $r$, and a rule $b$ that assigns an action $b(\sigma,\theta)\in A_i$ to every round-$r$ observation $(\sigma,\theta)$ of $i$. The \emph{swap} $\psi:Z_i\to Z_i$ replaces the round-$r$ answer of a transcript by $b$ applied to the round-$r$ observation recorded in its first $r$ queries. Replacing the recommended transcript $z_i$ by $\psi(z_i)$ is a deviation that depends only on the recommendation of $i$, with \emph{gain} $\E_\nu[V_i(\psi(z_i),z_{i'})-V_i(z)]$. It also changes the audit payments of $i$, but the opponent can collect this change itself by modifying its recommended audit, because, for every pattern test $f$ of $i$, $f\circ\psi$ is zero or another pattern test. So the CE inequalities of both players give the next lemma (\cref{app:two}).

\begin{lemma}[Swaps gain little in a CE]\label{lem:swapupper}
If $\mu$ is an $\varepsilon$-CE of this game, then every swap has gain at most $2\varepsilon$.
\end{lemma}

Along a play $\omega$, the swap changes the round-$r$ payoff of $i$ by
\[
 \gain_\psi(\omega)=u_i\bigl(\theta_r,a_r^{i\leftarrow b(\sigma_r,\theta_{i,r}(\omega))}\bigr)-u_i(\theta_r,a_r),
\]
where $\theta_r$ and $a_r$ are the round-$r$ types and actions in $\omega$. It may also change the later rounds arbitrarily, through their histories, but discounting makes them negligible, and near causality controls its effect on the later checks (\cref{app:two}):

\begin{lemma}[Gain of a swap]\label{lem:swaplower}
Suppose that $\err_1(\nu)\leq\delta$ and $\err_2(\nu)\leq\delta$. Then the swap $\psi$ of player $i$ in round $r$ has gain at least $\zeta^r\,\Qsim_\nu[\gain_\psi]-2\lambda\zeta^{r+1}-\delta$.
\end{lemma}

\begin{proposition}\label{prop:two}
Let $\mu$ be a $T$-sparse $\varepsilon$-CE of the game above, where $T$ satisfies~\eqref{eq:H2}, and let $x$ be the reference profile of $\mu$. Then $\Reg(y^\sigma)\leq\gamma$ for some history $\sigma$. In particular, a Bayesian profile $y$ with $\Reg(y)\leq\gamma$ can be computed from $\mu$ in time polynomial in $M$, $|G|$, and the encoding length of $\mu$.
\end{proposition}

\begin{proof}[Proof sketch (\cref{app:two})]
By \cref{lem:audit2,lem:reference,prop:measure}, the simulation with $z\sim\nu$ succeeds with probability at least $\lambda/2$, and its law $P$ given success satisfies $P\leq36T\,Q_x$. If $\Reg(y^\sigma)>\gamma$ at every history $\sigma$, then applying \cref{lem:transfer} and~\eqref{eq:H2} to the average gain $(\gain_1+\gain_2)/2$ gives a player $i$ and a round $r$ with $\E_P[\gain_i(\sigma_r,o_r)]\geq\gamma/4$. The swap $\psi$ of player $i$ in round $r$ that best responds to $x$ has $\gain_\psi(\omega)=\gain_i(\sigma_r(\omega),o_r(\omega))$, so $\Qsim_\nu[\gain_\psi]\geq\lambda\gamma/8$, and by \cref{lem:swaplower}, its gain is at least $\lambda\zeta^r\gamma/16-\delta\geq3\varepsilon$, which contradicts \cref{lem:swapupper}.
\end{proof}

\subsection{Proofs}\label{app:two}

\begin{proof}[Proof of \cref{lem:audit2}]
We bound $\err_1(\nu)$; the other bound is symmetric. The terms of $\err_1(\nu)$ are $F(\kappa,\tilde z)=\E_\mu[f_\kappa(z_1)\ind\{z_2=\tilde z\}]$, for tests $\kappa$ of player $1$ and transcripts $\tilde z\in Z_2$. Consider the following deviation of player $2$: when its recommended transcript is $\tilde z$, it draws a fresh transcript from $\unif_2$ and audits $(\kappa,s)$, where $\kappa$ and $s$ maximize $s\,F(\kappa,\tilde z)$. This deviation has a nonnegative simulation payoff. Its expected payment for player $1$'s audit is zero, because its new transcript is causal and independent of all recommendations. Its expected receipt is $W\sum_{\tilde z}\max_\kappa|F(\kappa,\tilde z)|$. Similarly, player $1$ earns a nonnegative utility by drawing a fresh transcript from $\unif_1$ and auditing nobody. We add the CE inequalities of these two deviations. Since the transfers cancel in $R_1+R_2$, we obtain
\[
 W\sum_{\tilde z}\max_\kappa|F(\kappa,\tilde z)|
 \leq\E_\mu[R_1+R_2]+2\varepsilon
 =\E_\mu[V_1+V_2]+2\varepsilon\leq3.
\]
Player $1$ has at most $|Z_1|$ tests per round, hence at most $HM$ tests, so $\err_1(\nu)=\sum_{\kappa,\tilde z}|F(\kappa,\tilde z)|\leq3HM/W=\delta$.
\end{proof}

\begin{proof}[Proof of \cref{lem:swapupper}]
We first show that for every pattern test $(v,q)$ of player $i$, the function $f_{(v,q)}\circ\psi$ is either zero or another pattern test. A swap changes no query and only the round-$r$ answer. If $v$ does not cover round $r$, or has a wildcard there, then $f_{(v,q)}\circ\psi=f_{(v,q)}$. Otherwise, let $\alpha$ be the round-$r$ answer of $v$. Since patterns specify all their queries, the queries of rounds $1,\ldots,r$ of $v$ record a round-$r$ observation $(\sigma',\theta')$, and a swapped transcript whose first $r$ queries are those of $v$ has round-$r$ answer $b(\sigma',\theta')$. Hence, if $b(\sigma',\theta')=\alpha$, then $f_{(v,q)}\circ\psi=f_{(v',q)}$, where $v'$ is obtained from $v$ by replacing $\alpha$ with $\ast$; and if $b(\sigma',\theta')\neq\alpha$, then $f_{(v,q)}\circ\psi=0$.

Now let player $i$ play $\psi(z_i)$ instead of its recommended transcript $z_i$, and keep its recommended audit. Its receipts do not change, since they depend only on the transcript of its opponent. Let $I$ be the resulting expected increase of its payments. The CE inequality for this deviation states that the gain of the swap minus $I$ is at most $\varepsilon$. Next, let the opponent keep its transcript and replace each recommended audit $(v,q,s)$ by the audit $(v',q,s)$ with $f_{(v',q)}=f_{(v,q)}\circ\psi$, or by no audit if $f_{(v,q)}\circ\psi=0$. This deviation depends only on the recommendation of the opponent, increases its receipts by exactly $I$, and changes nothing else. So its CE inequality gives $I\leq\varepsilon$, and the gain of the swap is at most $2\varepsilon$.
\end{proof}

\begin{proof}[Proof of \cref{lem:swaplower}]
We couple two simulations, which use the same transcripts $z\sim\nu$ and the same random choices of nature: the original simulation with the transcripts $z$, and the swapped simulation with the transcripts $(\psi(z_i),z_{i'})$. Let $\nu'$ be the law of the swapped transcripts, and mark the events and outcomes of the swapped simulation with a prime. The two simulations coincide until player $i$ acts in round $r$, where the swapped one plays $b(\sigma_r,\theta_{i,r})$ instead of $\alpha_{i,r}$. So $S'_\ell=S_\ell$ and $o'_\ell=o_\ell$ for $\ell<r$; also $S'_r=S_r$, because the round-$r$ checks do not depend on round-$r$ actions; and on $S_r$, we have $u_i(o'_r)-u_i(o_r)=\gain_\psi$.

The causality errors under $\nu'$ are also at most $\delta$. Indeed, the swap changes no query, and the first $\ell-1$ pairs of $\psi(z_i)$ are a function of the first $\ell-1$ pairs of $z_i$. So every term of a causality error under $\nu'$ is a sum of terms of the same error under $\nu$, and different terms under $\nu'$ use different terms under $\nu$. Hence \cref{lem:nearcausal} applies to both simulations, with $\delta_\nu,\delta_{\nu'}\leq2\delta$.

By~\eqref{eq:sim}, the gain of the swap is $\sum_\ell\zeta^\ell d_\ell$, where $d_\ell=\E[u_i(o'_\ell)\ind_{S'_H}]-\E[u_i(o_\ell)\ind_{S_H}]$. We bound each term.
\begin{itemize}
\item Let $\ell\leq r$. \cref{lem:nearcausal}, with $h=\ell$ and $F=u_i(o_\ell)$, allows us to replace $\ind_{S_H}$ by $\lambda_{>\ell}\ind_{S_\ell}$ and $\ind_{S'_H}$ by $\lambda_{>\ell}\ind_{S'_\ell}$, at a total cost of at most $4\delta$. After this replacement, the difference vanishes if $\ell<r$, and equals $\lambda_{>r}\E[\gain_\psi\ind_{S_r}]$ if $\ell=r$. By \cref{lem:nearcausal} again, with $h=r$ and $F=\gain_\psi$, the latter is at least $\E[\gain_\psi\ind_{S_H}]-2\delta =\Qsim_\nu[\gain_\psi]-2\delta$. So $d_\ell\geq-4\delta$ for $\ell<r$, and $d_r\geq\Qsim_\nu[\gain_\psi]-6\delta$.
\item Let $\ell>r$. Since $u_i\in[0,1]$, we have $d_\ell\geq-\mathbb P[S_H]\geq-\lambda-2\delta$, by \cref{lem:nearcausal} with $h=0$ and $F=1$.
\end{itemize}
Using $\sum_{\ell>r}\zeta^\ell\leq2\zeta^{r+1}$ and $6\delta\sum_\ell\zeta^\ell\leq12\zeta\delta\leq\delta$, we conclude that the gain is at least $\zeta^r\Qsim_\nu[\gain_\psi]-2\lambda\zeta^{r+1}-\delta$.
\end{proof}

\begin{proof}[Proof of \cref{prop:two}]
By \cref{lem:audit2}, and since $\delta\leq M^{-3}$, \cref{lem:reference} applies to $\mu$, and $x$ is computable in time polynomial in $M$ and in the encoding length of $\mu$. Given $x$, we compute $y^\sigma$ and $\Reg(y^\sigma)$ for every history $\sigma$, of which there are at most $H|\mathcal O|^{H-1}\leq M$, and output a $y^\sigma$ with $\Reg(y^\sigma)\leq\gamma$. We show that one exists.

Suppose instead that $\Reg(y^\sigma)>\gamma$ at every history $\sigma$. By \cref{lem:reference}, $\nu\leq18T\,\widehat\nu_1\otimes\widehat\nu_2$, where $\widehat\nu_1$ and $\widehat\nu_2$ represent $x_1$ and $x_2$; and $\delta_\nu\leq2\delta\leq\lambda/2$. By \cref{prop:measure}, the success probability $\Qsim_\nu(\Omega)$ is at least $\lambda/2$, and the law $P=\Qsim_\nu/\Qsim_\nu(\Omega)$ of the simulated play satisfies $P\leq36T\,Q_x$. Under $Q_x$, at every history $\sigma$, the average gain $(\gain_1+\gain_2)/2$ has expectation $\Reg(y^\sigma)/2>\gamma/2$. By \cref{lem:transfer} and~\eqref{eq:H2},
\[
 \frac1H\sum_{h=1}^H\E_P\Bigl[
 \frac{\gain_1(\sigma_h,o_h)+\gain_2(\sigma_h,o_h)}2\Bigr]
 \geq\frac\gamma2-\frac\gamma4=\frac\gamma4.
\]
So there are a player $i$ and a round $r$ with $\E_P[\gain_i(\sigma_r,o_r)]\geq\gamma/4$. Let $\psi$ be the swap of player $i$ in round $r$ with the rule $b(\sigma,\theta_i)=b_i(\sigma,\theta_i)$, which best responds to $x$. Then $\gain_\psi(\omega)=\gain_i(\sigma_r(\omega),o_r(\omega))$ for every play $\omega$, so
\[
 \Qsim_\nu[\gain_\psi]=\Qsim_\nu(\Omega)\,\E_P\bigl[\gain_i(\sigma_r,o_r)\bigr]
 \geq\frac\lambda2\cdot\frac\gamma4=\frac{\lambda\gamma}8.
\]
By \cref{lem:swaplower} and $2\zeta=\gamma/16$, the swap has gain at least
\[
 \lambda\zeta^r\Bigl(\frac\gamma8-\frac\gamma{16}\Bigr)-\delta
 =\frac{\lambda\zeta^r\gamma}{16}-\delta
 \geq\frac{\lambda\zeta^H\gamma}{16}-\delta
 =4\varepsilon-\delta\geq3\varepsilon,
\]
which contradicts \cref{lem:swapupper}.
\end{proof}

We can now prove \cref{thm:two}, which we restate.

\thmTwo*

\begin{proof}
The proof is the same as that of \cref{thm:three} in \cref{sec:size}, with the two-player game, $H=\lceil32\log(36T)/\gamma^2\rceil$, the two-player bounds of \cref{lem:size}, \eqref{eq:H2} instead of~\eqref{eq:H3}, \cref{prop:two} instead of \cref{prop:three}, and the source problem of \cref{lem:source}(b), which is PPAD-hard under \cref{ass:pcp}.
\end{proof}

\section{Quasipolynomial hardness (proofs of \texorpdfstring{\cref{thm:threeqp,thm:twoqp}}{Theorems 3 and 4})}\label{app:qp}

For \cref{thm:threeqp,thm:twoqp}, the horizon grows with $|G|$, and we pad the game with copies of actions, to turn the bounds of \cref{lem:size} into functions of its encoding length.

\begin{lemma}[Padding]\label{lem:padding}
Let $f_j:B'_j\to B_j$ be surjections, and consider the normal-form game with action sets $B'_j$ and utilities $U'_j(b')=U_j(f(b'))$, where $f(b')=(f_j(b'_j))_j$. If $\mu'$ is a $T$-sparse $\varepsilon$-CCE (resp., $\varepsilon$-CE) of this game, then the law $\mu$ of $f(b')$, for $b'\sim\mu'$, is a $T$-sparse $\varepsilon$-CCE (resp., $\varepsilon$-CE) of the game with utilities $U_j$.
\end{lemma}

\begin{proof}
For every player $j$, fix a map $g_j:B_j\to B'_j$ with $f_j(g_j(b))=b$ for every $b\in B_j$. First, $U'_j(\mu')=U_j(\mu)$. Now consider a deviation of player $j$ in the game with utilities $U_j$, which plays an action drawn from $\phi_j(b_j)$ when its recommendation is $b_j$. The deviation that plays $g_j(c)$, with $c$ drawn from $\phi_j(f_j(b'_j))$, when its recommendation is $b'_j$, obtains the same expected utility against $\mu'$. So the CE inequalities of $\mu$ follow from those of $\mu'$, and since constant maps $\phi_j$ give constant deviations, so do the CCE inequalities. Finally, the image of a product distribution is a product distribution, so $\mu$ is $T$-sparse.
\end{proof}

We now prove \cref{thm:threeqp,thm:twoqp}, which we restate.

\thmThreeQP*

\thmTwoQP*

\begin{proof}
We prove \cref{thm:threeqp}. The proof of \cref{thm:twoqp} is the same, with the two-player bounds of \cref{lem:size}, \eqref{eq:H2} instead of~\eqref{eq:H3}, \cref{prop:two} instead of \cref{prop:three}, and the source problem of \cref{lem:source}(b), which is PPAD-hard under \cref{ass:pcp}.

Fix $0<a<b<1$, and choose positive integers $r$ and $s$ such that $as<r<r+1<bs$; for instance, take $s$ with $(b-a)s>2$, so that the interval $(as,bs-1)$ has length larger than $1$, and an integer $r$ in this interval. Note that $s>r+1$, since $b<1$. Given a source game $G$, let $t=\lceil\log_2|G|\rceil$ and $H=t^r$, and construct the normalized game of \cref{sec:three} with this horizon. By \cref{lem:size}, its action sets have at most $5M^4=\exp(O(t^{r+1}))$ elements, its encoding length $N_0$ satisfies $\log N_0=O(t^{r+1})$, and $\varepsilon/(2\Rmax)\geq\exp(-O(t^{r+1}))$. We then add copies of actions, so that every player has exactly $2^{t^s}$ actions; this is possible for $t$ large enough, since $r+1<s$. The resulting game has $3\cdot2^{3t^s}$ payoffs, each with at most $N_0$ bits, so its encoding length $N$ satisfies $\log N=\Theta(t^s)$.

Now let $\mu'$ be an $\exp(-(\log N)^b)$-CCE of the padded game that is $T$-sparse for some $T\leq\exp((\log N)^a)$, and let $\mu$ be its image as in \cref{lem:padding}, which is also $T$-sparse. Since $as<r$, for $t$ large enough, $512\log(36T)\leq512\bigl(\log36+(\log N)^a\bigr)\leq\varepsilon_0^2t^r$, that is,~\eqref{eq:H3}. Since $bs>r+1$, for $t$ large enough, $\exp(-(\log N)^b)=\exp(-\Theta(t^{bs}))$ is at most $\varepsilon/(2\Rmax)$, so $\mu$ is an $\varepsilon$-CCE of the unnormalized game. By \cref{prop:three}, an every-type-$\varepsilon_0$ BNE of $G$ can then be computed from $\mu$ in time polynomial in $\exp(t^{r+1})$, $|G|$, and the encoding length of $\mu'$.

The construction takes time $\exp(O(t^s))$. So if $\mu'$ could be computed in time $\exp((\log N)^{O(1)})=\exp(t^{O(1)})$, then the source problem could be solved in time $\exp(t^{O(1)})=\exp((\log|G|)^{O(1)})$ for all source games with $t$ large enough; the remaining source games are finitely many. Since the source problem is PPAD-hard under polynomial-time reductions, every problem in PPAD could then be solved in quasipolynomial time.
\end{proof}

\section{Sparse NFCCE in general games (proof of \texorpdfstring{\cref{thm:cce}}{Theorem 6})}\label{app:general-cce}

We give the search over the weight $c$ for general games, described in \cref{sec:cce}, and its guarantee.

\begin{algorithm}[ht]
\caption{\textsc{SparseNFCCE}$(\varepsilon)$: one-directional search over the weight}\label{alg:nfcce}
\begin{algorithmic}[1]
\Require accuracy $\varepsilon\in(0,1)$
\For{$i=1,2,\ldots$}
 \State $c_i\gets2^{-i}$, $\nu_i\gets\textsc{WeightedCCE}(c_i,\varepsilon/4)$
 \State compute $a_i$ such that
 \begin{equation}\label{eq:cce-estimated-gap}
\CCEGap_1(\nu_i)\leq a_i \leq\CCEGap_1(\nu_i)+\varepsilon/4.
\end{equation}
 \If{$a_i\leq\varepsilon$}
  \If{$i=1$}
   \State \Return $\nu_1$
  \EndIf
  \State $\xi\gets(\varepsilon-a_i)/(a_{i-1}-a_i)$
  \State \Return $\nu=\xi\nu_{i-1}+(1-\xi)\nu_i$
 \EndIf
\EndFor
\end{algorithmic}
\end{algorithm}

In \cref{alg:nfcce}, we halve $c$ at every step, and stop at the first weight at which the (estimated) gap of player $1$ is at most $\varepsilon$. At the previous weight $2c$, the gap of player $1$ is larger than $\varepsilon$, and the following lemma, which generalizes \cref{lem:mix-bimatrix}, shows that a mixture of the two distributions is an $\varepsilon$-NFCCE.

\begin{lemma}[Mixing two weights]\label{lem:cce-mixing}
Let $\varepsilon>0$ and $0<c'\leq c\leq\min\{1,2c'\}$. Let $\nu,\nu'$ be distributions on $\X\times\Y$, and let $a\geq\CCEGap_1(\nu)$ and $a'\geq\CCEGap_1(\nu')$ satisfy
\[
 (1-c)[a]_++c\CCEGap_2(\nu)\leq \frac{\varepsilon}{2},\qquad (1-c')[a']_++c'\CCEGap_2(\nu')\leq \frac{\varepsilon}{2}.
\]
If $a>\varepsilon\geq a'$, then $\nu^*=\xi\nu+(1-\xi)\nu'$ with $\xi=(\varepsilon-a')/(a-a')$ is an $\varepsilon$-NFCCE.
\end{lemma}

\begin{proof}
Write $b=\CCEGap_2(\nu)$ and $b'=\CCEGap_2(\nu')$. Since $a>\varepsilon>0$, the first inequality gives $cb\leq\varepsilon/2-(1-c)a$, so
\begin{equation}\label{eq:mixing-first}
 c(\varepsilon-b)\geq c\varepsilon-\frac\varepsilon2+(1-c)a=\frac\varepsilon2+(1-c)(a-\varepsilon)\geq(1-c)(a-\varepsilon).
\end{equation}
For the second inequality, we use $\varepsilon/2\leq c'\varepsilon/c$, which holds because $c\leq2c'$, and $(1-c')[a']_+\geq\frac{c'(1-c)}c\,a'$; the latter holds because $1-c'\geq c'(1-c)/c$ (equivalently, $c'\leq c$) when $a'\geq0$, and trivially when $a'<0$. Hence
\[
 c'(b'-\varepsilon)\leq\frac\varepsilon2-c'\varepsilon-(1-c')[a']_+\leq\frac{c'\varepsilon}c-c'\varepsilon-\frac{c'(1-c)}c\,a'=\frac{c'(1-c)}c\,(\varepsilon-a'),
\]
that is,
\begin{equation}\label{eq:mixing-second}
 c(b'-\varepsilon)\leq(1-c)(\varepsilon-a').
\end{equation}
Now $\xi\in[0,1)$ and $\xi a+(1-\xi)a'=\varepsilon$. Moreover, by~\eqref{eq:mixing-first} with $\varepsilon-a'\geq0$, and by~\eqref{eq:mixing-second} with $a-\varepsilon>0$,
\begin{align*}
 c(a-a')\bigl[\xi b+(1-\xi)b'-\varepsilon\bigr]
 &=(\varepsilon-a')\,c(b-\varepsilon)+(a-\varepsilon)\,c(b'-\varepsilon)\\
 &\leq-(\varepsilon-a')(1-c)(a-\varepsilon)+(a-\varepsilon)(1-c)(\varepsilon-a')=0,
\end{align*}
so $\xi b+(1-\xi)b'\leq\varepsilon$. Since the gaps are convex in the distribution, the mixture has player-$1$ gap at most $\xi a+(1-\xi)a'=\varepsilon$ and player-$2$ gap at most $\xi b+(1-\xi)b'\leq\varepsilon$.
\end{proof}

With this lemma, we prove the guarantee of \cref{alg:nfcce}, which we restate.

\thmCce*

\begin{proof}
Every call $\textsc{WeightedCCE}(c_i,\varepsilon/4)$ uses $T=\lceil8/\varepsilon\rceil$ rounds and saddle points of accuracy $\varepsilon/8$, and by \cref{prop:weighted-CCE},
\begin{equation}\label{eq:cce-weight-i}
 (1-c_i)[\CCEGap_1(\nu_i)]_++c_i\CCEGap_2(\nu_i)\leq\frac{\varepsilon}4.
\end{equation}
Since $a_i\leq\CCEGap_1(\nu_i)+\varepsilon/4$ by~\eqref{eq:cce-estimated-gap},
\begin{equation}\label{eq:cce-estimated-weight}
 (1-c_i)[a_i]_++c_i\CCEGap_2(\nu_i)\leq\frac{\varepsilon}4+\frac\varepsilon4=\frac{\varepsilon}2.
\end{equation}
If the algorithm returns $\nu_1$, then $\CCEGap_1(\nu_1)\leq a_1$ and $a_1\leq\varepsilon$, and~\eqref{eq:cce-weight-i} with $c_1=1/2$ gives $\CCEGap_2(\nu_1)\leq\varepsilon/2$. If it returns at some $i\geq2$, then $a_{i-1}>\varepsilon\geq a_i$. By~\eqref{eq:cce-estimated-weight} and $c_{i-1}=2c_i$, \cref{lem:cce-mixing} applies to $\nu_{i-1}$ and $\nu_i$ with $c=c_{i-1}$ and $c'=c_i$. In both cases, the output is an $\varepsilon$-NFCCE supported on at most $2T$ pairs.

It remains to bound the number of calls. Since $\CCEGap_2\geq-1$, \eqref{eq:cce-estimated-weight} gives $(1-c_i)[a_i]_+\leq\varepsilon/2+c_i$, so $a_i\leq\varepsilon$ as soon as $c_i(1+\varepsilon)\leq\varepsilon/2$. Since $c_i=2^{-i}$, this holds for every $i\geq1+\log_2(1+1/\varepsilon)$, so the algorithm stops after at most $i_{\max}$ calls. Finally, by \cref{lem:cce-cost}, each saddle point and each estimate~\eqref{eq:cce-estimated-gap} can be computed in polynomial time under \cref{asm:oracle}.
\end{proof}

\section{Proof of \texorpdfstring{\cref{prop:ramsey}}{the bound on the number of rounds}}\label{sec:ramsey}

This appendix proves \cref{prop:ramsey}; the intuition is explained after its statement in \cref{sec:ce}. Throughout, $\delta\in(0,1)$ and the maps $(\Phi_k,\Psi_k)_{k\in[K]}$ are as in \cref{prop:ramsey}, and we set
\begin{equation}\label{eq:ce-parameters}
 d=\left\lceil\frac4\delta\right\rceil,\qquad
 q=(d+1)^{2d^2},\qquad K_\delta=\Ram_{2d}(q,4d-1),
\end{equation}
where $\Ram$ is the Ramsey number defined below. We show that $K<K_\delta$ (\cref{sec:ramsey-main}) and $K_\delta<\tau(\delta)$ (\cref{lem:ramsey-height}).

\subsection{Ramsey numbers}

For a finite set $E$, let $\binom Er$ denote the set of its $r$-element subsets. An \emph{$r$-uniform $q$-coloring} of $E$ is a map $\chi:\binom Er\to[q]$, and a set $\mathcal H\subseteq E$ is \emph{homogeneous} if $\chi$ is constant on $\binom{\mathcal H}r$. For integers $q\geq1$ and $s\geq r\geq1$, the Ramsey number $\Ram_r(q,s)$ is the least integer $K'\geq s$ such that every $r$-uniform $q$-coloring of $[K']$ has a homogeneous subset of size $s$:
\begin{equation}\label{eq:ramsey-definition}
 \Ram_r(q,s)=\min\left\{K'\geq s:
 \begin{array}{l}
 \text{every coloring }\chi:\binom{[K']}r\to[q]\text{ has a}\\
 \text{homogeneous subset }\mathcal H\subseteq[K']\text{ of size }s
 \end{array}\right\}.
\end{equation}
It is finite by the finite multicolor Ramsey theorem. Our tower bound follows from the classical upper bound on multicolor hypergraph Ramsey numbers, stated with the towers $\twr_i(x)$ of \cref{sec:notation}.

\begin{lemma}[{\citealp{ER52,EHR65}; see \citealp[Theorem~5]{AGLM14}}]\label{lem:ramsey-tower}
For all integers $s>r\geq2$ and $q\geq2$, $\Ram_r(q,s)<\twr_r\bigl(3(s-r)\,q\log_2q\bigr)$.
\end{lemma}

\begin{lemma}[Height of the tower]\label{lem:ramsey-height}
With the parameters~\eqref{eq:ce-parameters}, $K_\delta<\tau(\delta)=\twr(6d+1)$.
\end{lemma}

\begin{proof}
Apply \cref{lem:ramsey-tower} with $r=2d$ and $s=4d-1$ (note that $d\geq5$, since $\delta<1$), and let $x=3(2d-1)\,q\log_2q$. Since $\log_2q=2d^2\log_2(d+1)\leq2d^3$, we have $\log_2x\leq\log_2(6d)+2d^3+\log_2(2d^3)\leq2d^3+4d\leq2^{4d}$, so $x\leq2^{2^{4d}}\leq\twr(4d+2)$, using $4d\leq\twr(4d)$. Since $\twr_a(\twr_b(1))=\twr_{a+b-1}(1)$ and $\twr(k)=\twr_{k+1}(1)$, we get $K_\delta<\twr_{2d}(x)\leq\twr_{2d}(\twr(4d+2))=\twr(6d+1)=\tau(\delta)$.
\end{proof}

\subsection{Bounding the number of rounds}\label{sec:ramsey-main}

Suppose, for contradiction, that $K\geq K_\delta$. Restricting to the first $K_\delta$ indices, we may assume that $K=K_\delta$. Fix any $\y\ind{0}\in\Y$.

\paragraph{Compositions of deviations.} For an increasing tuple $\mathbf r=(r_1<\cdots<r_\ell)$ of indices in $[K]$, possibly empty, define
\[
 \x[\mathbf r]=\Phi_{r_\ell}\circ\cdots\circ\Phi_{r_1}(\x\ind{0}),\qquad
 \y[\mathbf r]=\Psi_{r_1}\circ\cdots\circ\Psi_{r_\ell}(\y\ind{0}),
\]
so that the maps of player $1$ are applied in chronological order, and those of player $2$ in reverse chronological order. Since $\D_{k+1}=\D_k\cup\Phi_k(\D_k)$, $\x[\mathbf r]$ is well defined and belongs to $\D_k$ whenever $r_\ell<k$; and $\y[\mathbf r]$ is always well defined, since every $\Psi_k$ is defined on all of $\Y$.

\paragraph{Coloring.} For a player $i\in\{1,2\}$, lengths $1\leq\ell,j\leq d$, and a set $I=\{r_1<\cdots<r_{\ell+j}\}\subseteq[K]$, define
\begin{equation}\label{eq:word}
 V^i_{\ell,j}(I)=U_i\bigl(\x[r_1,\ldots,r_\ell],\,\y[r_{\ell+1},\ldots,r_{\ell+j}]\bigr)\in[0,1],
\end{equation}
the payoff of player $i$ when player $1$ composes the deviations of the first $\ell$ rounds of $I$, and player $2$ those of the last $j$ rounds. Let $\operatorname{bin}(v)=\min\{d,\lfloor(d+1)v\rfloor\}$ for $v\in[0,1]$, and color every set $J=\{r_1<\cdots<r_{2d}\}\subseteq[K]$ by the bins of the values~\eqref{eq:word} on its initial segments:
\begin{equation}\label{eq:ramsey-color}
 \chi(J)=\Bigl(
 \operatorname{bin}\bigl(V^i_{\ell,j}(\{r_1,\ldots,r_{\ell+j}\})\bigr)
 \Bigr)_{i\in\{1,2\},\ 1\leq\ell,j\leq d} ~~\in \{0,\ldots,d\}^{2d^2}.
\end{equation}
There are $(d+1)^{2d^2}=q$ colors, so by~\eqref{eq:ramsey-definition}, there is a set $\mathcal H=\{u_1<\cdots<u_{4d-1}\}\subseteq[K]$ that is homogeneous for $\chi$. Let
\[
 \mathcal H_{\mathrm{core}}=\{u_1,\ldots,u_{2d+1}\}.
\]

\begin{lemma}[Payoffs on the core depend only on the lengths]\label{lem:ramsey-core}
For all $i\in\{1,2\}$, $1\leq\ell,j\leq d$, and $I,I'\in\binom{\mathcal H_{\mathrm{core}}}{\ell+j}$,
\begin{equation}\label{eq:short-word}
 \bigl|V^i_{\ell,j}(I)-V^i_{\ell,j}(I')\bigr|\leq\frac1{d+1}.
\end{equation}
\end{lemma}

\begin{proof}
Consider $J=I\cup\mathcal H'$ and $J'=I'\cup\mathcal H'$ with $\mathcal H'=\{u_{2d+2},\allowbreak\ldots,\allowbreak u_{4d+1-\ell-j}\}$; this set consists of $2d-\ell-j$ indices, all larger than those of $\mathcal H_{\mathrm{core}}$, so $J,J'\subseteq\mathcal H$ have size $2d$, and $I,I'$ are their initial segments of size $\ell+j$. Since $\chi(J)=\chi(J')$, we have $\operatorname{bin}(V^i_{\ell,j}(I))=\operatorname{bin}(V^i_{\ell,j}(I'))$, and two values in $[0,1]$ with the same bin differ by at most $1/(d+1)$.
\end{proof}

\paragraph{The tested index and the two paths.} Name the core indices
\[
 t_\ell=u_\ell\ (1\leq\ell\leq d),\qquad
 t=u_{d+1},\qquad s_j=u_{2d+2-j}\ (1\leq j\leq d),
\]
so that $t_1<\cdots<t_d<t<s_d<\cdots<s_1$, and define the two paths
\begin{equation}\label{eq:ce-paths}
 \x^{\{0\}}=\x\ind{0},\qquad
 \y^{\{0\}}=\y\ind{0},\qquad
 \x^{\{\ell\}}=\Phi_{t_\ell}(\x^{\{\ell-1\}}),\qquad
 \y^{\{j\}}=\Psi_{s_j}(\y^{\{j-1\}})\qquad(1\leq\ell,j\leq d),
\end{equation}
that is, $\x^{\{\ell\}}=\x[t_1,\ldots,t_\ell]$ and $\y^{\{j\}}=\y[s_j,\ldots,s_1]$.
All of $\x^{\{0\}},\ldots,\x^{\{d\}}$ belong to $\D_t$, since $t_d<t$. For $1\leq\ell,j\leq d$, the following are subsets of $\mathcal H_{\mathrm{core}}$ of size $\ell+j$:
\begin{align*}
 I_{\ell,j}&=\{t_1,\ldots,t_\ell,s_j,\ldots,s_1\},\\
 I^1_{\ell,j}&=\{t_1,\ldots,t_{\ell-1},t,s_j,\ldots,s_1\},\\
 I^2_{\ell,j}&=\{t_1,\ldots,t_\ell,t,s_{j-1},\ldots,s_1\}.
\end{align*}
By~\eqref{eq:word},
\begin{align*}
 V^1_{\ell,j}(I_{\ell,j})&=\UX(\x^{\{\ell\}},\y^{\{j\}}),&
 V^1_{\ell,j}(I^1_{\ell,j})&=\UX(\Phi_t(\x^{\{\ell-1\}}),\y^{\{j\}}),\\
 V^2_{\ell,j}(I_{\ell,j})&=\UY(\x^{\{\ell\}},\y^{\{j\}}),&
 V^2_{\ell,j}(I^2_{\ell,j})&=\UY(\x^{\{\ell\}},\Psi_t(\y^{\{j-1\}})).
\end{align*}
Consequently, applying \cref{lem:ramsey-core} to the pairs $(I_{\ell,j},I_{\ell,j}^1)$ and $(I_{\ell,j},I_{\ell,j}^2)$ gives
\begin{align}
 \bigl|\UX(\Phi_t(\x^{\{\ell-1\}}),\y^{\{j\}})-\UX(\x^{\{\ell\}},\y^{\{j\}})\bigr|&\leq\frac1{d+1},
 \label{eq:row-word}\\
 \bigl|\UY(\x^{\{\ell\}},\Psi_t(\y^{\{j-1\}}))-\UY(\x^{\{\ell\}},\y^{\{j\}})\bigr|&\leq\frac1{d+1}.
 \label{eq:column-word}
\end{align}
In words, applying the deviation $\Phi_t$ of the tested round to $\x^{\{\ell-1\}}$ has almost the same payoffs as applying $\Phi_{t_\ell}$, and similarly for player $2$.

\paragraph{Telescoping.} Using~\eqref{eq:row-word} and telescoping,
\begin{align*}
 &\frac1{d^2}\sum_{\ell,j=1}^d
       \bigl[\UX(\Phi_t(\x^{\{\ell\}}),\y^{\{j\}})-\UX(\x^{\{\ell\}},\y^{\{j\}})\bigr]\\
 &=\frac1{d^2}\sum_{\ell,j=1}^d
       \bigl[\UX(\Phi_t(\x^{\{\ell-1\}}),\y^{\{j\}})-\UX(\x^{\{\ell\}},\y^{\{j\}})\bigr]\\
 &\qquad+\frac1{d^2}\sum_{j=1}^d
       \bigl[\UX(\Phi_t(\x^{\{d\}}),\y^{\{j\}})-\UX(\Phi_t(\x^{\{0\}}),\y^{\{j\}})\bigr]
 \leq\frac1{d+1}+\frac1d.
\end{align*}
Similarly, using~\eqref{eq:column-word},
\begin{align*}
 &\frac1{d^2}\sum_{\ell,j=1}^d
       \bigl[\UY(\x^{\{\ell\}},\Psi_t(\y^{\{j\}}))-\UY(\x^{\{\ell\}},\y^{\{j\}})\bigr]\\
 &=\frac1{d^2}\sum_{\ell,j=1}^d
       \bigl[\UY(\x^{\{\ell\}},\Psi_t(\y^{\{j-1\}}))-\UY(\x^{\{\ell\}},\y^{\{j\}})\bigr]\\
 &\qquad+\frac1{d^2}\sum_{\ell=1}^d
       \bigl[\UY(\x^{\{\ell\}},\Psi_t(\y^{\{d\}}))-\UY(\x^{\{\ell\}},\Psi_t(\y^{\{0\}}))\bigr]
 \leq\frac1{d+1}+\frac1d.
\end{align*}
Adding the two bounds,
\begin{equation}\label{eq:ramsey-contradiction}
 \frac1{d^2}\sum_{\ell,j=1}^d\gain_{\Phi_t,\Psi_t}(\x^{\{\ell\}},\y^{\{j\}})
 \leq\frac2d+\frac2{d+1}<\frac4d\leq\delta.
\end{equation}
However, every pair in this average has $\x^{\{\ell\}}\in\D_t$ and $\y^{\{j\}}\in\Y$, so by~\eqref{eq:ramsey-system}, every term is at least $\delta$, a contradiction. Hence $K<K_\delta$, and with \cref{lem:ramsey-height}, this proves \cref{prop:ramsey}.\qed

\section{Sparse NFCE in general games (proof of \texorpdfstring{\cref{thm:ce-general}}{Theorem 8})}\label{app:general-ce}

This appendix generalizes \cref{alg:ce} to games that satisfy~\eqref{eq:setting}, with NFCE in place of CE. The linear program is replaced by two subroutines that only use the finiteness of the support: a restricted dual subroutine (\cref{alg:restricted-dual}), which returns the deviation of player $1$ on the support, and a restricted primal subroutine (\cref{alg:restricted-primal}), which returns a sparse distribution together with an upper bound on its gaps. We derive the dual first (\cref{sec:restricted-dual}), then introduce the primal (\cref{sec:restricted-primal}), and show that their values are close (\cref{lem:duality}). \Cref{alg:nfce} calls the dual subroutine only when the distribution of the primal subroutine fails the stopping test.

For the running time, we use the oracle model of \cref{asm:oracle} (\cref{sec:convex-games}), with $n=\max\{n_1,n_2\}$, radius bound $R$, and Lipschitz bound $L$.

\begin{algorithm}[ht]
\caption{\textsc{SparseNFCE}$(\varepsilon)$: support expansion for general games}\label{alg:nfce}
\begin{algorithmic}[1]
\Require accuracy $\varepsilon\in(0,1)$
\State $\D_1\gets\{\x\ind{0}\}$ for an arbitrary $\x\ind{0}\in\X$
\For{$k=1,2,\ldots$}
 \State $(\nu_k,\overline\gamma_k)\gets\textsc{RestrictedPrimal}(\D_k,\varepsilon/12)$
 \If{$\overline\gamma_k\leq\varepsilon$}
  \State \Return $\nu_k$
 \EndIf
 \State $\Phi_k\gets\textsc{RestrictedDual}(\D_k,\varepsilon/12)$
 \State $\D_{k+1}\gets\D_k\cup\Phi_k(\D_k)$
\EndFor
\end{algorithmic}
\end{algorithm}

The guarantee of \cref{alg:nfce} is the following; we prove it in \cref{sec:proof-general-ce}, after describing the two subroutines.

\begin{twoplayerthm}[Sparse NFCE in general games; formal version of \cref{thm:ce-general}]\label{thm:general-ce-formal}
Consider a game that satisfies~\eqref{eq:setting} and \cref{asm:oracle}. \Cref{alg:nfce} terminates after at most $\tau(\varepsilon/2)=\twr(6\lceil8/\varepsilon\rceil+1)$ rounds, and returns a $T'(\varepsilon)$-sparse $\varepsilon$-NFCE, where $T'(\varepsilon)=\twr(\lceil C/\varepsilon\rceil)$ for an absolute constant $C$ (the proof gives $C=60$). It runs in time $\poly(n,T'(\varepsilon),\log(1+RL))$.
\end{twoplayerthm}

\subsection{Restricted dual}\label{sec:restricted-dual}

Fix a support $\D=\{\x\ind{1},\ldots,\x\ind{T}\}\subseteq\X$ of $T$ distinct strategies.

We first derive the dual problem informally. For maps $\Phi:\D\to\X$ and $\Psi:\Y\to\Y$, let $\gain_{\Phi,\Psi}$ be defined by the formula~\eqref{eq:gain}. Mimicking the linear program~\eqref{eq:ce-dual}, we write the dual problem, where the infimum is over distributions $\nu$ on $\D\times\Y$:
\begin{align}
      \label{eq:general-dual}
 \sup_{\Phi,\Psi}\ \inf_{\nu}\ \E_{(\x,\y)\sim\nu}\bigl[\gain_{\Phi,\Psi}(\x,\y)\bigr].
\end{align}
We write $\mathbf z=(z\ind{1},\ldots,z\ind{T})\in\X^T$ for the tuple of deviations $z\ind{t}=\Phi(\x\ind{t})$, and for $z\in\X$, $\y\in\Y$, and $t\in[T]$, we let
\begin{equation}\label{eq:combined}
 h\ind{t}(z,\y)=\UX(z,\y)-\UX(\x\ind{t},\y)-\UY(\x\ind{t},\y),
\end{equation}
so that $\gain_{\Phi,\Psi}(\x\ind{t},\y)=h\ind{t}(z\ind{t},\y)+\UY(\x\ind{t},\Psi(\y))$.
Now, we swap the supremum over $\Psi$ and the infimum over $\nu$:
\begin{align*}
\sup_{\Phi,\Psi}\ \inf_{\nu}\ \E_{(\x,\y)\sim\nu}\bigl[\gain_{\Phi,\Psi}(\x,\y)\bigr]
 =&~\sup_{\mathbf z}\ \inf_{\nu}\ \sup_{\Psi}\E_{(\x\ind{t},\y)\sim\nu}\bigl[h\ind{t}(z\ind{t},\y)+\UY(\x\ind{t},\Psi(\y))\bigr] \\
 =&~\sup_{\mathbf z}\ \inf_{\nu}\ \E_{\y\sim \nu}\sup_{\y'\in\Y}\E_{\x\ind{t}\sim\nu(\cdot\mid\y)}\bigl[h\ind{t}(z\ind{t},\y)+\UY(\x\ind{t},\y')\bigr] \\
 =&~ \sup_{\mathbf z}\ \inf_{\y\in\Y, w\in\Delta([T])} \sup_{\y'\in\Y}\E_{t\sim w}\bigl[h\ind{t}(z\ind{t},\y)+\UY(\x\ind{t},\y')\bigr] \\
 =&~\sup_{\mathbf z}\inf_{w\in\Delta([T])}\Bigl(\inf_{\y\in\Y}\E_{t\sim w}\bigl[h\ind{t}(z\ind{t},\y)\bigr]\\
 &\qquad\qquad\qquad+ \sup_{\y'\in\Y}\E_{t\sim w}\bigl[\UY(\x\ind{t},\y')\bigr]\Bigr).
\end{align*}
Therefore, the dual problem becomes
\begin{equation}\label{eq:dual-swapped}
 \max_{\mathbf z\in\X^T}\ \min_{w\in\Delta([T]),\,\y\in\Y}F_w(\mathbf z,\y),
 \qquad
 F_w(\mathbf z,\y)=\sum_{t=1}^Tw(t)\,h\ind{t}(z\ind{t},\y)+\beta(w),
\end{equation}
where, for $w\in\mathbb R_{\geq0}^T$, we define the best-response value
\begin{equation}\label{eq:beta}
 \beta(w)=\max_{\y'\in\Y}\sum_{t=1}^Tw(t)\,\UY(\x\ind{t},\y').
\end{equation}

Motivated by this informal argument, we approximate~\eqref{eq:dual-swapped} by restricting the beliefs to a finite grid. For a slack $\delta\in(0,1)$, let
\begin{equation}\label{eq:belief-grid}
 d=\left\lceil\frac{6T}{\delta}\right\rceil,\qquad
 \mathcal G=\{g\in\Delta([T]):dg\in\mathbb Z_{\geq0}^T\},\qquad
 J:=|\mathcal G|=\binom{d+T-1}{T-1},
\end{equation}
and label $\mathcal G=\{g\ind{1},\ldots,g\ind{J}\}$. Every $w\in\Delta([T])$ has a grid point $g\in\mathcal G$ with $\norm{w-g}\leq2(T-1)/d\leq\delta/3$. The value of the restricted dual is
\begin{equation}\label{eq:dual-value}
 \gamma_d=\max_{\mathbf z\in\X^T}\ \min_{g\in\mathcal G}\ \min_{\y\in\Y}F_g(\mathbf z,\y),
\end{equation}
and \cref{alg:restricted-dual} approximately solves it.

\begin{algorithm}[ht]
\caption{\textsc{RestrictedDual}$(\D,\delta)$}\label{alg:restricted-dual}
\begin{algorithmic}[1]
\Require support $\D=\{\x\ind{1},\ldots,\x\ind{T}\}\subseteq\X$, slack $\delta\in(0,1)$
\State let $\mathcal G$ be the belief grid~\eqref{eq:belief-grid}
\State compute a tuple $\mathbf z=(z\ind{1},\ldots,z\ind{T})\in\X^T$ such that
\begin{equation}\label{eq:dual-step}
 \min_{g\in\mathcal G}\min_{\y\in\Y}F_g(\mathbf z,\y)\geq\gamma_d-\delta
\end{equation}
\State \Return the table $\Phi:\D\to\X$ with $\Phi(\x\ind{t})=z\ind{t}$ for $t\in[T]$
\end{algorithmic}
\end{algorithm}

\begin{lemma}[Restricted dual]\label{lem:restricted-dual}
The table $\Phi$ returned by \cref{alg:restricted-dual} satisfies the following: there is a map $\Psi:\Y\to\Y$ such that
\begin{equation}\label{eq:oracle-dual}
 \gain_{\Phi,\Psi}(\x,\y)\geq\gamma_d-2\delta\qquad\text{for all }\x\in\D\text{ and }\y\in\Y.
\end{equation}
\end{lemma}

We only need the existence of $\Psi$, which we obtain by making the minimax swap arguments above rigorous.

\begin{proof}
Since $|h\ind{t}(z,\y)|\leq2$ and $|\beta(w)-\beta(w')|\leq\norm{w-w'}$, we have $|F_w(\mathbf z,\y)-F_{w'}(\mathbf z,\y)|\leq3\norm{w-w'}$. By~\eqref{eq:dual-step}, $F_g(\mathbf z,\y)\geq\gamma_d-\delta$ for all $g\in\mathcal G$ and $\y\in\Y$, and every $w\in\Delta([T])$ is within $\delta/3$ of some $g\in\mathcal G$, so
\[
 F_w(\mathbf z,\y)\geq\gamma_d-2\delta\qquad\text{for all }w\in\Delta([T])\text{ and }\y\in\Y.
\]
Now fix $\y\in\Y$. The function $(w,\y')\mapsto\E_{t\sim w}\bigl[h\ind{t}(z\ind{t},\y)+\UY(\x\ind{t},\y')\bigr]$ is affine in $w$ and concave in $\y'$, and its maximum over $\y'$ is $F_w(\mathbf z,\y)$. So the minimax theorem on $\Delta([T])\times\Y$ makes the swap of $\sup_{\y'}$ and $\inf_w$ rigorous:
\begin{equation}\label{eq:column-witness-minimax}
 \max_{\y'\in\Y}\min_{t\in[T]}\Bigl[h\ind{t}(z\ind{t},\y)+\UY(\x\ind{t},\y')\Bigr]
 =\min_{w\in\Delta([T])}F_w(\mathbf z,\y)
 \geq\gamma_d-2\delta,
\end{equation}
where the maximum on the left is attained. Let $\Psi(\y)$ be a maximizer. Since $\gain_{\Phi,\Psi}(\x\ind{t},\y)=h\ind{t}(z\ind{t},\y)+\UY(\x\ind{t},\Psi(\y))$, this proves~\eqref{eq:oracle-dual}. 
\end{proof}

\subsection{Restricted primal}\label{sec:restricted-primal}

Next, we describe how we approximate the primal problem. Again, we fix a support $\D=\{\x\ind{1},\ldots,\x\ind{T}\}\subseteq\X$ of $T$ distinct strategies.

\paragraph{Restricted primal with CE gap surrogates.} For the integer $J\geq1$ defined in~\eqref{eq:belief-grid}, weights $\Lambda\in\Delta([T]\times[J])$, and a tuple $\mathbf y=(\y\ind{1},\ldots,\y\ind{J})\in\Y^{J}$, consider the distribution
\begin{equation}\label{eq:convex-primal-law}
 \nu_{\Lambda,\mathbf y}=\sum_{t=1}^T\sum_{j=1}^J\Lambda_{tj}\,\delta_{(\x\ind{t},\y\ind{j})}.
\end{equation}
It is supported on at most $TJ$ pairs in $\D\times\Y$. To bound its gaps, recall the best-response value $\beta$ of player $2$ from~\eqref{eq:beta}, for unnormalized beliefs $w\in\mathbb R_{\geq0}^T$ about the index of the recommendation of player $1$. Then it is straightforward to verify that
\[
 \CEGap_1(\nu_{\Lambda,\mathbf y})\leq \sum_{t=1}^T\max_{z\ind{t}\in\X}\sum_{j=1}^J\Lambda_{tj}\bigl[\UX(z\ind{t},\y\ind{j})-\UX(\x\ind{t},\y\ind{j})\bigr],
\]
and
\[
 \CEGap_2(\nu_{\Lambda,\mathbf y})\leq\sum_{j=1}^J\Bigl[\beta(\Lambda_{\cdot j})-\sum_{t=1}^T\Lambda_{tj}\UY(\x\ind{t},\y\ind{j})\Bigr].
\]
With $h\ind{t}$ from~\eqref{eq:combined}, for a tuple $\mathbf z=(z\ind{1},\ldots,z\ind{T})\in\X^T$ of deviations, let
\begin{equation}\label{eq:saddle-function}
 S_\Lambda(\mathbf z,\mathbf y)=\sum_{j=1}^J\sum_{t=1}^T\Lambda_{tj}\,h\ind{t}(z\ind{t},\y\ind{j}),\qquad
 \beta_\Lambda=\sum_{j=1}^J\beta(\Lambda_{\cdot j}),
\end{equation}
where $\Lambda_{\cdot j}=(\Lambda_{1j},\ldots,\Lambda_{Tj})$. Then we have shown that
\begin{equation}\label{eq:primal-bound}
 \CEGap_1(\nu_{\Lambda,\mathbf y})+\CEGap_2(\nu_{\Lambda,\mathbf y})\leq \beta_\Lambda+\max_{\mathbf z\in\X^T}S_\Lambda(\mathbf z,\mathbf y).
\end{equation}
The value of the restricted primal is
\begin{equation}\label{eq:restricted-value}
 \gamma_{p,J}:=\min_{\Lambda\in\Delta([T]\times[J])} \min_{\mathbf y\in\Y^J} \bigl(\beta_\Lambda+\max_{\mathbf z\in\X^T}S_\Lambda(\mathbf z,\mathbf y)\bigr).
\end{equation}
\Cref{alg:restricted-primal} enumerates the weight grid
\begin{equation}\label{eq:weight-grid}
 \mathcal W=\bigl\{\Lambda\in\Delta([T]\times[J]):\lceil2TJ/\delta\rceil\,\Lambda\in\mathbb Z_{\geq0}^{T\times J}\bigr\}.
\end{equation}
Every $\Lambda'\in\Delta([T]\times[J])$ has some $\Lambda\in\mathcal W$ with $\norm{\Lambda-\Lambda'}\leq2(TJ-1)/\lceil2TJ/\delta\rceil\leq\delta$. For each $\Lambda\in\mathcal W$, the algorithm approximately computes $S_\Lambda^*=\min_{\mathbf y}\max_{\mathbf z}S_\Lambda(\mathbf z,\mathbf y)$, a convex minimization problem over $\mathbf y$, with a certified value, and it returns the distribution with the smallest certified value.

\begin{algorithm}[ht]
\caption{\textsc{RestrictedPrimal}$(\D,\delta)$}\label{alg:restricted-primal}
\begin{algorithmic}[1]
\Require support $\D=\{\x\ind{1},\ldots,\x\ind{T}\}\subseteq\X$, slack $\delta\in(0,1)$
\State let $\mathcal W$ be the weight grid~\eqref{eq:weight-grid}
\For{$\Lambda\in\mathcal W$}
 \State compute $\mathbf y_\Lambda\in\Y^J$ and a value $\overline\gamma_\Lambda$ such that
 \begin{equation}\label{eq:primal-step}
  \beta_\Lambda+\max_{\mathbf z\in\X^T}S_\Lambda(\mathbf z,\mathbf y_\Lambda)\leq\overline\gamma_\Lambda\leq \beta_\Lambda+S_\Lambda^*+\delta
 \end{equation}
\EndFor
\State $\Lambda^*\gets\arg\min_{\Lambda\in\mathcal W}\overline\gamma_\Lambda$
\State \Return $\nu=\nu_{\Lambda^*,\mathbf y_{\Lambda^*}}$ and $\overline\gamma=\overline\gamma_{\Lambda^*}$
\end{algorithmic}
\end{algorithm}

\begin{lemma}[Restricted primal]\label{lem:restricted-primal}
\Cref{alg:restricted-primal} returns a distribution $\nu$ supported on at most $TJ$ pairs in $\D\times\Y$, and a value $\overline\gamma$ with
\[
 \CEGap_1(\nu)+\CEGap_2(\nu)\leq\overline\gamma\leq\gamma_{p,J}+4\delta.
\]
\end{lemma}

\begin{proof}
The returned distribution has at most $TJ$ pairs by~\eqref{eq:convex-primal-law}, and its total gap is at most $\beta_{\Lambda^*}+\max_{\mathbf z}S_{\Lambda^*}(\mathbf z,\mathbf y_{\Lambda^*})\leq\overline\gamma_{\Lambda^*}=\overline\gamma$ by~\eqref{eq:primal-bound} and~\eqref{eq:primal-step}.

For the upper bound, note that $|h\ind{t}(z,\y)|\leq2$ and $|\beta(w)-\beta(w')|\leq\norm{w-w'}$, so for all $\Lambda,\Lambda'\in\Delta([T]\times[J])$,
\[
 \bigl|\beta_\Lambda+S_\Lambda(\mathbf z,\mathbf y)-\beta_{\Lambda'}-S_{\Lambda'}(\mathbf z,\mathbf y)\bigr|\leq3\norm{\Lambda-\Lambda'}
 \qquad\text{for all }\mathbf z\in\X^T\text{ and }\mathbf y\in\Y^J,
\]
and hence $|\beta_\Lambda+S_\Lambda^*-\beta_{\Lambda'}-S_{\Lambda'}^*|\leq3\norm{\Lambda-\Lambda'}$. Fix $\Lambda^\circ\in\Delta([T]\times[J])$, and let $\Lambda\in\mathcal W$ satisfy $\norm{\Lambda-\Lambda^\circ}\leq\delta$. Then
\[
 \overline\gamma\leq\overline\gamma_\Lambda\leq \beta_\Lambda+S_\Lambda^*+\delta\leq \beta_{\Lambda^\circ}+S_{\Lambda^\circ}^*+4\delta,
\]
and minimizing over $\Lambda^\circ$ gives $\overline\gamma\leq\gamma_{p,J}+4\delta$ by~\eqref{eq:restricted-value}.
\end{proof}

\paragraph{Connecting the primal and dual values.} Finally, we show that when \cref{alg:restricted-primal} fails to produce a good NFCE, \cref{alg:restricted-dual} produces a map $\Phi:\D\to\X$ that satisfies the inequalities~\eqref{eq:ramsey-system} of \cref{prop:ramsey}.
\begin{lemma}[Duality]\label{lem:duality}
If $J\geq|\mathcal G|$, then $\gamma_d\geq\gamma_{p,J}$.
\end{lemma}

\begin{proof}
The function $(\varpi,\mathbf z)\mapsto\sum_{g\in\mathcal G}\varpi(g)\min_{\y}F_g(\mathbf z,\y)$ on $\Delta(\mathcal G)\times\X^T$ is affine in $\varpi$ and concave in $\mathbf z$, so by the minimax theorem,
\[
 \gamma_d
 =\min_{\varpi\in\Delta(\mathcal G)}\max_{\mathbf z\in\X^T}\sum_{g\in\mathcal G}\varpi(g)\min_{\y\in\Y}F_g(\mathbf z,\y).
\]
Fix $\varpi\in\Delta(\mathcal G)$, and put the grid beliefs on distinct strategies of player $2$: let $\Lambda^\varpi_{tj}=\varpi(g\ind{j})\,g\ind{j}(t)$ for $j\leq|\mathcal G|$, and $\Lambda^\varpi_{tj}=0$ for $j>|\mathcal G|$. Since $J\geq|\mathcal G|$, this defines $\Lambda^\varpi\in\Delta([T]\times[J])$, with $\Lambda^\varpi_{\cdot j}=\varpi(g\ind{j})\,g\ind{j}$. Since $\beta$ is positively homogeneous,
\[
 \beta_{\Lambda^\varpi}+S_{\Lambda^\varpi}(\mathbf z,\mathbf y)
 =\sum_{j=1}^{|\mathcal G|}\varpi(g\ind{j})\Bigl[\beta(g\ind{j})+\sum_{t=1}^Tg\ind{j}(t)\,h\ind{t}(z\ind{t},\y\ind{j})\Bigr]
 =\sum_{j=1}^{|\mathcal G|}\varpi(g\ind{j})\,F_{g\ind{j}}(\mathbf z,\y\ind{j}),
\]
and minimizing separately over each $\y\ind{j}$ gives $\sum_{g}\varpi(g)\min_{\y}F_g(\mathbf z,\y)=\beta_{\Lambda^\varpi}+\min_{\mathbf y}S_{\Lambda^\varpi}(\mathbf z,\mathbf y)$. The function $S_{\Lambda^\varpi}$ is continuous, concave in $\mathbf z$, and convex in $\mathbf y$ by~\eqref{eq:setting}, so by Sion's minimax theorem~\citep{Sion58},
\[
 \max_{\mathbf z\in\X^T}\sum_{g\in\mathcal G}\varpi(g)\min_{\y\in\Y}F_g(\mathbf z,\y)
 =\max_{\mathbf z\in\X^T}\min_{\mathbf y\in\Y^J}\bigl[\beta_{\Lambda^\varpi}+S_{\Lambda^\varpi}(\mathbf z,\mathbf y)\bigr]
 =\min_{\mathbf y\in\Y^J}\bigl[\beta_{\Lambda^\varpi}+\max_{\mathbf z\in\X^T}S_{\Lambda^\varpi}(\mathbf z,\mathbf y)\bigr]
 \geq\gamma_{p,J}
\]
by~\eqref{eq:restricted-value}. Hence $\gamma_d\geq\gamma_{p,J}$.
\end{proof}

\subsection{Computational cost}\label{sec:convex-oracle}

We bound the running times of \cref{alg:restricted-dual,alg:restricted-primal}, and of the steps of \cref{alg:weighted-cce,alg:nfcce}, under \cref{asm:oracle}. We count each query to the utilities as one step and use exact arithmetic; if queries are answered to finite precision, their errors only add to the slack $\eta$ below. Every optimization problem in~\eqref{eq:dual-step} and~\eqref{eq:primal-step} has two levels: an outer convex minimization over a product $\mathcal C^m$, and inner problems over a single copy of $\mathcal C$, whose approximate solutions give approximate subgradients of the outer objective.

\paragraph{Convex minimization with inexact subgradients.} Let $\mathcal C\in\{\X,\Y\}$ and $\ell\geq1$. Then $\mathcal C^\ell$ lies in a space of dimension $D\leq n\ell$ and in the ball of radius $R\sqrt\ell$, and the projection onto $\mathcal C^\ell$ is computed blockwise. For a convex function $f:\mathcal C^\ell\to\mathbb R$ and $\eta>0$, an \emph{$\eta$-oracle with bound $L_f$} returns, for every $p\in\mathcal C^\ell$, a value $v(p)$ with $|v(p)-f(p)|\leq\eta$, and a vector $s(p)$ with $\nrm{s(p)}\leq L_f$ such that
\begin{equation}\label{eq:inexact-subgradient}
 f(q)\geq f(p)+\langle s(p),q-p\rangle-\eta\qquad\text{for all }q\in\mathcal C^\ell.
\end{equation}

\begin{lemma}[Ellipsoid method with projections]\label{lem:ellipsoid}
Let $f:\mathcal C^\ell\to\mathbb R$ be convex and $L_f$-Lipschitz, with an $\eta$-oracle with bound $L_f$. There is an algorithm that makes $\lceil4D^2\ln(1+2R\sqrt\ell L_f/\eta)\rceil$ iterations, each with one projection onto $\mathcal C^\ell$, at most one oracle call, and $O(D^2)$ arithmetic operations, and returns $\hat p\in\mathcal C^\ell$ and a value $\hat v$ with
\[
 \min_{\mathcal C^\ell}f\leq f(\hat p)\leq\hat v\leq\min_{\mathcal C^\ell}f+6\eta.
\]
\end{lemma}

\begin{proof}
We apply the ellipsoid method with inexact subgradients of \cite[Theorem~3]{AGGKPS23}, which requires a feasible set with nonempty interior, to a neighborhood of $\mathcal C^\ell$. Let $\Pi$ be the projection onto $\mathcal C^\ell$, let $r=\eta/(2L_f)$, let $\mathcal C_r=\{x\in\mathbb R^D:\nrm{x-\Pi(x)}\leq r\}$, and let $\tilde f(x)=\min_{q\in\mathcal C^\ell}\bigl[f(q)+L_f\nrm{x-q}\bigr]$, which is convex, $L_f$-Lipschitz, and equal to $f$ on $\mathcal C^\ell$. The set $\mathcal C_r$ lies in the ball of radius $R\sqrt\ell+r$ and contains a ball of radius $r$, a point $x\notin\mathcal C_r$ is separated from $\mathcal C_r$ by the hyperplane through $x$ orthogonal to $x-\Pi(x)$, and the oscillation of $\tilde f$ on $\mathcal C_r$ is at most $2R\sqrt\ell L_f+\eta$. For $x\in\mathcal C_r$ and $p=\Pi(x)$, the vector $s(p)$ is a $2\eta$-subgradient of $\tilde f$ at $x$: if $\tilde f(x')=f(q)+L_f\nrm{x'-q}$, then by~\eqref{eq:inexact-subgradient},
\begin{align*}
 \tilde f(x')&\geq f(p)+\langle s(p),q-p\rangle-\eta+L_f\nrm{x'-q}\\
 &\geq f(p)+\langle s(p),x'-x\rangle-L_f\nrm{x-p}-\eta
 \geq\tilde f(x)+\langle s(p),x'-x\rangle-2\eta.
\end{align*}
So by \cite[Theorem~3]{AGGKPS23} and the choice of the number of iterations, some center $c\in\mathcal C_r$ of the ellipsoid method satisfies $\tilde f(c)\leq\min_{\mathcal C^\ell}f+3\eta$. The computable values $\tilde v(c)=v(\Pi(c))+L_f\nrm{c-\Pi(c)}$ satisfy $\tilde v(c)-2\eta\leq\tilde f(c)\leq\tilde v(c)+\eta$. We return $\hat p=\Pi(\hat c)$ for the center $\hat c\in\mathcal C_r$ with the smallest $\tilde v(\hat c)$, and $\hat v=v(\hat p)+\eta$. Then
\[
 f(\hat p)\leq\hat v\leq\tilde v(\hat c)+\eta\leq\tilde v(c)+\eta\leq\tilde f(c)+3\eta\leq\min_{\mathcal C^\ell}f+6\eta.\qedhere
\]
\end{proof}

With separation oracles instead of projections, \cite[Theorem~3]{AGGKPS23} applies directly if each strategy set contains a ball of known radius $r_0$ in its known affine hull, and the number of iterations then also depends on $\log(R/r_0)$.

\paragraph{Inner problems.} We use \cref{lem:ellipsoid} with $\eta=\delta/72$. Under \cref{asm:oracle}, the bounds on the supergradients imply that the utilities are $L$-Lipschitz in the corresponding variables. The inner problems are over a single copy of $\mathcal C$ ($\ell=1$), with exact oracles:
\begin{enumerate}[label=(\alph*)]
\item\label{item:block-beta} for $w\in\Delta([T])$, the maximization $\beta(w)=\max_{\y'}\sum_tw(t)\UY(\x\ind{t},\y')$, which is $L$-Lipschitz, with supergradients $\sum_tw(t)\nabla_{\y}\UY(\x\ind{t},\y')$ of norm at most $L$;
\item\label{item:block-y} for $\mathbf z\in\X^T$ and $w\in\Delta([T])$, the minimization of the convex, $3L$-Lipschitz function $\y\mapsto\sum_tw(t)\,h\ind{t}(z\ind{t},\y)$, with subgradients of norm at most $3L$;
\item\label{item:block-z} for $t\in[T]$, $\y\ind{1},\ldots,\y\ind{J}\in\Y$, and $w\in\Delta([J])$, the maximization of the concave, $L$-Lipschitz function $z\mapsto\sum_jw(j)\,h\ind{t}(z,\y\ind{j})$, with supergradients $\sum_jw(j)\nabla_{\x}\UX(z,\y\ind{j})$ of norm at most $L$.
\end{enumerate}
By \cref{lem:ellipsoid}, each of them is solved within $6\eta$, with a point whose value is at least as good as the estimate, in $O(n^2\log(1+RL/\delta))$ iterations with at most $\max\{T,J\}$ queries each. By positive homogeneity, the same holds for unnormalized vectors $w$ of total mass $c\in[0,1]$, within $6c\eta$.

\begin{lemma}[Cost of the restricted dual]\label{lem:dual-cost}
Under \cref{asm:oracle}, the step~\eqref{eq:dual-step} can be carried out, and \cref{alg:restricted-dual} runs in time $\poly(n,|\mathcal G|,\log(1+RL/\delta))$.
\end{lemma}

\begin{proof}
Let $\mathrm{Dual}(\mathbf z)=\min_{g\in\mathcal G}\min_{\y}F_g(\mathbf z,\y)$ be the concave objective of~\eqref{eq:dual-value}. We first compute, once, estimates $\hat\beta(g)\in[\beta(g)-6\eta,\beta(g)]$ for all $g\in\mathcal G$ by~\ref{item:block-beta}. At a queried $\mathbf z$, for every $g\in\mathcal G$, the problem~\ref{item:block-y} gives $\y\ind{g}\in\Y$ and $\hat\ell_g\in[\ell_g,\ell_g+6\eta]$ with $\sum_tg(t)h\ind{t}(z\ind{t},\y\ind{g})\leq\hat\ell_g$, where $\ell_g=\min_{\y}\sum_tg(t)h\ind{t}(z\ind{t},\y)$. We return the value $v(\mathbf z)=\min_g(\hat\beta(g)+\hat\ell_g)$, so that $|v(\mathbf z)-\mathrm{Dual}(\mathbf z)|\leq6\eta$, and the vector $s(\mathbf z)=(\hat g(t)\,\nabla_{\x}\UX(z\ind{t},\y\ind{\hat g}))_{t\in[T]}$ for the minimizing $\hat g$, whose norm is at most $L$. Since $F_{\hat g}(\cdot,\y\ind{\hat g})$ is concave, for every $\mathbf z'\in\X^T$,
\[
 \mathrm{Dual}(\mathbf z')\leq F_{\hat g}(\mathbf z',\y\ind{\hat g})\leq F_{\hat g}(\mathbf z,\y\ind{\hat g})+\langle s(\mathbf z),\mathbf z'-\mathbf z\rangle
 \leq\mathrm{Dual}(\mathbf z)+12\eta+\langle s(\mathbf z),\mathbf z'-\mathbf z\rangle.
\]
So this is a $12\eta$-oracle with bound $L$ for the $L$-Lipschitz function $-\mathrm{Dual}$ on $\X^T$, and \cref{lem:ellipsoid} returns $\mathbf z$ with $\mathrm{Dual}(\mathbf z)\geq\gamma_d-72\eta=\gamma_d-\delta$. It makes $O((nT)^2\log(1+RL\sqrt T/\delta))$ outer iterations, each solving $|\mathcal G|$ problems~\ref{item:block-y}. Since $T\leq|\mathcal G|$, the total time is $\poly(n,|\mathcal G|,\log(1+RL/\delta))$.
\end{proof}

\begin{lemma}[Cost of the restricted primal]\label{lem:primal-cost}
Under \cref{asm:oracle}, let $\mathcal W$ be the weight grid~\eqref{eq:weight-grid}. Then the step~\eqref{eq:primal-step} can be carried out, and \cref{alg:restricted-primal} runs in time $\poly(n,|\mathcal W|,\log(1+RL/\delta))$.
\end{lemma}

\begin{proof}
Fix $\Lambda\in\mathcal W$, and let $P_\Lambda(\mathbf y)=\beta_\Lambda+\max_{\mathbf z}S_\Lambda(\mathbf z,\mathbf y)$, which is convex and $3L$-Lipschitz, with $\min_{\mathbf y}P_\Lambda(\mathbf y)=\beta_\Lambda+S_\Lambda^*$. The problems~\ref{item:block-beta} for the vectors $\Lambda_{\cdot j}$ give $\hat\beta_\Lambda\in[\beta_\Lambda-6\eta,\beta_\Lambda]$. At a queried $\mathbf y\in\Y^J$, the maximization over $\mathbf z$ separates over $t$, and the problems~\ref{item:block-z} for the vectors $(\Lambda_{tj})_{j}$ give a tuple $\hat{\mathbf z}$ and an estimate $\hat S\in[\bar S-6\eta,\bar S]$ of $\bar S=\max_{\mathbf z}S_\Lambda(\mathbf z,\mathbf y)$ with $S_\Lambda(\hat{\mathbf z},\mathbf y)\geq\hat S$. We return the value $v(\mathbf y)=\hat\beta_\Lambda+\hat S$, so that $|v(\mathbf y)-P_\Lambda(\mathbf y)|\leq12\eta$, and the vector $s(\mathbf y)=(\sum_t\Lambda_{tj}\nabla_{\y}h\ind{t}(\hat z\ind{t},\y\ind{j}))_{j\in[J]}$, whose norm is at most $3L$. Since $S_\Lambda(\hat{\mathbf z},\cdot)$ is convex, for every $\mathbf y'\in\Y^J$,
\[
 P_\Lambda(\mathbf y')\geq \beta_\Lambda+S_\Lambda(\hat{\mathbf z},\mathbf y')\geq \beta_\Lambda+S_\Lambda(\hat{\mathbf z},\mathbf y)+\langle s(\mathbf y),\mathbf y'-\mathbf y\rangle
 \geq P_\Lambda(\mathbf y)-6\eta+\langle s(\mathbf y),\mathbf y'-\mathbf y\rangle.
\]
So this is a $12\eta$-oracle with bound $3L$ for $P_\Lambda$ on $\Y^J$, and \cref{lem:ellipsoid} returns $\mathbf y_\Lambda$ and $\overline\gamma_\Lambda=\hat v$ with $P_\Lambda(\mathbf y_\Lambda)\leq\overline\gamma_\Lambda\leq \beta_\Lambda+S_\Lambda^*+72\eta$, which is~\eqref{eq:primal-step}. It makes $O((nJ)^2\log(1+RL\sqrt J/\delta))$ outer iterations, each solving $T$ problems~\ref{item:block-z}. Repeating this for all $\Lambda\in\mathcal W$, and since $T,J\leq|\mathcal W|$, the total time is $\poly(n,|\mathcal W|,\log(1+RL/\delta))$.
\end{proof}

The same two-level scheme implements the steps of the NFCCE algorithms of \cref{sec:cce,app:general-cce}, as claimed in \cref{thm:cce}.

\begin{lemma}[Cost of the NFCCE steps]\label{lem:cce-cost}
Under \cref{asm:oracle}, let $\eta\in(0,1)$. For every $c\in[0,1]$ and every $\x\ind{t}\in\X$, a pair $(\x^*,\y^*)$ with $\max_{\x\in\X}S_c\ind{t}(\x,\y^*)-\min_{\y\in\Y}S_c\ind{t}(\x^*,\y)\leq\eta$, as in~\eqref{eq:cce-saddle-gap}, can be computed in time $\poly(n,\log(1+RL/\eta))$. For every distribution $\nu$ supported on $T$ pairs, a number $a$ with $\CCEGap_1(\nu)\leq a\leq\CCEGap_1(\nu)+\eta$, as in~\eqref{eq:cce-estimated-gap}, can be computed in time $\poly(n,T,\log(1+RL/\eta))$.
\end{lemma}

\begin{proof}
We use \cref{lem:ellipsoid} with slack $\eta'=\eta/72$. Write $S=S_c\ind{t}$, and let $\phi(\y)=\max_{z\in\X}S(z,\y)$ and $\psi(z)=\min_{\y\in\Y}S(z,\y)$. By~\eqref{eq:setting}, $S(z,\cdot)$ is convex for every $z$, with subgradients $(1-c)\bigl[\nabla_{\y}\UX(z,\y)-\nabla_{\y}\UX(\x\ind{t},\y)\bigr]-c\nabla_{\y}\UY(\x\ind{t},\y)$ of norm at most $2L$, and $S(\cdot,\y)$ is concave for every $\y$, with supergradients $(1-c)\nabla_{\x}\UX(z,\y)$ of norm at most $L$. So $\phi$ is convex and $2L$-Lipschitz, $\psi$ is concave and $L$-Lipschitz, and $\max_{\X}\psi=\min_{\Y}\phi$ by Sion's minimax theorem~\citep{Sion58}.

At a queried $\y$, \cref{lem:ellipsoid} applied to the concave function $S(\cdot,\y)$, with exact oracles, gives $\hat z$ and $\hat v$ with $\phi(\y)-6\eta'\leq\hat v\leq S(\hat z,\y)\leq\phi(\y)$. Let $s$ be the subgradient of $S(\hat z,\cdot)$ at $\y$ given above. Then, for every $\y'\in\Y$,
\[
 \phi(\y')\geq S(\hat z,\y')\geq S(\hat z,\y)+\langle s,\y'-\y\rangle\geq\phi(\y)-6\eta'+\langle s,\y'-\y\rangle,
\]
so the value $\hat v$ and the vector $s$ form a $6\eta'$-oracle with bound $2L$ for $\phi$, and \cref{lem:ellipsoid} returns $\y^*$ with $\phi(\y^*)\leq\min_{\Y}\phi+36\eta'$. Symmetrically, at a queried $z$, \cref{lem:ellipsoid} applied to the convex function $S(z,\cdot)$ gives $\hat\y$ with $\psi(z)\leq S(z,\hat\y)\leq\psi(z)+6\eta'$, and the supergradient $s'=(1-c)\nabla_{\x}\UX(z,\hat\y)$ of $S(\cdot,\hat\y)$ at $z$ satisfies $\psi(z')\leq S(z',\hat\y)\leq S(z,\hat\y)+\langle s',z'-z\rangle\leq\psi(z)+6\eta'+\langle s',z'-z\rangle$ for every $z'\in\X$. So \cref{lem:ellipsoid}, applied to $-\psi$, returns $\x^*$ with $\psi(\x^*)\geq\max_{\X}\psi-36\eta'$. Hence
\[
 \max_{\x\in\X}S(\x,\y^*)-\min_{\y\in\Y}S(\x^*,\y)=\phi(\y^*)-\psi(\x^*)\leq72\eta'=\eta.
\]
Each of the two outer applications of \cref{lem:ellipsoid} makes $O(n^2\log(1+RL/\eta))$ iterations, each with one inner application, which takes the same number of iterations; this gives the first running time.

For the second claim, let $\nu=\sum_{s=1}^Tw_s\delta_{(\x\ind{s},\y\ind{s})}$. Then
\[
 \CCEGap_1(\nu)=\max_{\x'\in\X}\sum_sw_s\UX(\x',\y\ind{s})-\sum_sw_s\UX(\x\ind{s},\y\ind{s}).
\]
The first term is the maximum of a concave $L$-Lipschitz function with exact oracles, so \cref{lem:ellipsoid} gives an estimate $\hat u$ of it with $\hat u\leq\max_{\x'}\sum_sw_s\UX(\x',\y\ind{s})\leq\hat u+6\eta'$. The number $a=\hat u+6\eta'-\sum_sw_s\UX(\x\ind{s},\y\ind{s})$ satisfies $\CCEGap_1(\nu)\leq a\leq\CCEGap_1(\nu)+6\eta'$, and $6\eta'\leq\eta$.
\end{proof}

\subsection{Proof of \texorpdfstring{\cref{thm:general-ce-formal}}{Theorem 9}}\label{sec:proof-general-ce}

\begin{proof}[Proof of \cref{thm:general-ce-formal}]
Suppose that the algorithm returns at round $K$, so that it does not return at rounds $k=1,\ldots,K-1$. For $k\in[K]$, let $T_k=|\D_k|$, and let $\mathcal G_k$, $J_k=|\mathcal G_k|$, $\mathcal W_k$, $\gamma_{p,J_k,k}$, and $\gamma_{d,k}$ be the grids~\eqref{eq:belief-grid} and~\eqref{eq:weight-grid} and the values~\eqref{eq:restricted-value} and~\eqref{eq:dual-value} for the support $\D_k$, with $\delta=\varepsilon/12$. For $k\leq K-1$, we have $\overline\gamma_k>\varepsilon$, so $\gamma_{p,J_k,k}\geq\overline\gamma_k-4\delta>\varepsilon-4\delta$ by \cref{lem:restricted-primal}, and $\gamma_{d,k}\geq\gamma_{p,J_k,k}$ by \cref{lem:duality}. So by \cref{lem:restricted-dual}, there is a map $\Psi_k:\Y\to\Y$ such that
\[
 \gain_{\Phi_k,\Psi_k}(\x,\y)\geq\gamma_{d,k}-2\delta>\varepsilon-6\delta=\frac\varepsilon2
 \qquad\text{for all }\x\in\D_k\text{ and }\y\in\Y.
\]
We extend $\Phi_k$ arbitrarily outside $\D_k$, which affects neither~\eqref{eq:ramsey-system} nor the supports; the maps $\Psi_k$ are only used in this argument. Hence \cref{prop:ramsey} applies to the first $K-1$ rounds, with $\varepsilon/2$ in place of its parameter $\delta$, which gives $K-1<\tau(\varepsilon/2)$, that is, $K\leq \tau(\varepsilon/2)$. By \cref{lem:restricted-primal}, the returned distribution has total gap at most $\overline\gamma_K\leq\varepsilon$, so it is an $\varepsilon$-NFCE, and it is supported on at most $T_KJ_K$ pairs.

It remains to bound the sizes. Let $r_\varepsilon=6\lceil8/\varepsilon\rceil+1$, so that $\tau(\varepsilon/2)=\twr(r_\varepsilon)$, and $T_k\leq2^{k-1}\leq\bar T:=2^{\twr(r_\varepsilon)-1}<\twr(r_\varepsilon+1)$ for all $k\leq K$. Since $T_kJ_k$ and $|\mathcal W_k|$ are nondecreasing in $T_k$, it is straightforward to verify, using $\binom{a+b-1}{b-1}\leq(a+b)^b$ and $1/\varepsilon\leq r_\varepsilon\leq\bar T$, that
\[
 T_kJ_k\leq\bar T\,(74\bar T^2)^{\bar T}\leq2^{2^{\bar T}}<\twr(r_\varepsilon+3)
 \qquad\text{and}\qquad
 |\mathcal G_k|\leq|\mathcal W_k|\leq2^{2^{\twr(r_\varepsilon+3)}}=\twr(r_\varepsilon+5).
\]
Since $r_\varepsilon+5\leq60/\varepsilon$, these quantities and the number $\tau(\varepsilon/2)$ of rounds are at most $\twr(\lceil60/\varepsilon\rceil)$, which is $T'(\varepsilon)$ with $C=60$. Finally, by \cref{lem:dual-cost,lem:primal-cost}, each round runs in time $\poly(n,T'(\varepsilon),\log(1+12RL/\varepsilon))$, and $\log(1+12RL/\varepsilon)\leq\log(12/\varepsilon)+\log(1+RL)\leq T'(\varepsilon)+\log(1+RL)$. This gives the claimed running time.
\end{proof}

\newpage

\bibliographystyle{alpha}
\bibliography{main}

\end{document}